\documentclass[12pt]{article}
\usepackage[utf8]{inputenc}
\usepackage{amsthm, amsfonts, amssymb, amsmath,enumitem, mathabx}
\usepackage{mathtools,natbib}
\usepackage{setspace}
\usepackage{graphicx}
\usepackage{hyperref}
\hypersetup{hidelinks,hypertexnames=false}
\usepackage{geometry, xcolor}
\usepackage{fancyhdr}
\usepackage{multirow, booktabs}
\usepackage{enumitem}
\usepackage{natbib}

\numberwithin{equation}{section}
\theoremstyle{plain}
\newtheorem{theorem}{Theorem}
\newtheorem{proposition}{Proposition}

\newtheorem{corollary}{Corollary}
\theoremstyle{definition}
\newtheorem{assumption}{Assumption}
\theoremstyle{remark}

\DeclareMathOperator*{\argmin}{argmin}
\DeclareMathOperator{\Cov}{Cov}
\DeclareMathOperator{\Var}{Var}
\DeclareMathOperator{\tr}{tr}
\DeclareMathOperator{\diag}{diag}

\makeatletter
\newcommand\markpos[1]{\ifvmode\else\par\fi\pdfsavepos\write\@mainaux{\string\posmark{#1}{\thepage}{\the\pdflastypos}}}
\makeatother
\newcommand\posmark[3]{}

\usepackage{longtable}
\usepackage{placeins}
\usepackage{booktabs}
\begin{document}
\noeqref{eq:pm-weight,eq:global-frechet-target,eq:global-frechet-correct,eq:residual-local-entropy,eq:alexandrov-angle-definition-final}
\title{\Large Supervised Homogeneity Testing for Random Objects: Mean--Variance, Residual, and Angle-Based Geometric Methods
}

\author{\normalsize
	Satarupa Bhattacharjee$^\ast$, Swarnali Raha$^\ast$, and Dipankar Bandyopadhyay$^\dagger$  \\ \normalsize
$^\ast$Department of Statistics, University of Florida\\ \normalsize
$^\dagger$Department of Biostatistics, Virginia Commonwealth University
}

\date{}

\maketitle

%
%\begin{center}
%\vskip.5cm
%\vskip.3cm
%\end{center}

\begin{abstract}
We propose a unified framework for supervised homogeneity testing of random objects in general metric spaces, where vector operations do not exist. Examples include distributions, networks, and diffusion tensor fields.
Fr\'echet ANOVA and marginal distance-based tests do not adjust for covariates, so group differences can reflect covariate imbalance despite equal conditional response laws. We develop three complementary geometry-respecting tests that progress from interpretable location-scale summaries to entire conditional laws. First, a covariate-adjusted Fr\'echet mean--variance test uses global Fr\'echet regression to compare adjusted targets and risks. Second, a radial test compares distributions of standardised radial residuals, capturing differences in concentration and tails. Third, an angle-based test compares conditional probabilities of geometric regions bounded by angles between geodesics, detecting differences that radial information alone can miss. All three tests are intrinsic, needing no embeddings or kernelisation. We compute their asymptotic null distributions, conduct feasible inference, and show consistency and local power, accounting for estimation errors in regression targets, predictor means, and covariances. Extensive simulations across object types illustrate the efficacy and distinct conclusions of the three tests. Finally, we apply the tests to ADNI DTI data, comparing symmetric positive-definite tensor fields across groups after adjustment for demographic and genetic information.

\end{abstract}


\setstretch{1.5}
\vspace*{-.4cm}
\section{Introduction}
\label{sec:introduction}
\vspace*{-.4cm}
Homogeneity testing, that is, testing whether several populations have the same distribution, is a fundamental problem of inference. In many scientific studies, heterogeneous populations also differ in covariates such as age, sex, or genetic markers, and one then asks whether their response laws agree at common covariate values. Group means are compared by the analysis of variance and covariance. Hotelling's statistic and tests for equal variability extend these comparisons to multivariate location and dispersion \citep{Levene1960,BrownForsythe1974}. However, distributions with equal means and variances can still differ in shape. Around a fitted mean, standardised residuals show differences in concentration and tails, while directional summaries, projections, and covariance eigenfunctions describe how this variation is oriented \citep{AueDetteRice2023}. An omnibus test can detect any of these differences, but it does not reveal which feature has changed.

Similar questions arise when the observations are probability distributions \citep{PanaretosZemel2019,PetersenZhangKokoszka2022}, covariance or diffusion matrices \citep{PennecFillardAyache2006,DrydenKoloydenkoZhou2009,Lin2019}, landmark shapes, compositions on a sphere \citep{ScealyWelsh2011}, or phylogenetic trees. We call such observations \emph{random objects} \citep{song2026non}, meaning measurable random elements of metric spaces that need not support vector operations, even locally. For example, an arbitrary vectorisation of positive-definite matrices ignores their geometry, and some object spaces do not have local coordinates at all. In these spaces, the geometry is defined by the metric alone, since subtraction, linear averaging, inner products, and directions are not available.

Our main application comes from diffusion tensor imaging (DTI) \citep{BasserMattielloLeBihan1994}, a neuroimaging method that measures white-matter microstructure. At each voxel, we observe a $3\times 3$ positive-definite matrix, whose eigenvalues and eigenvectors describe the size and direction of local water diffusion. Tensor metrics weigh magnitude and orientation differently \citep{JungSchwartzmanGroisser2015}, and changes in these two aspects may not happen together. In the Alzheimer's Disease Neuroimaging Initiative \citep[ADNI;][]{WeinerVeitch2015} study, we examine how whole tensor fields along a white-matter tract differ among cognitively normal, cognitive impairment, and Alzheimer's disease groups after adjusting for age, sex, and genetic markers. Comparing only typical fields, or reducing each tensor to a rotation-invariant scalar such as fractional anisotropy, ignores field variability and diffusion orientation. Previous analyses compared Fr\'echet means of diffusion tensors between two groups at each of 75 locations along a fibre tract \citep{BhattacharyaLin2019} or mean positron emission tomography images between two populations using simultaneous confidence corridors \citep{WangWangWangOgden2020}. We instead compare entire tract-level fields after adjusting for continuous covariates by regression.

For random objects, Fr\'echet means and variances are a natural starting point. The Fr\'echet mean minimises the expected squared distance to the response, and the Fr\'echet variance is this minimum \citep{Frechet1948}. Unlike coordinate averages, this approach respects the metric geometry and allows inference on manifolds and non-positively curved metric spaces \citep{Sturm2003, BhattacharyaPatrangenaru2005}. For homogeneity testing in metric spaces \emph{without covariates}, \citet{DubeyMuller2019} developed Fr\'echet ANOVA methods. These compare Fr\'echet location and scale across groups, while, more broadly, distance, energy, and kernel procedures compare the marginal distributions through embeddings or kernels \citep{SzekelyRizzo2013,GrettonEtAl2012,SejdinovicEtAl2013}.  For sparsely observed random functions, \citet{ZhuWang2023} show that full distributional homogeneity cannot be tested consistently, so they test equality of pointwise marginal laws using an energy distance. However, because these methods are unsupervised, differences in predictor distributions can create apparent group differences.

More specifically, let \(P_{j,x}\) be the conditional law of the response at \(x\) in group \(j\). We call homogeneity testing supervised when it tests \(H_0^{\mathrm{cond}}(S):P_{1,x}=\cdots=P_{k,x}\) for every \(x\) in a predictor region \(S\) and, if \(H_0^{\mathrm{cond}}(S)\) fails, identifies the feature responsible. Supervised testing naturally uses regression with responses in metric spaces. In particular, global Fr\'echet regression methods extend linear regression to metric spaces \citep{PetersenMuller2019,BhattacharjeeLiXue2025}. However, equal adjusted means may hide other features of group differences. Conditional two-sample methods compare conditional distributions or their functionals using feature representations \citep{HuLei2024,ChenLei2025,LeeChaKim2026,MassianiEtAl2025}, and regression-based local tests find where two laws differ \citep{KimLeeLei2019}, but neither approach identifies which feature of the laws is different. With continuous predictors, equality of conditional laws means conditional independence of the response and the group label, and no valid test of this hypothesis has power above its level against any alternative, even for Euclidean \citep{ShahPeters2020} or functional responses \citep{LundborgShahPeters2022}. Therefore, targeted null hypotheses are needed. 

\vspace*{-.4cm}
\subsection{Novelty and contributions}
\label{subsec:introduction-contributions}
\vspace*{-.3cm}
To our knowledge, this is the first framework to separate the location--risk, radial, and directional features of conditional laws of random objects after covariate adjustment.

First, we test three targeted null hypotheses: equal adjusted Fr\'echet targets and risks, equal laws of standardised squared distances to these targets, and equal conditional probabilities of regions defined by angles between geodesics in a metric space. Each comparison is built from distances or geodesic angles and is adjusted for covariates, which Fr\'echet ANOVA and marginal distance, energy, and kernel tests do not do. Unlike conditional two-sample tests, a rejection here also indicates which feature of the conditional laws differs. Each test has its own null hypothesis and can be used independently; under a determining design, the angular test compares whole conditional laws.

Second, the mean--variance test extends Fr\'echet ANOVA to covariate-adjusted targets and risks, while significance tests for Fr\'echet regression \citep{PetersenLiuDivani2021,SongEtAl2026} ask whether covariates explain the regression mean in a single population.
 Since fitted objects generally cannot be subtracted, we measure their separation by the extra loss when all groups must share one target. This loss is zero under the null hypothesis, and in Euclidean space it is the between-group sum of squares from analysis of covariance; a Wald comparison of the adjusted risks completes the statistic. Because the adjusted risk is a scalar, we can expand it to first order in the estimated predictor moments, without using coordinates or tangent-space expansions of the fitted objects. This expansion gives a chi-square null limit at a fixed predictor value and a Gaussian-process limit over a region, both at the parametric rate.

Third, the residual test checks whether the groups spread around their adjusted targets with the same radial shape. Residual vectors do not exist in a metric space, but distances do, so we divide the squared distance to the groupwise target by its conditional mean and compare the laws of these scalar residuals. Fitting the target and scale usually changes a residual empirical distribution at first order \citep{Durbin1973,AkritasVanKeilegom2001}. We avoid this by fitting both on an independent, larger training sample, and we provide rate conditions under which the fitted-residual process matches its population counterpart. The null limits are then pivotal Brownian-bridge laws, as in classical scalar multisample comparisons \citep{Kiefer1959}, and local power is attained at the parametric rate.

Fourth, we use Alexandrov angles, which need no embedding in a vector space, to compare conditional probabilities of angular regions on uniquely geodesic spaces \citep{BridsonHaefliger1999,Sturm2003}. Their integrated squared difference is a maximum mean discrepancy whose design-induced kernel is positive semidefinite on every uniquely geodesic space; under a determining design, it is zero exactly when the conditional distributions coincide. The resulting statistic has a weighted chi-square null limit, so no resampling is needed.

Fifth, each test is consistent against fixed departures from its own null hypothesis and keeps nontrivial power against shrinking ones, and used together the three tests control the family-wise error rate pointwise and asymptotically. For every test we supply a null law and feasible critical values, while stating exactly what its null hypothesis covers.

Finally, simulations in three geometries show that each test detects the change it targets and compares well with its closest competitor. For the DTI data, the tract-level fields of the three diagnostic groups differ in adjusted location and risk and in radial shape. We motivate the tests through a Euclidean decomposition in Section~\ref{sec:preliminaries} and develop them in Sections~\ref{sec:mean-variance-test}--\ref{sec:angle-test}; simulations, the ADNI study, and a discussion follow in Sections~\ref{sec:simulations}--\ref{sec:discussion}.

\vspace*{-.3cm}
\section{Preliminaries}
\label{sec:preliminaries}

\vspace*{-.3cm}
\subsection{Random objects and global Fr\'echet regression}
\label{subsec:objects-and-laws}
\phantomsection\label{subsec:frechet-regression-prelim}

Let the responses of each group lie in a complete separable metric space \((\mathcal M,d)\), and the predictors in a Borel set \(\mathcal X\subset\mathbb R^p\). We observe \(k\geq2\) independent groups; group \(j\) supplies \(n_j\) independent observations \((X_{ij},Y_{ij})\) from the law \(P_j\) of \((X^{(j)},Y^{(j)})\), with \(n=\sum_jn_j\) and \(\gamma_{j,n}=n_j/n\to\gamma_j\in(0,1)\). Let \(E_j\), \(\Var_j\), and \(\Cov_j\) denote expectation, variance, and covariance under \(P_j\), \(P_{X,j}\) its predictor marginal, and \(P_{j,x}\) the law of \(Y^{(j)}\) given \(X^{(j)}=x\). The groups are compared over a prespecified compact region \(\mathcal X_B\subset\mathcal X\).

For predictor adjustment, we employ global Fr\'echet regression \citep{PetersenMuller2019} as an object regression method, which replaces least squares with a weighted Fr\'echet criterion. With \(\mu_{X,j}=E_jX^{(j)}\) and nonsingular \(\Sigma_{X,j}=\Var_j(X^{(j)})\), the weight
\begin{equation}
	s_j(z,x)=1+(z-\mu_{X,j})^\top\Sigma_{X,j}^{-1}(x-\mu_{X,j}),\qquad z,x\in\mathcal X,
	\label{eq:pm-weight}
\end{equation}
satisfies \(E_j\{s_j(X^{(j)},x)\}=1\) and \(E_j\{s_j(X^{(j)},x)X^{(j)}\}=x\), recentring the predictor at \(x\). Over a common admissible set \(\mathcal W\subset\mathcal M\), the groupwise criterion, target, and minimised weighted risk are denoted by 
\begin{equation}
	M_j(\omega,x)=E_j\{s_j(X^{(j)},x)d^2(Y^{(j)},\omega)\},\,
	m_j(x)=\argmin_{\omega\in\mathcal W}M_j(\omega,x),\,
	V_j(x)=M_j\{m_j(x),x\}.
	\label{eq:global-frechet-target}
\end{equation}
For Euclidean \(\mathcal M\), when \(\mathcal W\) is a closed ball containing the fit, \(m_j(x)=\mu_{Y,j}+\allowbreak\Cov_j(Y^{(j)},X^{(j)})\allowbreak\Sigma_{X,j}^{-1}(x-\mu_{X,j})\) with \(\mu_{Y,j}=E_jY^{(j)}\) is the ordinary least-squares regression function. 

Model~\eqref{eq:global-frechet-target} is our working model for the conditional Fr\'echet mean, and its targets and risks are exact conditional quantities when the conditional squared-distance loss \(g_{j,\omega}(x)=\int d^2(y,\omega)\,P_{j,x}(dy)\) is affine in the predictor features. We say that the conditional loss is exactly specified over \(\mathcal W\) if, for every \(\omega\in\mathcal W\), there exist \(a_{j,\omega}\in\mathbb R\) and \(b_{j,\omega}\in\mathbb R^p\) such that
\begin{equation}
	g_{j,\omega}(z)=a_{j,\omega}+b_{j,\omega}^{\top}(z-\mu_{X,j})
	\quad P_{X,j}\text{-almost surely and at every }z\in\mathcal X_B.
	\label{eq:global-frechet-correct}
\end{equation}
Here \(X\) may include prespecified polynomial or spline bases,  accommodating nonlinear covariate effects while keeping inference at the parametric rate. Equation \eqref{eq:global-frechet-correct} implies \(M_j(\omega,x)=g_{j,\omega}(x)\) on \(\mathcal X_B\), so \(m_j(x)\) is the exact conditional Fr\'echet mean, \(\argmin_{\omega\in\mathcal W}\allowbreak E_j\{d^2(Y^{(j)},\omega)\mid X^{(j)}=x\}\). The weak conditional expectation \citep{BhattacharjeeLiXue2025} gives the exact relation between global and conditional Fr\'echet regression. For a scalar response with \(d(y,\omega)=|y-\omega|\), the two coincide when the conditional mean and second moment are affine in the features, as in analysis of covariance with constant variance when the predictor and its square are the features. The angle-based test does not use \eqref{eq:global-frechet-correct}.

\subsection{Motivation from the Euclidean decomposition}
\label{subsec:euclidean-correspondence}
 We draw motivation from the Euclidean case to see which features can be compared intrinsically. Let \(\mathcal M\) be Euclidean, and let \(m(x)\) and \(\sigma^2(x)>0\) denote the conditional mean and total variance of \(Y\) given \(X=x\).  
 If we write \(Y=m(X)+\sigma(X)\varepsilon^{1/2}U\), with squared standardised radius \(\varepsilon=\|Y-m(X)\|^2/\sigma^2(X)\) and residual direction \(U=\{Y-m(X)\}/\|Y-m(X)\|\), the conditional law \(P_x\) is determined by \(\{m(x),\sigma^2(x)\}\) together with the conditional law of \((\varepsilon,U)\). Consequently, for two groups, \(P_{1,x}=P_{2,x}\) if and only if \(m_1(x)=m_2(x)\) and \(\sigma_1^2(x)=\sigma_2^2(x)\), the conditional laws of \(\varepsilon\) given \(X=x\) agree, and those of \(U\) given \((\varepsilon,X)=(e,x)\) agree for almost every \(e>0\), giving the location--risk, radial, and angular parts. Euclidean tests built on \(U\) alone already exist, for instance sign tests for principal directions \citep{PaindaveineRemyVerdebout2020} and Sobolev tests of symmetry for directional data \citep{GarciaPortuguesEtAl2026}; our third test works with geodesic angles in place of \(U\). 
 
 The three features are not nested. For example, in \(\mathbb R^2\),  \(N_2(0,I_2)\) and the uniform law on the circle of radius \(\surd2\) centred at the origin share mean zero, total variance two, and a uniform direction \(U\) independent of \(\varepsilon\). They differ only in the radial part, since \(\varepsilon\) is exponential under the first and equal to one under the second. For \(\lambda_1>\lambda_2>0\), centred normal distributions with covariances \(\diag(\lambda_1,\lambda_2)\) and \(\diag(\lambda_2,\lambda_1)\) share mean zero, total variance \(\lambda_1+\lambda_2\), and radial law \((\lambda_1\xi_1^2+\lambda_2\xi_2^2)/(\lambda_1+\lambda_2)\) for independent standard normal \(\xi_1,\xi_2\) by exchangeability, yet concentrate \(U\) near orthogonal coordinate axes, as do diffusion tensors that differ only in orientation. A shift and a positive rescaling of \(Y\) change only the location--risk part.

The decomposition thus points to three intrinsic comparisons, of adjusted Fr\'echet targets and risks, of distributions of standardised squared distances from the fitted targets, and of angular regions defined by geodesics; their Euclidean counterparts appear in the supplementary materials. Rejections by the first two tests locate whether adjusted location--risk or radial shape changed, while the angular test provides an omnibus check, and together the three tests have family-wise error control.

\section{Test I: Covariate-adjusted Fr\'echet mean--variance}
\label{sec:mean-variance-test}

Test~I compares the adjusted targets \(m_j(x)\) and risks \(V_j(x)\) of \eqref{eq:global-frechet-target}. They play the roles of the adjusted means in analysis of covariance and of the residual variances in the tests of \citet{Levene1960} and \citet{BrownForsythe1974}. Objects cannot be subtracted, so we carry the device of Fr\'echet ANOVA \citep{DubeyMuller2019} over to covariate-adjusted targets: their separation is the extra loss when all groups must share one target, and the scalar risks enter through a Wald-type contrast.

\subsection{Hypotheses and test statistics}
\label{subsec:mv-targets-statistics}

We minimise all criteria over one admissible set \(\mathcal W\subset\mathcal M\), which may be \(\mathcal M\) itself. The pointwise null hypothesis at \(x\in\mathcal X_B\) is \(H_0^{\mathrm{MV}}(x):m_1(x)=\cdots=m_k(x)\) and \(V_1(x)=\cdots=V_k(x)\); the uniform null hypothesis \(H_0^{\mathrm{MV}}(\mathcal X_B)\) requires that \(H_0^{\mathrm{MV}}(x)\) hold for all \(x\in\mathcal X_B\).

To compare the targets without subtracting them, we let all groups share one target. Over \(\mathcal W\), the pooled criterion \(M_p(\omega,x)=\sum_j\gamma_jM_j(\omega,x)\) has infimum \(V_p(x)\), and the risk gap
\[
\Delta_M(x)=V_p(x)-\sum_{j=1}^k\gamma_jV_j(x)=\inf_{\omega\in\mathcal W}\sum_{j=1}^k\gamma_j\{M_j(\omega,x)-V_j(x)\}
\]
is the smallest extra loss of a shared target. Being nonnegative, its terms cannot cancel.

Let \(\widehat s_j\) denote the weight \eqref{eq:pm-weight} computed with the sample predictor moments of group \(j\), so that the empirical criteria are \(\widehat M_j(\omega,x)=n_j^{-1}\sum_i\widehat s_j(X_{ij},x)d^2(Y_{ij},\omega)\) and \(\widehat M_p=\sum_j\gamma_{j,n}\widehat M_j\). For \(n^{-1}\)-near-minimisers \(\widehat m_j(x)\) and \(\widehat m_p(x)\) of these criteria, the fitted risks are \(\widehat V_j(x)=\widehat M_j\{\widehat m_j(x),x\}\) and \(\widehat V_p(x)=\widehat M_p\{\widehat m_p(x),x\}\), and the fitted gap is \(\widehat\Delta_M=\widehat V_p-\sum_j\gamma_{j,n}\widehat V_j\).

With an estimate \(\widehat\tau_j^2(x)\) of the asymptotic variance \(\tau_j^2(x)\) of \(\sqrt{n_j}\,\widehat V_j(x)\), defined below, and the precision weights \(\widehat a_j=\gamma_{j,n}/\widehat\tau_j^2\), the risk and location components and the test statistics are
\begin{equation}
\begin{gathered}
Q_{V,n}(x)=n\sum_{j=1}^k\widehat a_j(x)\{\widehat V_j(x)-\widehat{\bar V}_a(x)\}^2,\qquad Q_{M,n}(x)=n\widehat\Delta_M^2(x)/\widehat b_M(x),\\
T_n^{\mathrm{MV}}(x)=Q_{V,n}(x)+Q_{M,n}(x),\qquad T_n^{\mathrm{MV}}=\sup_{x\in\mathcal X_B}T_n^{\mathrm{MV}}(x).
\end{gathered}
\label{eq:mv-statistics}
\end{equation}
Here \(\widehat{\bar V}_a=\sum_j\widehat a_j\widehat V_j/\sum_j\widehat a_j\) is the weighted mean risk, and \(Q_{V,n}(x)\) is \(n\) times the weighted spread of the fitted risks; for \(k=2\), it is the squared studentised difference of the two risks. Under \eqref{eq:global-frechet-correct} we thus obtain a covariate-adjusted Levene-type test. Dividing by the scale \(\widehat b_M=\sum_j\gamma_{j,n}^2\widehat\tau_j^2\) makes \(Q_{M,n}(x)\) dimensionless. Without covariates and under the null hypothesis, \(T_n^{\mathrm{MV}}\) agrees with the Fr\'echet ANOVA statistic up to \(o_p(1)\) (in the supplementary materials).

\phantomsection\label{subsec:mv-assumptions}
Uniform inference over \(\mathcal X_B\) rests on four population conditions. We start with the sampling design, which also keeps predictors, responses, and candidate targets bounded.

\begin{assumption}
\label{ass:mv-sampling}
(i) The \(k\) samples are independent, the \(j\)th consisting of \(n_j\) independent draws from \(P_j\), with \(k\) fixed and \(\gamma_{j,n}\to\gamma_j\in(0,1)\); (ii) for a compact \(\mathcal X_0\subset\mathbb R^p\), \(P_j(X^{(j)}\in\mathcal X_0)=1\) for every \(j\), and the comparison region \(\mathcal X_B\subset\mathcal X_0\) is nonempty and compact; (iii) for some \(0<c_\Sigma<C_\Sigma<\infty\), the eigenvalues of every \(\Sigma_{X,j}\) lie in \([c_\Sigma,C_\Sigma]\); (iv) for some \(\omega_0\in\mathcal M\) and \(D<\infty\), \(P_j\{d(Y^{(j)},\omega_0)\leq D\}=1\) for every \(j\), and \(d(\omega,\omega_0)\leq D\) for every \(\omega\in\mathcal W\).
\end{assumption}

By parts (ii) and (iii), the sample predictor moments converge at root-\(n_j\) rates, and the sample covariance \(\widehat\Sigma_{X,j}\) is invertible with probability tending to one (in the supplementary materials). Our second condition bounds the size of \(\mathcal W\) through its entropy integral.

\begin{assumption}
\label{ass:mv-entropy}
The set \(\mathcal W\) is totally bounded, and \(\int_0^{\operatorname{diam}(\mathcal W)}\{1+\log N(\epsilon,\mathcal W,d)\}^{1/2}\,d\epsilon<\infty\), where \(N(\epsilon,\mathcal W,d)\) is the smallest number of \(\epsilon\)-balls that cover \(\mathcal W\).
\end{assumption}

Through the weighted losses, this entropy bound gives uniform laws of large numbers over \(\mathcal X_B\) (\citealp{VanDerVaartWellner1996}; see the supplementary materials). Bounded finite-dimensional sets satisfy it with \(\log N(\epsilon,\mathcal W,d)=O\{\log(1/\epsilon)\}\), and so do bounded univariate quantile functions, with \(\log N(\epsilon,\mathcal W,d)=O(\epsilon^{-1})\). Next, each criterion \(M_j(\cdot,x)\) must separate its minimiser \(m_j(x)\), where it attains \(V_j(x)\), from every other candidate.

\begin{assumption}
\label{ass:mv-margin}
(i) For every \(j\) and \(x\in\mathcal X_B\), \(M_j(\cdot,x)\) has a unique minimiser \(m_j(x)\) over \(\mathcal W\); (ii) for some \(c_M,r_0>0\), \(M_j(\omega,x)-V_j(x)\geq c_Md^2\{\omega,m_j(x)\}\) for every \(j\), \(x\in\mathcal X_B\), and \(\omega\in\mathcal W\) with \(d\{\omega,m_j(x)\}\leq r_0\); (iii) for every \(\delta>0\), \(\inf_{x\in\mathcal X_B}\min_j\inf_{\omega\in\mathcal W:\,d\{\omega,m_j(x)\}\geq\delta}[M_j(\omega,x)-V_j(x)]>0\).
\end{assumption}

Separation (iii) gives uniform consistency of \(\widehat m_j\). Quadratic growth (ii), with curvature \(c_M\) inside radius \(r_0\) of the target, turns an \(o_p(n^{-1/2})\) excess loss into the target rate \(o_p(n^{-1/4})\) (in the supplementary materials). When \(\mathcal W\) and the response supports embed isometrically onto a closed convex subset of a Hilbert space, as quantile functions and log-Cholesky coordinates do, both conditions hold with \(c_M=1\). Under \eqref{eq:global-frechet-correct}, they also hold in CAT(0) spaces whenever \(\mathcal W\) is closed and geodesically convex \citep{Sturm2003}. On the sphere, conditional laws concentrated in caps of radius below \(\pi/4\) suffice, with a smaller \(c_M\) (\citealp{Afsari2011}; see the supplementary materials). With Assumption~\ref{ass:mv-margin}, the M-estimation conditions of Fr\'echet ANOVA and global Fr\'echet regression hold uniformly over \(\mathcal X_B\), and a zero risk gap identifies equal targets.

\begin{proposition}
	\label{lem:mv-risk-gap}
	Suppose Assumptions~\ref{ass:mv-sampling} and~\ref{ass:mv-margin} hold, and let \(x\in\mathcal X_B\). Then \(\Delta_M(x)\geq0\), with equality if and only if \(m_1(x)=\cdots=m_k(x)\). In that case, the common target \(m_1(x)\) is the unique minimiser over \(\mathcal W\) of the pooled criterion \(M_p(\cdot,x)\).
\end{proposition}

Since a zero risk gap is equivalent to equal targets, \(Q_{M,n}\) tests the target part of \(H_0^{\mathrm{MV}}(x)\). In Euclidean space, for example, with \(\mathcal W\) a closed ball that contains the least-squares fits, we have \(M_j(\omega,x)-V_j(x)=\|\omega-m_j(x)\|^2\), and the gap \(\Delta_M(x)=\sum_j\gamma_j\|m_j(x)-\sum_\ell\gamma_\ell m_\ell(x)\|^2\) is exactly the between-group sum of squares of analysis of covariance.

The weight \eqref{eq:pm-weight} involves \(\mu_{X,j}\) and \(\Sigma_{X,j}\), and estimating them affects \(\widehat V_j(x)\) at first order. For this reason, the influence function of \(\widehat V_j(x)\) contains both moment effects:
\[
\begin{aligned}
\varphi_{j,x}(X,Y)={}&s_j(X,x)d^2\{Y,m_j(x)\}-V_j(x)+b_{\mu,j}(x)^\top(X-\mu_{X,j})\\
&+\tr\bigl[B_{\Sigma,j}(x)\{(X-\mu_{X,j})(X-\mu_{X,j})^\top-\Sigma_{X,j}\}\bigr],
\end{aligned}
\]
where \(b_{\mu,j}(x)\) and \(B_{\Sigma,j}(x)\) denote the derivatives of the integrated weighted loss in the predictor mean and covariance (in the supplementary materials). We estimate its variance \(\tau_j^2(x)=E_j\varphi_{j,x}^2\) by \(\widehat\tau_j^2(x)=n_j^{-1}\sum_i\widehat\varphi_{ij,x}^2\), built from the plug-in values \(\widehat\varphi_{ij,x}\) of \(\varphi_{j,x}(X_{ij},Y_{ij})\). Studentisation requires this variance to stay positive, which is our last condition.

\begin{assumption}
\label{ass:mv-nondegenerate}
For some \(0<c_\tau\leq C_\tau<\infty\), \(c_\tau\leq\tau_j^2(x)\leq C_\tau\) for every \(j\) and \(x\in\mathcal X_B\).
\end{assumption}

Because \(\widehat\tau_j^2\) is uniformly consistent (in the supplementary materials), Assumption~\ref{ass:mv-nondegenerate} keeps both \(\widehat\tau_j^2\) and \(\widehat b_M\) away from zero with probability tending to one. A sufficient condition is that the squared distance to the target remains random at every predictor value, that is, \(\Var_j[d^2\{Y^{(j)},m_j(x)\}\mid X^{(j)}]\geq c>0\) almost surely (in the supplementary materials). Assumptions~\ref{ass:mv-sampling}--\ref{ass:mv-margin} already give a linear expansion of the fitted risks in \(\ell^\infty(\mathcal X_B)\), the space of bounded functions on \(\mathcal X_B\) with the supremum norm.
\begin{proposition}
\label{prop:mv-risk-linearity}
Suppose Assumptions~\ref{ass:mv-sampling}--\ref{ass:mv-margin} hold. Then, for every \(j\), \(\sup_{x\in\mathcal X_B}\bigl|\sqrt{n_j}\{\widehat V_j(x)-V_j(x)\}-n_j^{-1/2}\sum_{i=1}^{n_j}\varphi_{j,x}(X_{ij},Y_{ij})\bigr|=o_p(1)\). Moreover, \(\{\sqrt n(\widehat V_j-V_j):1\leq j\leq k\}\rightsquigarrow Z=(Z_1,\ldots,Z_k)^\top\) in \(\ell^\infty(\mathcal X_B)^k\), where \(Z\) is a tight centred Gaussian process with independent coordinates and \(\Cov\{Z_j(x),Z_j(x')\}=\gamma_j^{-1}E_j\{\varphi_{j,x}\varphi_{j,x'}\}\).
\end{proposition}

The fitted objects need no central limit theorem, since \(m_j(x)\) minimises \(M_j(\cdot,x)\) and replacing it by \(\widehat m_j(x)\) changes \(\widehat V_j(x)\) by only \(o_p(n^{-1/2})\) uniformly (in the supplementary materials). Global Fr\'echet regression pools the whole predictor space, so the risk process is root-\(n\) Gaussian for any predictor dimension, without smoothing or tangent-space expansions.

\subsection{Null distributions and consistency}
\label{subsec:mv-null-critical-values}

Under equal risks, the limit of \(Q_{V,n}(x)\) is a quadratic form in \(Z(x)\). To write this form, with the limiting weights \(a_j=\gamma_j/\tau_j^2\) and \(\bar z_a=\sum_ja_jz_j/\sum_ja_j\), let \(A_V(x)\) denote the \(k\times k\) matrix with \(z^\top A_Vz=\sum_ja_j(z_j-\bar z_a)^2\) for \(z\in\mathbb R^k\). This matrix has rank \(k-1\) and is unchanged by shifts common to all groups, and its plug-in version \(\widehat A_V\) uses the weights \(\widehat a_j\).

The supremum over \(\mathcal X_B\) has to respect the correlation of \(Z\) across covariate values, and Gaussian multipliers capture it. Let \(\zeta_{ij}\) be independent standard normal variables given the data, and form the multiplier process \(\widehat Z_j^G(x)=(\gamma_{j,n}n_j)^{-1/2}\sum_i\zeta_{ij}\widehat\varphi_{ij,x}\) and the statistic \(\widehat T_G^{\mathrm{MV}}=\sup_x\widehat Z^G(x)^\top\widehat A_V(x)\widehat Z^G(x)\). Over a grid, each draw is simply a multivariate normal vector, so nothing is refitted. We take \(\widehat c_{1-\alpha}^{\mathrm{MV}}\) to be the \((1-\alpha)\)-quantile of the conditional law of \(\widehat T_G^{\mathrm{MV}}\); its limit \(c_{1-\alpha}^{\mathrm{MV}}\) is the \((1-\alpha)\)-quantile of \(\sup_{x\in\mathcal X_B}Z(x)^\top A_V(x)Z(x)\).
\begin{theorem}
\label{thm:mv-pointwise}
\label{thm:mv-uniform}
\label{cor:mv-gaussian-critical-values}
\label{thm:mv-fixed-consistency}
Suppose Assumptions~\ref{ass:mv-sampling}--\ref{ass:mv-nondegenerate} hold, and let \(0<\alpha<1\).
\begin{enumerate}[label=(\roman*),nosep,leftmargin=2em]
\item Fix \(x\in\mathcal X_B\). If \(V_1(x)=\cdots=V_k(x)\), then \(Q_{V,n}(x)\rightsquigarrow\chi^2_{k-1}\); if, in addition, \(m_1(x)=\cdots=m_k(x)\), then \(T_n^{\mathrm{MV}}(x)\rightsquigarrow\chi^2_{k-1}\).
\item Under \(H_0^{\mathrm{MV}}(\mathcal X_B)\), \(T_n^{\mathrm{MV}}\rightsquigarrow\sup_{x\in\mathcal X_B}Z(x)^\top A_V(x)Z(x)\); conditionally on the data, \(\widehat T_G^{\mathrm{MV}}\) has the same weak limit in probability; and \(\widehat c_{1-\alpha}^{\mathrm{MV}}\to_pc_{1-\alpha}^{\mathrm{MV}}\) and \(P\{T_n^{\mathrm{MV}}>\widehat c_{1-\alpha}^{\mathrm{MV}}\}\to\alpha\). %The same holds with \(\mathcal X_B\) replaced by any prespecified finite subset of \(\mathcal X_B\).
\item If \(\Delta_M(x_0)>0\) or \(V_j(x_0)\ne V_\ell(x_0)\) for some \(x_0\in\mathcal X_B\) and \(j\ne\ell\), then \(T_n^{\mathrm{MV}}\to_p\infty\) and \(P\{T_n^{\mathrm{MV}}>\widehat c_{1-\alpha}^{\mathrm{MV}}\}\to1\).
\end{enumerate}
\end{theorem}

Part (i) carries the \(\chi^2_{k-1}\) limit of Fr\'echet ANOVA over to covariate-adjusted targets and risks. Although the predictor moments are estimated, the limit is distribution-free, because \(\tau_j^2\) accounts for both moment effects and \(Q_{M,n}(x)=o_p(1)\) under equal targets. Part (ii) shows that the rejection probability over the whole region tends to \(\alpha\), and by part (iii) a fixed difference at a single covariate value is detected, as the statistic grows linearly in \(n\).

\subsection{Local alternatives}
\label{subsec:mv-local}

For local power, we start from base laws \(P_1,\ldots,P_k\) that satisfy Assumptions~\ref{ass:mv-sampling}--\ref{ass:mv-nondegenerate} and \(H_0^{\mathrm{MV}}(\mathcal X_B)\), with common risk \(V_0\), to which the quantities \(\tau_j^2\), \(A_V\), \(Z\), and \(c_{1-\alpha}^{\mathrm{MV}}\) refer. In row \(n\), group \(j\) draws \(n_j\) observations from \(P_j^{(n)}\), with adjusted risk \(V_j^{(n)}\) and risk gap \(\Delta_M^{(n)}\). A local-alternative assumption in the supplementary materials requires that \(P_j^{(n)}\to P_j\) in bounded Lipschitz distance and that the scaled risks \(\sqrt n\{V_j^{(n)}-V_0\}\) and gap \(\sqrt n\,\Delta_M^{(n)}\) converge uniformly to continuous drifts \(\nu_j\) and \(\kappa\geq0\); it holds, e.g., for density tilts of order \(n^{-1/2}\), with \(\kappa=0\) (in the supplementary materials). The local limit is then \(S=\sup_{x\in\mathcal X_B}[\{Z(x)+\nu(x)\}^\top A_V(x)\{Z(x)+\nu(x)\}+\kappa^2(x)/b_M(x)]\), where \(\nu=(\nu_1,\ldots,\nu_k)^\top\) and \(b_M=\sum_j\gamma_j^2\tau_j^2\) is the limit of \(\widehat b_M\).

\begin{theorem}
\label{thm:mv-local}
\label{thm:mv-local-complete}
Suppose the base laws satisfy Assumptions~\ref{ass:mv-sampling}--\ref{ass:mv-nondegenerate} and \(H_0^{\mathrm{MV}}(\mathcal X_B)\), the rows satisfy the local-alternative assumption in the supplementary materials, and \(0<\alpha<1\). Then:
\begin{enumerate}[label=(\roman*),nosep,leftmargin=2em]
\item \(\sqrt n(\widehat V_1-V_0,\ldots,\widehat V_k-V_0)\rightsquigarrow Z+\nu\) in \(\ell^\infty(\mathcal X_B)^k\), and \(\sup_{x\in\mathcal X_B}|\sqrt n\,\widehat\Delta_M(x)-\kappa(x)|\to_p0\);
\item \(\widehat c_{1-\alpha}^{\mathrm{MV}}\to_pc_{1-\alpha}^{\mathrm{MV}}\) and \(T_n^{\mathrm{MV}}\rightsquigarrow S\).
\end{enumerate}
\end{theorem}

A risk drift therefore moves the Gaussian risk contrast, whereas a target drift enters through the gap and adds \(\kappa^2/b_M\geq0\). At a fixed \(x\), the risk part follows the noncentral law \(\chi^2_{k-1}\{\nu^\top A_V\nu\}\); its noncentrality \(\nu^\top A_V\nu\) is zero exactly when all groups drift by the same amount.

\begin{corollary}
\label{cor:mv-local-power}
Under the conditions of Theorem~\ref{thm:mv-local}:
\begin{enumerate}[label=(\roman*),nosep,leftmargin=2em]
\item \(\liminf_nP\{T_n^{\mathrm{MV}}>\widehat c_{1-\alpha}^{\mathrm{MV}}\}\geq P(S>c_{1-\alpha}^{\mathrm{MV}})\geq\alpha\);
\item for every \(x_0\in\mathcal X_B\), \(T_n^{\mathrm{MV}}(x_0)\rightsquigarrow\chi^2_{k-1}\{\nu(x_0)^\top A_V(x_0)\nu(x_0)\}+\kappa^2(x_0)/b_M(x_0)\). With \(q_{1-\alpha}\) the \((1-\alpha)\)-quantile of \(\chi^2_{k-1}\), \(\lim_nP\{T_n^{\mathrm{MV}}(x_0)>q_{1-\alpha}\}>\alpha\) if and only if \(\nu_j(x_0)\ne\nu_\ell(x_0)\) for some \(j,\ell\), or \(\kappa(x_0)>0\).
\end{enumerate}
\end{corollary}

By part (i), the uniform test is asymptotically unbiased; part (ii) pins down exactly which drifts the pointwise test detects. With \(k=2\), \(\nu^\top A_V\nu\) is the two-sample Wald noncentrality, so risk differences of order \(n^{-1/2}\) are detected. Because the gap grows quadratically in target separation, target shifts of order \(n^{-1/4}\) already give \(\kappa>0\) (in the supplementary materials). When the responses embed isometrically in a Hilbert space, as quantile functions and log-Cholesky tensors do, a between-group sum of squares of fitted targets has asymptotic level \(\alpha\) and detects target drifts of order \(n^{-1/2}\) (in the supplementary materials). Equal targets and risks still leave radial shape open, motivating Test II.

\section{Test II: Standardised radial distributions}
\label{sec:residual-test}

Groups with equal adjusted targets and risks can still scatter differently about those targets: one group may keep most responses close to its target, while another produces occasional large departures. Euclidean regression detects such differences with residual diagnostics \citep{AkritasVanKeilegom2001,NeumeyerVanKeilegom2010}, but a metric space has no residual vectors. Instead, we divide the squared distance to the groupwise target by its conditional mean. This ratio exists in every metric space and isolates radial shape from location, scale, and direction.

Test II works on a compact predictor region \(\mathcal X_R\subset\mathbb R^p\). To let the predictor act nonlinearly on the target, we replace \(X^{(j)}\) in the weight \eqref{eq:pm-weight} by prespecified bounded Lipschitz features \(\Phi(X^{(j)})\), whose covariance matrix is \(\Sigma_{\Phi,j}\). Minimising the resulting criterion \(M_j(\cdot,x)\) over an admissible set \(\mathcal W_R\subset\mathcal M\), common to all groups, gives the target \(m_j(x)\). The squared radial discrepancy \(R_j\), its conditional mean \(\rho_j(x)\) (the radial scale), the standardised radial residual \(\varepsilon_j\), and its distribution function \(F_j\) are
\begin{equation}
R_j=d^2\{Y^{(j)},m_j(X^{(j)})\},\ \ \rho_j(x)=E_j(R_j\mid X^{(j)}=x),\ \ \varepsilon_j=R_j/\rho_j(X^{(j)}),\ \ F_j(t)=P_j(\varepsilon_j\leq t).
\label{eq:radial-residual}
\end{equation}

Since \(E_j(\varepsilon_j\mid X^{(j)})=1\) almost surely, the null hypothesis \(H_0^{\mathrm R}:F_1=\cdots=F_k\), with common law \(F\), concerns radial shape only.

Estimating the target and scale from the evaluation data would change the residual empirical process at the \(n_j^{-1/2}\) scale. We therefore fit both on an independent training sample \(\{(X^{\mathrm{tr}}_{\ell j},Y^{\mathrm{tr}}_{\ell j}):\ell\leq N_j\}\) with \(n_j=o(N_j)\), taken from an external cohort or an unbalanced split of the data, and compute residuals on \(\{(X_{ij},Y_{ij}):i\leq n_j\}\), to which \(n\) and \(\gamma_{j,n}\) refer. The fitted target \(\widehat m_j(x)\) is an \(N_j^{-2}\)-near-minimiser of the training criterion on \(\mathcal W_R\). For the fitted scale \(\widehat\rho_j\), we regress \(d^2\{Y^{\mathrm{tr}}_{\ell j},\widehat m_j(X^{\mathrm{tr}}_{\ell j})\}\) on the raw predictor by degree-\(q\) local polynomials with kernel \(L\) and bandwidth \(b_j\), and floor the fit at \(\underline\rho_{N_j}\downarrow0\) (in the supplementary materials).

The fitted residuals are \(\widehat\varepsilon_{ij}=d^2\{Y_{ij},\widehat m_j(X_{ij})\}/\widehat\rho_j(X_{ij})\), with empirical distribution function \(\widehat F_{j,n}\) in group \(j\) and \(\widehat F_n=\sum_j\gamma_{j,n}\widehat F_{j,n}\) in the pooled sample. At threshold \(t\), the process \(\widehat Z_{j,n}\) below compares group \(j\) with the pooled sample; the Kolmogorov--Smirnov statistic takes the most separated threshold, and the Cram\'er--von Mises statistic uses all of them:
\begin{equation}
\widehat Z_{j,n}(t)=\sqrt{n_j}\{\widehat F_{j,n}(t)-\widehat F_n(t)\},\quad T_n^{\mathrm{KS}}=\sum_{j=1}^k\sup_{t\geq0}|\widehat Z_{j,n}(t)|,\quad T_n^{\mathrm{CvM}}=\sum_{j=1}^k\int\widehat Z_{j,n}^2\,d\widehat F_n,
\label{eq:radial-statistics}
\end{equation}
and we combine them into \(T_n^{\mathrm R}=T_n^{\mathrm{KS}}+T_n^{\mathrm{CvM}}\).

\subsection{Null limit and inference}
\label{subsec:residual-statistics}
\label{subsec:residual-null-limit}

An error in \(\widehat m_j\) or \(\widehat\rho_j\) changes an indicator \(\mathbf1(\widehat\varepsilon_{ij}\leq t)\) only when it pushes \(\widehat\varepsilon_{ij}\) across \(t\). Two things therefore matter: how far the fitted residuals move, which Assumptions~\ref{ass:residual-geometry}--\ref{ass:residual-smoothing} control through uniform rates for \(\widehat m_j\) and \(\widehat\rho_j\), and how much probability sits near each threshold, which Assumption~\ref{ass:residual-boundary} bounds. The first condition carries the geometry of Test I over to the training fit.

\begin{assumption}
\label{ass:residual-geometry}
For every \(j\): (i) \(\mathcal W_R\) is a totally bounded separable Borel subset of \(\mathcal M\) with \(\operatorname{diam}(\mathcal W_R)\leq D_R<\infty\) and \(P_j(Y^{(j)}\in\mathcal W_R)=1\); (ii) Assumption~\ref{ass:mv-margin} holds for \(M_j\) over \(\mathcal W_R\) with \(\mathcal X_R\) in place of \(\mathcal X_B\); (iii) with \(r_0\) as in Assumption~\ref{ass:mv-margin}(ii), the balls \(\mathcal B_j(x,r)=\{\omega\in\mathcal W_R:d\{\omega,m_j(x)\}\leq r\}\) about the targets satisfy
\begin{equation}
\sup_{0<r\leq r_0}\int_0^1\sup_{x\in\mathcal X_R}\bigl[1+\log N\{r\epsilon,\mathcal B_j(x,r),d\}\bigr]^{1/2}d\epsilon<\infty.
\label{eq:residual-local-entropy}
\end{equation}
\end{assumption}

Separation keeps \(\widehat m_j(x)\) close to \(m_j(x)\), while \eqref{eq:residual-local-entropy} limits how much the training criterion fluctuates within the balls \(\mathcal B_j(x,r)\). Quadratic growth then gives \(\sup_{x\in\mathcal X_R}d\{\widehat m_j(x),m_j(x)\}=O_p\{(\log N_j/N_j)^{1/2}\}\) (in the supplementary materials, with Assumption~\ref{ass:residual-design}). Condition \eqref{eq:residual-local-entropy} is a uniform-in-predictor version \citep{ChenMuller2022} of standard M-estimation rate conditions \citep{VanDerVaartWellner1996,PetersenMuller2019,Schotz2019,AhidarCoutrixEtAl2020}. Polynomial growth of \(N\{r\epsilon,\mathcal B_j(x,r),d\}\) in \(1/\epsilon\) suffices, which covers log-Cholesky matrices and grid-discretised quantiles. The next condition concerns the design of the local fit of \(\rho_j\).

\begin{assumption}
\label{ass:residual-design}
For every \(j\): (i) the training and evaluation samples consist of independent draws from \(P_j\), with independence across groups and \(\gamma_{j,n}\to\gamma_j\in(0,1)\); (ii) \(X^{(j)}\) is supported in \(\mathcal X_R\) and has a density \(f_j\), with \(0<c_X\leq f_j\leq C_X<\infty\), and the eigenvalues of \(\Sigma_{\Phi,j}\) lie in \([c_\Sigma,C_\Sigma]\subset(0,\infty)\); (iii) the kernel \(L\) is nonnegative, bounded, Lipschitz, compactly supported, and positive near zero, and, for some \(b_0>0\), the eigenvalues of \(\Sigma_{L,j}(x,b)=\int_{\{u:x+bu\in\mathcal X_R\}}L(u)p_q(u)p_q(u)^\top f_j(x+bu)\,du\) lie in \([c_L,C_L]\subset(0,\infty)\) for all \(x\in\mathcal X_R\) and \(0<b\leq b_0\), where the vector \(p_q(u)\) collects the monomials in \(u\) of degree at most \(q\).
\end{assumption}

Part (i) makes the training fits independent of the evaluation residuals. Parts (ii) and (iii) are standard in local-polynomial regression \citep{FanGijbels1996}; they keep the eigenvalues of \(\Sigma_{L,j}(x,b)\), that is, of the expected design matrix of the local fit at \(x\) with bandwidth \(b\), away from zero and infinity up to the boundary of \(\mathcal X_R\). We also assume a smooth radial scale and balanced sample sizes.

\begin{assumption}
\label{ass:residual-smoothing}
For every \(j\): (i) \(c_\rho\leq\rho_j\leq C_\rho\) on \(\mathcal X_R\), and on a neighbourhood of \(\mathcal X_R\), the degree-\(q\) Taylor remainder of \(\rho_j\) at \(x\) is at most \(C_\rho\|u\|^{q+\beta}\) at \(x+u\) for some \(\beta\in(0,1]\); (ii) eventually \(\underline\rho_{N_j}<c_\rho/2\), and \(b_j\to0\), \(N_jb_j^p/\log N_j\to\infty\), and
\begin{equation}
\sqrt{n_j}\Bigl\{\Bigl( \log N_j/N_j \Bigr)^{1/2}+b_j^{q+\beta}+\Bigl(\log N_j/(N_jb_j^p)\Bigr)^{1/2}\Bigr\}\to0.
\label{eq:residual-rate-separation}
\end{equation}
\end{assumption}

These conditions give uniform convergence of \(\widehat\rho_j\), invertible sample design matrices, and an inactive floor \(\underline\rho_{N_j}\) (in the supplementary materials). The three terms in \eqref{eq:residual-rate-separation} are the target error, the smoothing bias, and the stochastic error of \(\widehat\rho_j\). With \(b_j\asymp(\log N_j/N_j)^{1/(2q+2\beta+p)}\), all three are \(o(n_j^{-1/2})\) when \(N_j=n_j^c\) for any \(c>(2q+2\beta+p)/\{2(q+\beta)\}\), that is, \(c>5/4\) when \(p=1\) and \(q+\beta=2\). Finally, we bound the mass of \(\varepsilon_j\) of \eqref{eq:radial-residual} near each threshold.

\begin{assumption}
\label{ass:residual-boundary}
For some \(C_F<\infty\), \(\sup_{u\geq0}P_j(u-\delta<\varepsilon_j^{1/2}\leq u+\delta)\leq C_F\delta\) for every \(j\) and \(\delta>0\).
\end{assumption}

Assumption~\ref{ass:residual-boundary} is stated for \(\varepsilon_j^{1/2}\) because, by the triangle inequality, an error in the fitted target moves \(\varepsilon_j^{1/2}\) by at most a multiple of that error. As in Euclidean residual theory, a bounded density of \(\varepsilon_j^{1/2}\) in each group is enough. Combined with \eqref{eq:residual-rate-separation}, the assumption makes the empirical distribution functions of fitted and true residuals differ by \(o_p(n_j^{-1/2})\), uniformly over \(t\geq0\) (in the supplementary materials). Fitting therefore has no first-order effect, in contrast with the parameter-estimation drift of \citet{Durbin1973}.

The null limit is therefore a projected Brownian bridge \(W=(W_1,\ldots,W_k)\) built from independent standard Brownian bridges \(B_1,\ldots,B_k\):
\[
W_j(t)=B_j\{F(t)\}-\gamma_j^{1/2}\sum_{\ell=1}^k\gamma_\ell^{1/2}B_\ell\{F(t)\},\qquad t\geq0.
\]
That is, pooled centring removes from \((B_1\circ F,\ldots,B_k\circ F)\) its component along \((\gamma_1^{1/2},\ldots,\gamma_k^{1/2})\). For bounded \(w=(w_1,\ldots,w_k)\), let \(T^{\mathrm{KS}}(w)=\sum_j\sup_t|w_j(t)|\), \(T^{\mathrm{CvM}}(w)=\sum_j\int w_j^2\,dF\), and \(T^{\mathrm R}=T^{\mathrm{KS}}+T^{\mathrm{CvM}}\), and let \(c^{\mathrm s}_{1-\alpha}\) be the \((1-\alpha)\)-quantile of \(T^{\mathrm s}(W)\) for \(\mathrm s\in\{\mathrm{KS},\mathrm{CvM},\mathrm R\}\). Since \(F\) enters only through a time change, \(c^{\mathrm s}_{1-\alpha}\) does not depend on \(F\), and we estimate it by \(\widehat c^{\,\mathrm s}_{1-\alpha}\), the same quantile for bridges on \([0,1]\) projected with \(\gamma_{j,n}\); each simulated path yields both components of \(T_n^{\mathrm R}\). Theorem~\ref{thm:residual-null-limit} shows that the statistics in \eqref{eq:radial-statistics} have this null limit, that these critical values are valid, and that the test is consistent.

\begin{theorem}
\label{thm:residual-null-limit}
\label{cor:residual-bbridge}
\label{thm:residual-fixed-consistency}
Suppose Assumptions~\ref{ass:residual-geometry}--\ref{ass:residual-boundary} hold, and let \(0<\alpha<1\).
\begin{enumerate}[label=(\roman*),nosep,leftmargin=2em]
\item Under \(H_0^{\mathrm R}\), \(\widehat Z_n=(\widehat Z_{1,n},\ldots,\widehat Z_{k,n})\rightsquigarrow W\) in \(\ell^\infty([0,\infty))^k\) and, jointly, \(T_n^{\mathrm s}\rightsquigarrow T^{\mathrm s}(W)\) for \(\mathrm s\in\{\mathrm{KS},\mathrm{CvM},\mathrm R\}\); \(T^{\mathrm{CvM}}(W)\) has the law of \(\sum_{r=1}^{k-1}\sum_{m\geq1}Z_{rm}^2/(\pi^2m^2)\) for independent standard normal \(Z_{rm}\).
\item Under \(H_0^{\mathrm R}\), for each \(\mathrm s\), \(\widehat c^{\,\mathrm s}_{1-\alpha}\to_pc^{\mathrm s}_{1-\alpha}\) and \(P\{T_n^{\mathrm s}>\widehat c^{\,\mathrm s}_{1-\alpha}\}\to\alpha\).
\item If \(F_j\ne F_\ell\) for some \(j\ne\ell\), then \(T_n^{\mathrm s}\to_p\infty\) and \(P\{T_n^{\mathrm s}>\widehat c^{\,\mathrm s}_{1-\alpha}\}\to1\) for each \(\mathrm s\).
\end{enumerate}
\end{theorem}

Theorem~\ref{thm:residual-null-limit}(i) carries the \(k\)-sample Cram\'er--von Mises limit of \citet{Kiefer1959} over to fitted residuals. Because the target and scale are fitted on an independent training sample, fitting leaves the limit \(W\) unchanged, and Brownian bridges alone supply the critical values. With a single sample, cross-fitting over folds adds a centred Gaussian term to \(W\); for responses with Euclidean coordinates, multiplier critical values account for it (in the supplementary materials). Consistency in part (iii) holds against any fixed difference in radial laws, including groups whose adjusted targets and risks agree, where Test~I has asymptotic level \(\alpha\).

\subsection{Local alternatives}
\label{subsec:residual-local-alternatives}

Under local alternatives, the residual laws \(F_{j,n}\) of row \(n\) approach \(F\) at the Pitman scale \(n_j^{-1/2}\). the supplementary materials retains Assumptions~\ref{ass:residual-geometry}--\ref{ass:residual-boundary} along the array with common constants, and it also requires \(\sup_t|F_{j,n}(t)-F(t)-n_j^{-1/2}\nu^{\mathrm R}_j(t)|=o(n_j^{-1/2})\) for bounded drifts \(\nu^{\mathrm R}_j\) that are uniformly continuous with respect to the semimetric \(|F(u)-F(v)|\). Projected like the bridges in \(W\), the drifts become \(d^{\mathrm R}_j=\nu^{\mathrm R}_j-\gamma_j^{1/2}\sum_\ell\gamma_\ell^{1/2}\nu^{\mathrm R}_\ell\).

\begin{theorem}
\label{thm:residual-local}
Suppose the local-alternative assumption for the radial test, given in the supplementary materials, holds, and let \(0<\alpha<1\).
\begin{enumerate}[label=(\roman*),nosep,leftmargin=2em]
\item \(\widehat Z_n\rightsquigarrow W+d^{\mathrm R}\) in \(\ell^\infty([0,\infty))^k\), and \(T_n^{\mathrm s}\rightsquigarrow T^{\mathrm s}(W+d^{\mathrm R})\) for \(\mathrm s\in\{\mathrm{KS},\mathrm{CvM},\mathrm R\}\).
\item \(\widehat c^{\,\mathrm s}_{1-\alpha}\to_pc^{\mathrm s}_{1-\alpha}\) for each \(\mathrm s\), and \(P\{T_n^{\mathrm s}>\widehat c^{\,\mathrm s}_{1-\alpha}\}\to P\{T^{\mathrm s}(W+d^{\mathrm R})>c^{\mathrm s}_{1-\alpha}\}\) for \(\mathrm s\in\{\mathrm{CvM},\mathrm R\}\), with \(T^{\mathrm s}\) and \(c^{\mathrm s}_{1-\alpha}\) as in Theorem~\ref{thm:residual-null-limit}.
\end{enumerate}
\end{theorem}

The drifts affect local power only through \(d^{\mathrm R}\). A drift shared by all groups on the total-sample scale, \(F_{j,n}=F+n^{-1/2}g\), gives \(d^{\mathrm R}=0\) and is removed by the pooled centring. A drift shared on the group scale, \(\nu^{\mathrm R}_j=g\), behaves differently and remains detectable whenever the group proportions differ. Equal radial laws still leave directional structure open, motivating our angle-based test.

\section{Test III: Angle-based conditional distributions}
\label{sec:angle-test}

Groups may agree in target, risk, and standardised radial law and still differ in direction, as in the rotated-normal example of Section~\ref{subsec:euclidean-correspondence} or for tensors that differ only in orientation. In a uniquely geodesic space, we measure direction by the angle at a common anchor between the geodesics to the response and to a probe. We develop the test for \(k=2\) groups, because the discrepancy is then a single difference of two functions and its Gaussian limit has an explicit covariance. For any fixed \(k>2\), only the centring of the group estimates changes, and the supplementary materials contain that test and its theory.

\subsection{Alexandrov angles}
\label{subsec:angle-geometry-final}

Recall that a geodesic metric space is CAT(0) if its triangles are no thicker than their Euclidean comparison triangles. Every such space is uniquely geodesic \citep{BridsonHaefliger1999,BuragoBuragoIvanov2001,Sturm2003}, and examples of complete CAT(0) spaces include the Wasserstein space of distributions on the line and the log-Cholesky, log-Euclidean, and affine-invariant spaces of positive-definite matrices. In a CAT(1) space, a geodesically convex region of diameter at most \(\pi/2\) is uniquely geodesic and has well-defined angles; the positive orthant of the sphere, which we use for compositions, is one such region.

Let \((1-s)t\oplus sy\) denote the point at fraction \(s\in[0,1]\) of the way along the geodesic from \(t\) to \(y\). If \(t\ne y\) and \(t\ne a\), the Alexandrov angle at \(t\) between the geodesics to \(y\) and \(a\) is
\begin{equation}
\angle_t(y,a)=\lim_{s,u\downarrow0}\arccos\!\left[
\frac{s^2d^2(t,y)+u^2d^2(t,a)-d^2\{(1-s)t\oplus sy,(1-u)t\oplus ua\}}{2su\,d(t,y)d(t,a)}\right].
\label{eq:alexandrov-angle-definition-final}
\end{equation}
The bracket is the cosine of a Euclidean comparison angle; in a CAT(0) space the limit exists, and in flat spaces it is the ordinary angle. Finite metric trees are CAT(0), and on them the angle is zero when the geodesics to \(y\) and \(a\) share an initial segment and \(\pi\) otherwise, so an angular region with \(r<\pi\) is the branch at \(t\) that contains \(a\). Countably many branches determine every law (in the supplementary materials).

Fix an anchor \(t\), a probe \(a\ne t\), and a threshold \(r\in[0,\pi]\). The responses within angle \(r\) of the direction to \(a\) form the angular region \(\{y\ne t:\angle_t(y,a)\leq r\}\). Membership in this region does not change when an isometry moves \(t\), \(a\), and \(y\) together, and in Euclidean space the region is a cone with its vertex removed. Half-space tests \citep{BaringhausFranz2004} compare such probabilities for unconditional laws; we compare them for conditional laws.

\subsection{Angular probabilities and hypotheses}
\label{subsec:angle-target-final}

The two groups are compared on a finite grid \(\mathcal G\subset\operatorname{int}(\mathcal X_B)\) of predictor values, chosen independently of the test data. A triple \(\theta=(t,a,r)\) labels each region, and the angular design \(\Omega\), a Borel probability measure on \(\mathcal M\times\mathcal M\times[0,\pi]\), weights these triples. For a response \(y\), the indicator \(\psi_\theta(y)\) equals one when \(y\) lies in region \(\theta\). Its conditional mean \(p_j(x,\theta)\), the angular probability, is the chance that a group-\(j\) response at \(x\) falls in that region, and the angular discrepancy \(\mathcal D_A^2(x)\) integrates the squared group difference as 
\begin{gather*}
\psi_\theta(y)=\mathbf 1\{t\ne a,\ t\ne y,\ \angle_t(y,a)\leq r\},\qquad p_j(x,\theta)=\int\psi_\theta(y)\,P_{j,x}(dy),\\
\mathcal D_A^2(x)=\gamma_1\gamma_2\int\{p_1(x,\theta)-p_2(x,\theta)\}^2\,\Omega(d\theta).
\end{gather*}
Each group thus contributes a whole function \(\theta\mapsto p_j(x,\theta)\), an element of the Hilbert space \(H=L_2(\Omega)\) with \(\langle g,g'\rangle_H=\int gg'\,d\Omega\) and \(\|g\|_H=\langle g,g\rangle_H^{1/2}\), so that \(\mathcal D_A^2(x)=\gamma_1\gamma_2\|p_1(x,\cdot)-p_2(x,\cdot)\|_H^2\). Only these probabilities are treated as linear objects; the responses themselves never enter a linear space.

We derive the null limit under the angular null hypothesis that \(p_1(x,\cdot)=p_2(x,\cdot)\) \(\Omega\)-almost everywhere at every grid point \(x\in\mathcal G\). This hypothesis holds whenever \(P_{1,x}=P_{2,x}\) on \(\mathcal X_B\), and under a determining design (Assumption~\ref{ass:angle-ident-final} below) it is equivalent to equal conditional laws on \(\mathcal G\).

\begin{assumption}
\label{ass:angle-geometric-final}
The space \((\mathcal M,d)\) is separable and uniquely geodesic, the map \((t,y,s)\mapsto(1-s)t\oplus sy\) is jointly continuous, and the limit in \eqref{eq:alexandrov-angle-definition-final} exists whenever \(t\ne y,a\). The angular design \(\Omega\) is a Borel probability measure fixed independently of the test data.
\end{assumption}

These conditions hold in separable CAT(0) spaces and in the positively curved regions of Section~\ref{subsec:angle-geometry-final}. Since the indicators are bounded, we need no entropy or margin condition on \(\mathcal M\); identifying the conditional laws, however, requires one more property of the design.

\begin{assumption}
\label{ass:angle-ident-final}
There is a class \(\mathcal P\) of Borel probability laws on \(\mathcal M\), containing \(P_{j,x}\) for every \(j\) and \(x\in\mathcal X_B\), such that, for any \(Q,Q'\in\mathcal P\), \(\int\psi_\theta\,dQ=\int\psi_\theta\,dQ'\) for \(\Omega\)-almost every \(\theta\) implies \(Q=Q'\).
\end{assumption}

Such a design is determining: within \(\mathcal P\), a law is fixed by its region probabilities. Designs with threshold \(r=\pi/2\), whose regions are half-spaces in Euclidean space, are determining in the Wasserstein, log-Cholesky, log-Euclidean, hyperbolic, and spherical-orthant spaces (in the supplementary materials). The angular discrepancy characterises both equalities.

\begin{proposition}
\label{prop:angle-discrepancy-final}
Under Assumption~\ref{ass:angle-geometric-final}, for \(x\in\mathcal X_B\), \(\mathcal D_A^2(x)=0\) if and only if \(p_1(x,\cdot)=p_2(x,\cdot)\) \(\Omega\)-almost everywhere; under Assumption~\ref{ass:angle-ident-final}, both are equivalent to \(P_{1,x}=P_{2,x}\).
\end{proposition}

By Fubini's theorem, \(\mathcal D_A^2(x)/(\gamma_1\gamma_2)\) is the squared maximum mean discrepancy \citep{GrettonEtAl2012} between \(P_{1,x}\) and \(P_{2,x}\) for the kernel \(\int\psi_\theta(y)\psi_\theta(z)\,\Omega(d\theta)\). This kernel is positive semidefinite on every uniquely geodesic space, whereas Gaussian kernels of the geodesic distance are positive definite for all bandwidths only on flat spaces \citep{FeragenLauzeHauberg2015}.

\subsection{Estimator and critical values}
\label{subsec:angle-estimators-final}

We estimate \(p_j(x,\theta)\) by Nadaraya--Watson smoothing, \(\widehat p_j(x,\theta)=\sum_iK\{(x-X_{ij})/h\}\psi_\theta(Y_{ij})\big/\allowbreak\sum_iK\{(x-X_{ij})/h\}\), for a kernel \(K\) and bandwidth \(h\), using fixed weights that sum to one if the denominator vanishes. The test statistic is the largest plug-in discrepancy on the grid,
\[
T_{A,n}=\max_{x\in\mathcal G}nh^p\,\widehat{\mathcal D}_A^2(x),\qquad\widehat{\mathcal D}_A^2(x)=\gamma_{1,n}\gamma_{2,n}\|\widehat p_1(x,\cdot)-\widehat p_2(x,\cdot)\|_H^2,
\]
scaled by \(nh^p\), the order of the number of observations near a grid point. We assume H\"older smoothness of the densities and angular probabilities near the grid, which keeps the bias and variance of the estimates small uniformly over the regions.

\begin{assumption}
\label{ass:angle-design-final}
For \(j=1,2\), there are \(\beta\in(0,1]\), \(C<\infty\), and an open neighbourhood of the grid \(\mathcal G\) with closure in \(\operatorname{int}(\mathcal X_B)\) such that:
\begin{enumerate}[label=(\roman*),nosep,leftmargin=2em]
\item \(\gamma_{j,n}\to\gamma_j\in(0,1)\), and the predictor density \(f_j\) of group \(j\) is \(\beta\)-H\"older, bounded, and bounded away from zero on the neighbourhood;
\item for every grid point \(x\) and predictor value \(u\) in the neighbourhood, \(\|p_j(u,\cdot)-p_j(x,\cdot)\|_H\leq C\|u-x\|^\beta\); joint probabilities of pairs of regions vary continuously, \(\iint\{\int\psi_\theta\psi_{\theta'}\,d(P_{j,u}-P_{j,x})\}^2\,\Omega(d\theta)\Omega(d\theta')\to0\) as \(u\to x\); and \(\int\Var_j\{\psi_\theta(Y^{(j)})\mid X^{(j)}=x\}\,\Omega(d\theta)>0\);
\item the kernel \(K\) is a bounded, Lipschitz, compactly supported probability density, and \(h\to0\), \(nh^p\to\infty\), and \(\sqrt{nh^p}\,h^\beta\to0\).
\end{enumerate}
\end{assumption}

The H\"older bound in (ii) makes the bias of \(\widehat p_j\) of order \(h^\beta\) over all regions, and condition (iii) makes this bias negligible on the \((nh^p)^{-1/2}\) scale, which for \(h=n^{-c}\) holds when \(1/(p+2\beta)<c<1/p\). The continuity condition in (ii) makes the covariance of the smoothed indicators converge to its limit, and positive variance rules out a degenerate limit (\citealp{FanGijbels1996}; see the supplementary materials). Part (ii) is satisfied whenever \(x\mapsto P_{j,x}\) is \(\beta\)-H\"older in total variation and, at each grid point, the regions with conditional probability in \((0,1)\) have positive \(\Omega\)-measure.

The critical values come from the Gaussian limit of the statistic, whose covariance operator at a grid point \(x\) is \(\mathcal C_x=\int K^2(u)\,du\,\{\gamma_2\mathcal C_{1,x}/f_1(x)+\gamma_1\mathcal C_{2,x}/f_2(x)\}\). In group \(j\), the conditional covariance operator \(\mathcal C_{j,x}\) of the region indicators is given by \((\mathcal C_{j,x}g)(\theta)=\int\Cov_j\{\psi_\theta(Y^{(j)}),\psi_{\theta'}(Y^{(j)})\mid X^{(j)}=x\}\,g(\theta')\,\Omega(d\theta')\), and we denote the eigenvalues of \(\mathcal C_x\) by \(\lambda_1(x)\geq\lambda_2(x)\geq\cdots\geq0\). Let \(c_{1-\alpha}^{\mathrm A}\) be the \((1-\alpha)\)-quantile of \(\max_{x\in\mathcal G}\|\mathbb G_x\|_H^2\) for independent centred Gaussian elements \(\mathbb G_x\), \(x\in\mathcal G\), of \(H\) with covariance operators \(\mathcal C_x\); the spectral critical value \(\widehat c_{1-\alpha,n}^{\mathrm A}\) is the \((1-\alpha)\)-quantile of \(\max_{x\in\mathcal G}\sum_\ell\widehat\lambda_\ell(x)\chi_{\ell,x}^2\) for independent \(\chi_1^2\) variables \(\chi_{\ell,x}^2\). Here \(\widehat\lambda_\ell(x)\) are the eigenvalues of the plug-in estimator \(\widehat{\mathcal C}_x\), which centres the weighted indicators within each group and therefore has rank at most \(n_1+n_2-2\) (in the supplementary materials). For an orthonormal basis \((e_\ell)\), the Hilbert--Schmidt norm and trace of an operator \(\mathcal A\) on \(H\) are \(\|\mathcal A\|_{\mathrm{HS}}^2=\sum_\ell\|\mathcal Ae_\ell\|_H^2\) and \(\operatorname{tr}\mathcal A=\sum_\ell\langle\mathcal Ae_\ell,e_\ell\rangle_H\). Theorem~\ref{thm:angle-global-final} gives the null limit of \(T_{A,n}\), the validity of the critical value, and consistency.

\begin{theorem}
\label{thm:angle-global-final}
\label{thm:angle-power-final}
Suppose Assumptions~\ref{ass:angle-geometric-final} and~\ref{ass:angle-design-final} hold, and let \(0<\alpha<1\).
\begin{enumerate}[label=(\roman*),nosep,leftmargin=2em]
\item If \(p_1(x,\cdot)=p_2(x,\cdot)\) \(\Omega\)-almost everywhere at every grid point \(x\in\mathcal G\), then the scaled differences \(\sqrt{nh^p\gamma_{1,n}\gamma_{2,n}}\,(\widehat p_1-\widehat p_2)(x,\cdot)\) converge jointly over \(x\in\mathcal G\) to the Gaussian limits \(\mathbb G_x\) in \(H\), and \(T_{A,n}\rightsquigarrow\max_{x\in\mathcal G}\|\mathbb G_x\|_H^2\overset{d}{=}\max_{x\in\mathcal G}\sum_{\ell\geq1}\lambda_\ell(x)\chi_{\ell,x}^2\). Moreover, \(\|\widehat{\mathcal C}_x-\mathcal C_x\|_{\mathrm{HS}}\to_p0\), \(\operatorname{tr}\widehat{\mathcal C}_x\to_p\operatorname{tr}\mathcal C_x\), \(\widehat c_{1-\alpha,n}^{\mathrm A}\to_pc_{1-\alpha}^{\mathrm A}\), and \(P\{T_{A,n}>\widehat c_{1-\alpha,n}^{\mathrm A}\}\to\alpha\).
\item If the angular discrepancy satisfies \(\mathcal D_A^2(x_0)>0\) at some grid point \(x_0\), then \(P\{T_{A,n}>\widehat c_{1-\alpha,n}^{\mathrm A}\}\to1\). Under Assumption~\ref{ass:angle-ident-final}, this holds whenever \(P_{1,x_0}\ne P_{2,x_0}\).
\end{enumerate}
\end{theorem}

When the angular probabilities agree on the grid, part (i) says the statistic behaves like the largest, over grid points, of chi-square sums weighted by the eigenvalues of \(\mathcal C_x\). Critical values therefore come from the estimated eigenvalues, and the test has asymptotic level \(\alpha\) without resampling. Part (ii) adds that any fixed difference in angular probabilities is detected. Under a determining design, this covers every difference in conditional laws, so the test compares whole covariate-adjusted conditional laws of random objects.

\subsection{Local alternatives}
\label{subsec:angle-local}

To study power against small changes, we let the conditional laws vary with the sample size. In row \(n\) of a triangular array, group \(j\) keeps its predictor density \(f_j\), while its response given \(X^{(j)}=x\) follows \(P^{(n)}_{j,x}\), with angular probabilities \(p^{(n)}_j(x,\theta)=\int\psi_\theta(y)P^{(n)}_{j,x}(dy)\). At each grid point the two groups move towards a common conditional law, and their angular probabilities differ by order \((nh^p)^{-1/2}\). These are Pitman alternatives for the local sample size \(nh^p\). At a grid point \(x\), the drift is the scaled limit of this difference,
\[
d_x=\lim_{n\to\infty}\sqrt{nh^p\gamma_1\gamma_2}\,\{p^{(n)}_1(x,\cdot)-p^{(n)}_2(x,\cdot)\}\in H.
\]
In other words, \(d_x(\theta)\) measures how much more often group~1 than group~2 puts its responses at \(x\) into region \(\theta\), on the scale \((nh^p)^{-1/2}\) on which the test operates. Along the array, \(nh^p\mathcal D_A^2(x)\) converges to the squared norm \(\|d_x\|_H^2\), so a zero drift, \(d_x=0\), means that the groups agree at \(x\) to this order. A local-alternative assumption in the supplementary materials requires that the drifts exist and that Assumption~\ref{ass:angle-design-final} hold uniformly in \(n\) about a nondegenerate common law; the covariance estimates then remain consistent (in the supplementary materials). Under the common law, the groups share one covariance operator, which defines \(\mathcal C_x\), \(\mathbb G_x\), and \(c_{1-\alpha}^{\mathrm A}\) as in Section~\ref{subsec:angle-estimators-final}. The limits and the power under these drifts are given in Theorem~\ref{thm:angle-local}.

\begin{theorem}
\label{thm:angle-local}
\label{cor:angle-local-spectrum}
Suppose Assumption~\ref{ass:angle-geometric-final} and the local-alternative assumption in the supplementary materials hold, and let \(0<\alpha<1\).
\begin{enumerate}[label=(\roman*),nosep,leftmargin=2em]
\item The scaled differences \(\sqrt{nh^p\gamma_{1,n}\gamma_{2,n}}\,(\widehat p_1-\widehat p_2)(x,\cdot)\) converge jointly over the grid points \(x\in\mathcal G\) to \(\mathbb G_x+d_x\) in \(H\), and \(T_{A,n}\rightsquigarrow\max_{x\in\mathcal G}\|\mathbb G_x+d_x\|_H^2\).
\item \(\|\mathbb G_x+d_x\|_H^2\overset{d}{=}\sum_{\lambda_\ell(x)>0}\{\lambda_\ell(x)^{1/2}Z_{\ell,x}+\langle d_x,e_{\ell,x}\rangle_H\}^2+\|d_x^0\|_H^2\), where \((\lambda_\ell(x),e_{\ell,x})\) are eigenpairs of \(\mathcal C_x\), \(Z_{\ell,x}\) are independent \(N(0,1)\), and \(d_x^0\) is the projection of \(d_x\) onto \(\ker\mathcal C_x\).
\item \(\widehat c_{1-\alpha,n}^{\mathrm A}\to_pc_{1-\alpha}^{\mathrm A}\) and \(P\{T_{A,n}>\widehat c_{1-\alpha,n}^{\mathrm A}\}\to P\{\max_{x\in\mathcal G}\|\mathbb G_x+d_x\|_H^2>c_{1-\alpha}^{\mathrm A}\}\).
\end{enumerate}
\end{theorem}

By parts (i) and (ii), small changes shift each Gaussian limit by its drift \(d_x\), which makes the weighted chi-square terms noncentral and adds a constant. Part (iii) gives the limiting power. It equals \(\alpha\) when all drifts vanish and, by Anderson's inequality, exceeds \(\alpha\) otherwise, so the test is asymptotically unbiased. Scaling the drifts up drives the power to one; hence changes of order \((nh^p)^{-1/2}\), or \(n^{-(1-cp)/2}\) when \(h=n^{-c}\), are detected. Because the angular statistics are asymptotically independent of those in Sections~\ref{sec:mean-variance-test} and~\ref{sec:residual-test}, the three tests combine with pointwise asymptotic family-wise error control (in the supplementary materials).

\section{Simulation studies}
\label{sec:simulations}

We study size and power in three geometries: (a) distributions on the line under the Wasserstein metric, which is flat and infinite-dimensional; (b) \(3\times3\) positive-definite matrices under the log-Cholesky metric, flat and finite-dimensional, as in Section~\ref{sec:data-analysis}; and (c) compositions on the positively curved square-root sphere. In each geometry, one alternative changes the adjusted targets and risks, one only the radial shape, and one only the direction. Each proposed test is set against its closest competitor, and the angular test is run in all three scenarios.
\phantomsection\label{sec:sim-common}%
We generate two independent groups of equal sizes \(n_1=n_2\in\{50,100,200,300,400\}\), with \(X\sim\operatorname{Unif}(0,1)\), and use 1000 repetitions for each scenario and sample size in the main size and power experiments, at a nominal significance level of 0.05. The groups are compared at the predictor values \(\mathcal G=\{0.25,0.50,0.75\}\). Global Fr\'echet regression uses a fixed geometry-specific feature map, whereas the radial-scale and angular-probability
estimators smooth only the scalar predictor. For the radial test, we estimate the target and scale from an additional, independent training sample of \(N_j=\lceil n_j^{1.6}\rceil\) observations per group.

The mean--variance test is compared with adjusted distance-based redundancy analysis \citep[dbRDA;][]{McArdleAnderson2001}, which tests for group differences in mean response coordinates after adjustment, and the radial test with a Cram\'er--von Mises permutation test \citep[CvM;][]{Anderson1962} on the same fitted residuals. For the angular test, the competitor is random-feature conditional independence testing \citep[RCIT;][]{StroblZhangVisweswaran2019}, which asks whether group membership and the response representation are independent given the predictor. Unadjusted Fr\'echet ANOVA and maximum mean discrepancy (MMD) \citep{DubeyMuller2019,GrettonEtAl2012} serve as marginal comparisons. We report the main results here; Section~\ref{sec:supp-computation} gives the complete designs and further numerical studies for each geometry.

\subsection{Geometry (a): Distributions under the Wasserstein metric}
\label{sec:sim-wasserstein}

Here the responses are distributions on \(\mathbb R\) with finite second moments, under the Wasserstein distance \citep{PanaretosZemel2019}
\(d(\mu,\nu)=[\int_0^1\{F_\mu^{-1}(u)-F_\nu^{-1}(u)\}^2\,du]^{1/2}\),
where \(F_\mu^{-1}(u)=\inf\{t\in\mathbb R:\mu(-\infty,t]\geq u\}\) is the quantile function of \(\mu\). %, so that the squared quadratic Wasserstein distance between two responses with quantile functions \(Q_1\) and \(Q_2\) is the average squared difference \(201^{-1}\sum_{r=1}^{201}\{Q_1(u_r)-Q_2(u_r)\}^2\).
We identify each distribution with its quantile function in \(L_2(0,1)\), with norm \(\|\cdot\|\), and generate
\[
Y_{ig}=m_g(X_{ig})+\sigma_g(X_{ig})\Delta_{ig},\qquad E(\Delta_{ig}\mid X_{ig})=0,\qquad E(\|\Delta_{ig}\|^2\mid X_{ig})=1,
\]
where \(m_g(x)\) is the target quantile function of group \(g\) and \(\sigma_g(x)>0\) its scale. By construction, \(m_g(x)\) and \(\sigma_g^2(x)\) are the conditional Fr\'echet mean and variance, and the global fits recover them because \eqref{eq:global-frechet-correct} holds for their features. The deformation \(\Delta_{ig}\) takes values in a fixed four-dimensional span of quantile directions. Its squared norm sets the standardised radius and its direction the residual direction, and a small auxiliary term gives it a density on the span. No isotonic correction is needed: the baseline target is steeper than every deformation, so each \(Y_{ig}\) is nondecreasing. We store each response as 201 equally weighted atoms at the levels \((r-1/2)/201\), where \(d\) is computed exactly. The mean--risk alternative changes \(m_2\) and \(\sigma_2\). The radial alternative gives group 2 a core-and-tail mixture with mean one in place of the uniform squared-radius law. Under the directional alternative, the groups concentrate along perpendicular axes that rotate with the predictor; a random sign keeps the target fixed, and orthogonality keeps the radial law. Section~\ref{sec:sim-wass-supp} lists the basis functions, coefficients, mixture law, and 96 angular regions.

\begin{figure}[!tb]
\centering
\includegraphics[width=\textwidth]{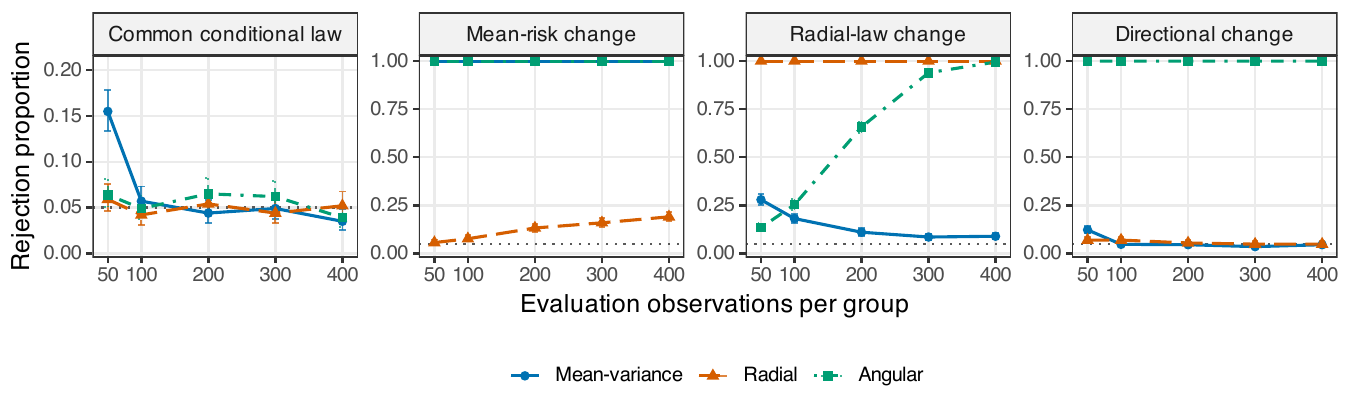}
\caption{Rejection proportions, with 95\% Wilson intervals, of the proposed tests for Wasserstein responses; each proportion is power only where the null hypothesis of its test is false. A dotted line marks 0.05, and the common-null panel is magnified.}
\label{fig:wass-proposed-size-power}
\end{figure}

Figure~\ref{fig:wass-proposed-size-power} shows the rejection proportions against the number of evaluation observations per group, one panel per scenario. Under the common null they stay near 0.05: at \(n_j=400\), they are 0.035 for the mean--variance test, 0.052 for the radial test, and 0.039 for the angular test. In each other panel, the test aimed at that change (mean--risk, radial, or directional) rejects in at least 0.999 of repetitions at every sample size. The angular test, which compares entire conditional laws, also detects every mean--risk change, and its power against the radial change reaches 0.995 at \(n_j=400\).

\begin{figure}[!tb]
\centering
\includegraphics[width=\textwidth]{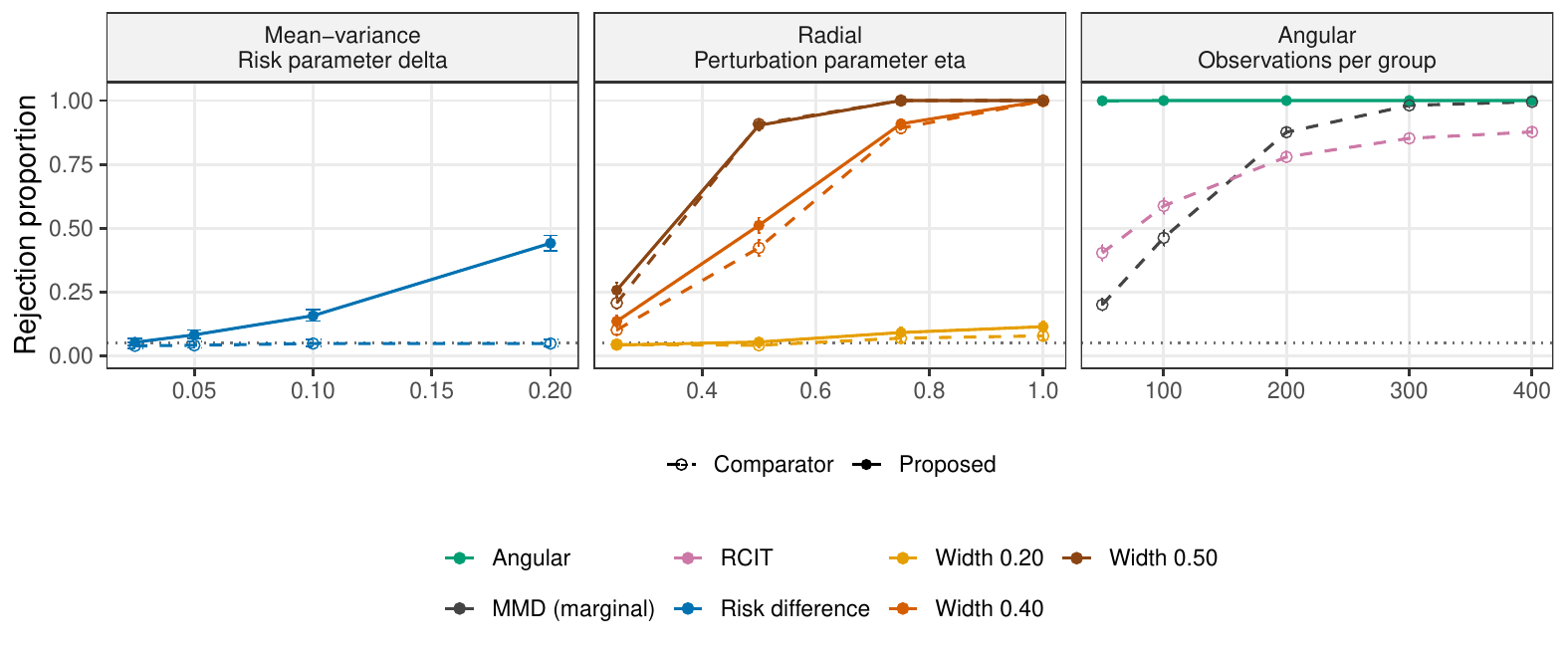}
\caption{Wasserstein comparisons for proportional risk change \(\delta\), radial strength \(\eta\) and normalised width \(w\), and directional change. Solid curves are the proposed tests and dashed curves their competitors; radial and CvM also use the training sample. Section~\ref{sec:sim-test12-sensitivity} defines the perturbations.}
\label{fig:wass-test12-sensitivity}
\end{figure}

Figure~\ref{fig:wass-test12-sensitivity} turns to weaker changes and sets each proposed test against its closest competitor. In the left panel, at \(n_j=400\), the mean--variance power climbs with the risk change \(\delta\) to 0.441 at \(\delta=0.20\), while dbRDA, which compares coordinate means, stays near 0.05. In the middle panel, the radial test matches CvM for broad radial changes and outperforms it for local ones, 0.511 against 0.423 at width 0.40 and \(\eta=0.50\). The gain comes from its Kolmogorov--Smirnov component, which picks up the largest residual difference. In the right panel, the angular test detects the directional change in at least 0.999 of repetitions from \(n_j=50\) on, while RCIT rejects in 0.403 at \(n_j=50\) and marginal MMD nears one only from \(n_j=300\).

\subsection{Geometry (b): Positive-definite matrices}
\label{sec:sim-spd-main}

Geometry (b) uses the response space of the application, namely \(3\times3\) positive-definite matrices under the log-Cholesky metric \citep{Lin2019}, and the responses are generated as in geometry (a) in its isometric coordinates (Section~\ref{sec:sim-spd-supp}). At \(n_j=400\), the common-null rejection proportions are 0.062, 0.035, and 0.029, and each test detects its targeted alternative in every repetition (Table~\ref{tab:sim-operating}). Against weaker changes, the mean--variance and radial tests detect risk-only changes (\(\delta=0.20\)) and local radial changes (width 0.20, \(\eta=1\)) in 0.924 and 0.414 of repetitions, respectively, against 0.042 for dbRDA and 0.182 for CvM. The angular test detects the directional change in every repetition from \(n_j=50\) on (Figures~\ref{fig:supp-all-methods}, \ref{fig:supp-t12-mv}, and~\ref{fig:supp-t12-radial}).

\subsection{Geometry (c): Compositional responses}
\label{sec:sim-comp-main}

Geometry (c) adds positive curvature. The square root maps three-part compositions to the positive orthant of the unit sphere \citep{ScealyWelsh2011}, which satisfies Assumption~\ref{ass:angle-geometric-final}, and the exponential map at the target generates the responses (Section~\ref{sec:sim-comp-supp}). Here the common-null rejection proportions at \(n_j=400\) are 0.050, 0.062, and 0.051, and again each test detects its targeted alternative in every repetition. The mean--variance and radial tests detect risk-only changes (\(\delta=0.20\)) and local radial changes (width 0.20, \(\eta=1\)) in 0.995 and 0.475 of repetitions, against 0.040 for dbRDA and 0.205 for CvM. The angular test detects the directional change in 0.965 of repetitions at \(n_j=50\), against 0.718 for RCIT (Figures~\ref{fig:supp-all-methods}, \ref{fig:supp-t12-mv}, and~\ref{fig:supp-t12-radial}).

%\FloatBarrier

\section{Application: ADNI2 diffusion-tensor analysis}
\label{sec:data-analysis}

DTI data record white-matter degeneration across normal ageing, cognitive impairment, and Alzheimer's disease \citep{BasserMattielloLeBihan1994,Liu2011}. Voxelwise comparisons of rotation-invariant scalars such as fractional anisotropy \citep{Smith2006} discard diffusion orientation and create multiplicity over tens of thousands of voxels, while entrywise analysis of covariance ignores the positive-definite cone \citep{PennecFillardAyache2006}. To avoid these problems, we treat each whole left-corticospinal-tract field as one random object and compare its covariate-adjusted distribution across groups.

\phantomsection\label{subsec:da-data}%
We use the baseline diffusion tensor scans of the ADNI2 study, whose cohort consists of five diagnostic groups: cognitively normal (CN), significant memory concern (SMC), early mild cognitive impairment (EMCI), late mild cognitive impairment (LMCI), and Alzheimer's disease (AD). After merging the SMC, EMCI, and LMCI groups into one cognitive impairment (CI) group, the cohort comprises 169 subjects, with 101 in the CI group (group 1), 29 in the CN group (group 2), and 39 in the AD group (group 3).

The left corticospinal tract in the ADNI2 data contains approximately $42{,}000$ voxels; after we discard the voxels with near-singular tensor observations (i.e., with minimum eigenvalue $ \leq 10^{-15}$), $40{,}998$ voxels are retained.
The response of subject $i$ in group $j$ is the whole tensor field $Y_{ij}=\{Y_{ij}(v)\}_{v=1}^{V}$ over the $V=40{,}998$ retained voxels, where each $Y_{ij}(v)$ is a $3 \times 3$ positive-definite matrix; that is, each subject contributes a single random object.
We equip the tensors with the log-Cholesky metric $d_{\mathrm{LC}}$ of \citet{Lin2019} and the fields with the $\ell_2$-combined distance
$
{d^*}^2(Y,Y') = \sum_{v=1}^{V} d_{\mathrm{LC}}^2\{Y(v),Y'(v)\}.
$
This geometry retains both the magnitude and the orientation of diffusion. Geodesics, Fr\'echet means, and global Fr\'echet regression targets are also valid tensors without a projection back onto the cone, because every coordinate vector corresponds to a positive-definite matrix.
To adjust for demographic and genetic confounding, we consider 19 predictors: age, sex, and 17 single-nucleotide polymorphisms selected from 357 markers in 33 genes by distance-covariance screening \citep{YanEtAl2025}. The low, medium, and high profiles are the observed predictor vectors whose norms are at the 10th, 50th, and 90th percentiles.
Since sex and the polymorphisms are discrete, the residual scale is fitted by a Nadaraya--Watson estimator with discrete product kernels, and the angular test replaces kernel weighting for a predictor with a Lebesgue density by ten equally weighted nearest neighbours in the predictor space.

\begin{figure}[!htb]
\centering
\includegraphics[width=.7\textwidth]{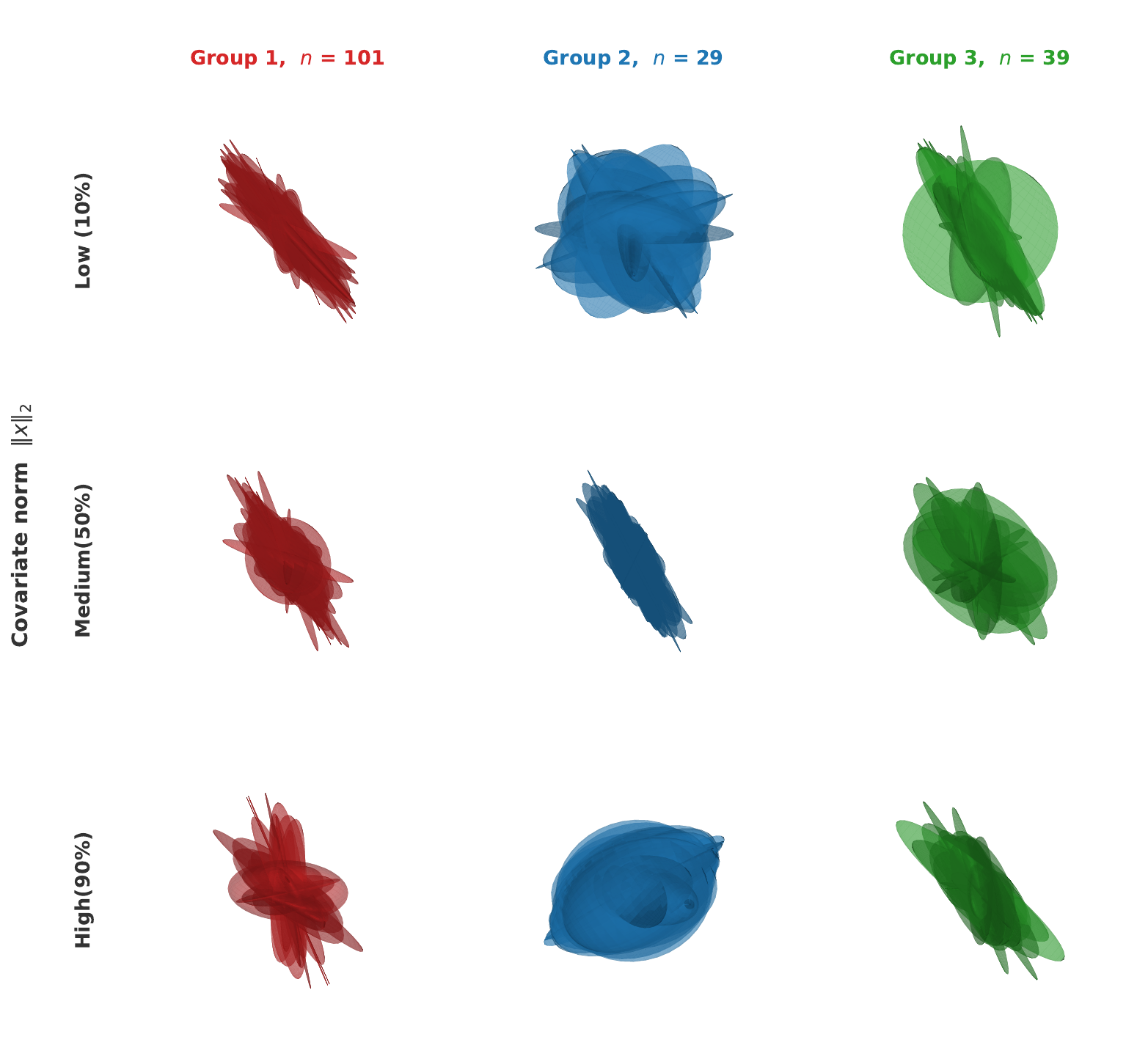}
\caption{Fitted log-Cholesky Fr\'echet regression targets at five selected left-corticospinal-tract voxels, trace-normalised, which separates shape and orientation from overall diffusivity, with a common display scale.  Columns: cognitive impairment (101 subjects), cognitively normal (29), and Alzheimer's disease (39); rows: low, medium, and high covariate profiles.}
\label{fig:ellipsoid_glyph}
\end{figure}

\phantomsection\label{subsec:da-test1}%
Figure~\ref{fig:ellipsoid_glyph} shows fitted targets at five tract voxels. Cognitive-impairment glyphs are prolate and aligned at low and medium profiles, with more varied orientations at the high profile. Cognitively normal glyphs are prolate at the medium profile and oblate or near-spherical at the low and high profiles, with distinct axes at the high profile, whereas Alzheimer's disease glyphs shift from mixed shapes to aligned prolate shapes at the high profile. These orientation differences are invisible to fractional anisotropy, which is rotation invariant. The whole-field mean--variance test has tail area zero to numerical precision at each profile, and location contributes 71\%--92\% of the statistic (Table~\ref{tab:adni-summary}).

\phantomsection\label{subsec:da-test2}%
We next compare the radial variation around the groupwise targets. As there is no separate training sample, the targets and scales are fitted on all subjects; since the log-Cholesky field has Euclidean coordinates, the fitting then adds a Gaussian term to the limit, as in the single-sample theory in the supplementary materials. For this reason, we use a plug-in Gaussian reference with pooled centring (Section~\ref{subsec:da-implementation}). The Kolmogorov--Smirnov and Cram\'er--von Mises statistics equal 2.640 and 0.473, with tail areas 0.003 and 0.066, respectively. As mentioned earlier, standardised radial residuals have conditional mean one, so the difference concerns radial shape beyond location and scale. The supremum statistic gives stronger evidence than the integrated one, which indicates that the difference is concentrated at a few thresholds (Section~\ref{subsec:supp-da-residual}).

\phantomsection\label{subsec:da-test3}%
The angular test gives tail areas 0.576, 0.266, and 0.303 at the low, medium, and high profiles. Pairwise maps of angular probabilities (Figure~\ref{fig:fingerprint}) show localised contrasts involving Alzheimer's disease at all three profiles and a similarity between the cognitive impairment and cognitively normal groups at the medium profile.

\phantomsection\label{subsec:da-synthesis}%
Holm's step-down adjustment covers the seven reported tests, with the Kolmogorov--Smirnov statistic prespecified for the radial test. Its adjusted tail areas are 0 for the mean--variance test, 0.012 for the radial test, and 0.798 for the angular test at every profile (Figure~\ref{fig:simrec-evidence-map}). Along the left corticospinal tract, the diagnostic groups thus differ in their adjusted tensor fields (Figure~\ref{fig:ellipsoid_glyph}) and in radial variation concentrated at a few thresholds.

%\FloatBarrier

\section{Discussion}
\label{sec:discussion}
 Using only distances, geodesics, and angles, we extend covariate-adjusted homogeneity testing to random objects in metric spaces; our first two tests attribute a group difference to adjusted location and risk or to radial shape, and the third compares the conditional laws through probabilities of angular regions.

We adjust for covariates in the first two tests through global Fr\'echet regression, whose targets and risks are conditional Fr\'echet means and variances under \eqref{eq:global-frechet-correct}. Replacing it by local Fr\'echet regression \citep{PetersenMuller2019,ChenMuller2022} or single-index Fr\'echet regression \citep{BhattacharjeeMuller2023} would let us drop the prespecified predictor features. To extend Theorem~\ref{thm:mv-pointwise} and the radial rate conditions to these fits, we need a risk expansion that accounts for their nonparametric estimation error, which we plan to develop in future work.

We develop the angular theory on a fixed finite grid of predictor values. Growing or data-adaptive grids, combined with dimension reduction for metric-space responses \citep{VirtaLeeLi2022} or with nearest-neighbour smoothing, would let us carry the angular comparison to continuous and high-dimensional predictors. We also conjecture that statistics integrating the angular discrepancy over the predictor region permit faster smoothing rates, as the integrated squared error does for multivariate density estimators \citep{Hall1984}.

\section*{Data and code}
{\small\setstretch{1}
The Appendix gives the simulation designs with results for all competitors, unequal predictor distributions, and weaker alternatives (Section~\ref{sec:supp-computation}), and details of the ADNI2 analysis (Section~\ref{sec:supp-data-analysis}). Proofs, auxiliary results, and sufficient conditions for the assumptions are given in the supplementary materials. ADNI data are available through its data-use procedures at adni.loni.usc.edu.  The R code and protocols for reproducing the results are available at \url{https://github.com/Satarupa3671/DTI-Frechet-Supervised-Testing}.
\par}

\section*{Acknowledgement}
{\small\setstretch{1}
Data collection and sharing for this project was funded by the Alzheimer's Disease Neuroimaging Initiative (ADNI) (National Institutes of Health Grant U01 AG024904) and DOD ADNI (Department of Defense award number W81XWH-12-2-0012). ADNI is funded by the National Institute on Aging, the National Institute of Biomedical Imaging and Bioengineering, and through generous contributions from the following: AbbVie, Alzheimer's Association; Alzheimer's Drug Discovery Foundation; Araclon Biotech; BioClinica, Inc.; Biogen; Bristol-Myers Squibb Company; CereSpir, Inc.; Cogstate; Eisai Inc.; Elan Pharmaceuticals, Inc.; Eli Lilly and Company; EuroImmun; F. Hoffmann-La Roche Ltd and its affiliated company Genentech, Inc.; Fujirebio; GE Healthcare; IXICO Ltd.; Janssen Alzheimer Immunotherapy Research \& Development, LLC.; Johnson \& Johnson Pharmaceutical Research \& Development LLC.; Lumosity; Lundbeck; Merck \& Co., Inc.; Meso Scale Diagnostics, LLC.; NeuroRx Research; Neurotrack Technologies; Novartis Pharmaceuticals Corporation; Pfizer Inc.; Piramal Imaging; Servier; Takeda Pharmaceutical Company; and Transition Therapeutics. The Canadian Institutes of Health Research is providing funds to support ADNI clinical sites in Canada. Private sector contributions are facilitated by the Foundation for the National Institutes of Health (www.fnih.org). The grantee organization is the Northern California Institute for Research and Education, and the study is coordinated by the Alzheimer's Therapeutic Research Institute at the University of Southern California. ADNI data are disseminated by the Laboratory for Neuro Imaging at the University of Southern California. Dr. Bandyopadhyay's research is partially supported by grants R01DE031134 and R21DE031879 from the United States National Institutes of Health. The authors also acknowledge partial research support from grants R01DE031134 and R21DE031879 from the United States National Institutes of Health.
\par}

{
	\setstretch{.8}%\setlength{\bibsep}{2pt plus 1pt}
	%\singlespacing
	\bibliographystyle{apalike}
	\bibliography{ref_jrssb}
}

\clearpage
\appendix
\setcounter{section}{0}\setcounter{equation}{0}\setcounter{figure}{0}\setcounter{table}{0}
\counterwithout{equation}{section}
\renewcommand{\theequation}{S.\arabic{equation}}
\renewcommand{\thesection}{S.\arabic{section}}
\renewcommand{\thesubsection}{S.\arabic{section}.\arabic{subsection}}
\renewcommand{\thetable}{S.\arabic{table}}
\renewcommand{\thefigure}{S.\arabic{figure}}
\makeatletter
\counterwithout{theorem}{section}\setcounter{theorem}{0}
\let\c@proposition\c@theorem\let\c@lemma\c@theorem\let\c@corollary\c@theorem\let\c@assumption\c@theorem\let\c@remark\c@theorem
\makeatother
\renewcommand{\thetheorem}{S.\arabic{theorem}}\renewcommand{\theproposition}{S.\arabic{theorem}}\renewcommand{\thelemma}{S.\arabic{theorem}}
\renewcommand{\thecorollary}{S.\arabic{theorem}}\renewcommand{\theassumption}{S.\arabic{theorem}}\renewcommand{\theremark}{S.\arabic{theorem}}
\begin{center}{\large\bf Appendix}\end{center}

Numbers with the prefix S refer to this Appendix. Section~\ref{sec:supp-computation} gives the simulation designs and further results, and Section~\ref{sec:supp-data-analysis} the details of the ADNI2 analysis. Proofs, auxiliary results, and sufficient conditions for the assumptions are given in the supplementary materials.

\setstretch{1.5}
\section{\texorpdfstring{Simulation designs and additional results}{Simulation designs and additional results}}
\label{sec:supp-computation}
\renewcommand{\topfraction}{.9}\renewcommand{\bottomfraction}{.8}
\renewcommand{\textfraction}{.07}\renewcommand{\floatpagefraction}{.7}
\setcounter{topnumber}{3}\setcounter{bottomnumber}{2}\setcounter{totalnumber}{5}

In the simulations of Section~\ref{sec:simulations} the generating targets and squared scales are the conditional Fr\'echet means and variances, so the truth of every null hypothesis is known. Each alternative changes one component of the conditional law (the target and risk, the radial law, or the law of the residual direction) and keeps the other two equal.

\subsection{Common design and implementation}
\label{sec:sim-common-implementation}

The balanced experiments use the two groups, predictor law, evaluation sizes \(n_j\), level, and grid \(\mathcal G\) of Section~\ref{sec:simulations}, with \(n=2n_j\). Global Fr\'echet fits use a fixed feature vector \(\Phi(X)\), given below for each geometry, and the radial scale and the angular probabilities are smoothed over the raw scalar predictor. The mean--variance statistics \(Q_{M,n}\) and \(Q_{V,n}\) use the groupwise and pooled global fits and the plug-in influence functions given in the supplementary materials. Their critical value is the multiplier reference of Theorem~\ref{thm:mv-pointwise}(ii) with \(\mathcal X_B=\mathcal G\), from 1200 Gaussian draws of the risk influence functions taken jointly over the grid. Only these functions enter, because \(Q_{M,n}(x)=o_p(1)\) under equal targets.

The radial test fits its target and scale on an independent training sample of \(N_j=\lceil n_j^{1.6}\rceil\) observations per group, that is, \(N_j=523\), 1585, 4805, 9192, and 14565. The scale is an Epanechnikov local-linear fit with bandwidth \(b_j=(\log N_j/N_j)^{1/5}\), floored at \(N_j^{-1}\) for distributions and at \(N_j^{-3/2}\) for matrices and compositions, and the residuals \(\widehat\varepsilon_{ij}\) are neither trimmed nor centred. The critical value of \(T_n^{\mathrm R}\) comes from 20000 draws of the projected Brownian bridges on 8192 equal intervals, each path serving both the Kolmogorov--Smirnov and the Cram\'er--von Mises component.

For the angular test, \(\Omega\) is the uniform law on a finite set \(\Theta\) of regions \(\theta=(t,a,r)\), fixed from the data-generating mechanism before any data are drawn. The kernel weights in \(\widehat p_j\) are normalised Epanechnikov weights with bandwidth \(h=c_An_j^{-2/5}\), where the constant \(c_A\) depends on the geometry. The covariance operator is estimated from the within-group centred indicators, and the critical value from 5000 draws of the grid maximum of the weighted chi-square sums. Generalised inverses use a singular-value decomposition with relative tolerance \(10^{-10}\), and the global regressions carry no ridge penalty. Critical values are order statistics of the reference draws, and a tail area from \(B\) reference draws, \(b\) of which are at least the observed statistic, is \((1+b)/(1+B)\).

Adjusted distance-based redundancy analysis (dbRDA) fits the predictor-basis model in prespecified coordinates and tests the group effect, with all group-by-basis interactions, by a partial pseudo-\(F\) statistic and 999 Freedman--Lane permutations of reduced-model residuals. The Cram\'er--von Mises permutation test (CvM) applies 999 label permutations to the fitted residuals of the radial test without refitting, so the two tests differ only in their statistic and reference law.

Random-feature conditional independence testing (RCIT) uses five random features per tested variable, 100 conditioning features, ridge \(10^{-10}\), and the Hall--Buckley--Eagleson three-moment approximation. The maximum mean discrepancy (MMD) test uses 64 random Gaussian-kernel features, a median-distance bandwidth, and 1200 spectral draws, and Fr\'echet analysis of variance (ANOVA) uses its asymptotic chi-square law. Coordinate-based competitors use weighted quantiles, log-Cholesky coordinates, and square-root compositions; the first two are isometric for the response metric, and the third gives the chordal distance on the sphere.

\subsection{Monte Carlo protocol}
\label{sec:sim-numerical-protocol}

Each balanced and unequal-predictor cell has 1000 repetitions, the profiles of scaled statistics use 100 per geometry, and the sensitivity study of Section~\ref{sec:sim-test12-sensitivity} uses 1000. Training and evaluation samples are independent, and methods shown in one panel use the same evaluation samples, with separate random-number streams for their permutation and multiplier draws. For a rejection proportion \(\widehat p\) over \(R\) repetitions we report the standard error \(\{\widehat p(1-\widehat p)/R\}^{1/2}\) and the 95\% Wilson interval. For two methods on matched repetitions, the standard error is the standard deviation of the difference of their rejection indicators divided by \(\sqrt R\). We also divide each statistic by its own 95\% reference quantile, pointwise in \(x\) for the mean--variance and angular tests, so that a scaled statistic above one is a rejection at level 0.05. All simulations were run in R version 4.6.1 (2026-06-24) on x86\_64 Linux.

\subsection{Distributions under the Wasserstein metric}
\label{sec:sim-wass-supp}

Distributions on the line give a flat, infinite-dimensional space with explicit conditional Fr\'echet means and variances. We generate \(Y=m_g(X)+\sigma_g(X)\Delta\) in group \(g\in\{1,2\}\) as in Section~\ref{sec:sim-wasserstein}, with independent radius and direction of \(\Delta\). Each response is stored as 201 equally weighted ordered atoms at the levels \(u_r=(r-1/2)/201\), so the squared Wasserstein distance between stored distributions with quantile functions \(Q_P\) and \(Q_Q\) is exactly \(201^{-1}\sum_r\{Q_P(u_r)-Q_Q(u_r)\}^2\). Weighted Gram--Schmidt orthonormalisation gives \(v_1,v_2\) from \(\sin(2\pi u)\) and \(\sin(4\pi u)\), \(e_3=1\), and \(e_4\) from the residual of \(u-1/2\), and we take
\[
\Delta=\sqrt{1-0.04^2}\,R(\cos\vartheta\,v_1+\sin\vartheta\,v_2)+0.04(\xi_3e_3+\xi_4e_4)/\sqrt2,
\]
with \(\xi_3,\xi_4\) independent \(\operatorname{Unif}(-\sqrt3,\sqrt3)\) variables, independent of the radius \(R\) and the angle \(\vartheta\). The baseline target and scale are
\[
\begin{split}
m_0(x,u)&=1.50x+0.25\sin(2\pi x)+\{18+0.50\cos(2\pi x)\}(u-1/2)\\
&\quad+0.16\sin(2\pi x)v_1(u)+0.10\cos(2\pi x)v_2(u),\qquad\sigma_0(x)=0.20+0.03\sin^2(2\pi x).
\end{split}
\]
Since \(\Delta\) is sign-symmetric with \(E\|\Delta\|^2=1\), \(m_g(x)\) and \(\sigma_g^2(x)\) are the conditional Fr\'echet mean and variance. Under the null, both groups use \(m_0\), \(\sigma_0\), uniform \(\vartheta\), and \(R^2\sim\operatorname{Unif}(0.70,1.30)\).

Under the mean--risk change, group 1 keeps the baseline, while \(m_2(x,u)=m_0(x,u)+1.05+0.15\cos(2\pi x)+\{0.32+0.06\sin(2\pi x)\}v_1(u)\) and
\(\sigma_2(x)=0.34+0.03\cos^2(2\pi x)\); both groups use \(R^2\sim\operatorname{Unif}(0.65,1.35)\) and uniform directions, so their standardised radial residuals have one law. The radial change keeps targets, scales, and uniform directions common. Group 1 has \(R^2\sim\operatorname{Unif}(0.68,1.32)\), and group 2 a mixture, with weights 0.82 and 0.18, of uniform laws centred at \(0.30^2\) and \(\{1-0.82(0.30)^2\}/0.18\) with half-widths 0.02 and 0.05, whose mean is still one. The directional change keeps the null targets, scales, and radii but sets \(\vartheta_{ig}=\pi/8+\pi X_{ig}/2+(g-1)\pi/2+\epsilon_{ig}+B_{ig}\pi\), with \(\epsilon_{ig}\sim N(0,0.06^2)\) and \(B_{ig}\) equiprobable on \(\{0,1\}\). The groups then spread along orthogonal, sign-symmetric axes that turn with the predictor, so targets, risks, and radial laws agree while the conditional laws differ. The small \((e_3,e_4)\) term has the same law in both groups in every scenario.

The global fits use \(\Phi(x)\) with components \(x\), \(\sin2\pi x\), \(\cos2\pi x\), \(x^2\), \(x\sin2\pi x\), \(x\cos2\pi x\), \(\sin4\pi x\), \(\cos4\pi x\), and \(\cos8\pi x\), which make \eqref{eq:global-frechet-correct} hold in every scenario, including the unequal-predictor design. Indeed, \(E(\Delta\mid X)=0\) and \(E\|\Delta\|^2=1\) give \(E_g\{d^2(Y,\omega)\mid X=x\}=\|m_g(x)\|^2+\sigma_g^2(x)-2\langle m_g(x),\omega\rangle+\|\omega\|^2\) for every quantile function \(\omega\), with \(E_g\) the expectation in group \(g\). The coordinates of \(m_g(x)\) are linear in \(1\), \(x\), \(\sin2\pi x\), and \(\cos2\pi x\), so the loss is affine in these functions, their pairwise products, and \(\sin^4(2\pi x)\) or \(\cos^4(2\pi x)\), all of which \(\{1,\Phi(x)^\top\}\) spans; fixed centring and orthonormalisation preserve this span. The ten functions are linearly independent on \([0,1]\) and every predictor density in our designs is bounded below, so \(\Phi(X)\) has a positive definite covariance and needs no ridge penalty.

The mean--variance and radial tests minimise over the totally bounded intersection of the monotone cone, the four-dimensional span of the response directions, and an open coefficient ball containing every generating support and population target with a positive margin. Uniform convergence of the fixed-basis fits and the monotonicity margin of the targets put the unrestricted fits inside this set with probability tending to one, and there the computed and restricted minimisers coincide.

The angular design places anchors at the baseline targets \(m_0(x,\cdot)\), \(x\in\mathcal G\), with eight equally spaced probe directions in the \((v_1,v_2)\)-plane at displacement 0.28. With thresholds \(\{\pi/8,\pi/4,3\pi/8,\pi/2\}\) they give 96 regions, and \(c_A=1.25\). In this flat space the law-of-cosines angle equals the Alexandrov angle, and the probes lie in the plane in which the residual directions vary.

\begin{figure}[!htbp]
\centering
\begin{minipage}[c]{.66\linewidth}
\includegraphics[width=\linewidth]{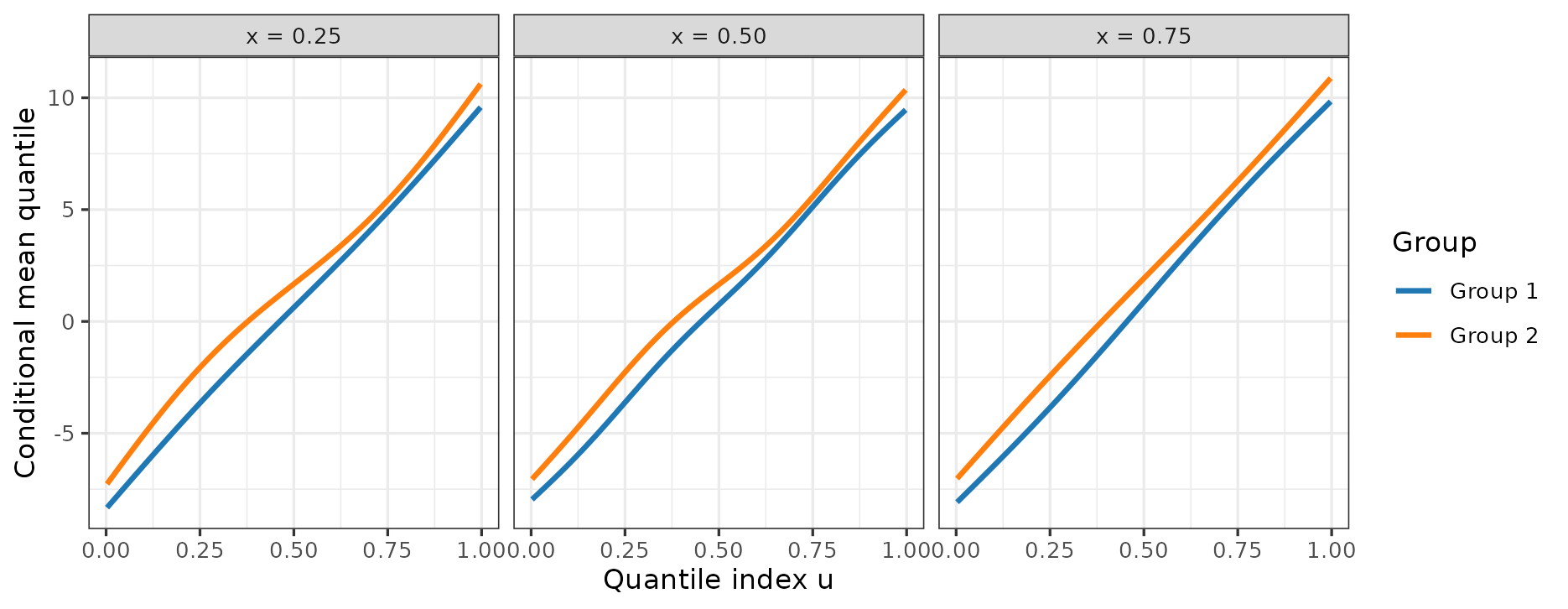}
\end{minipage}\hfill
\begin{minipage}[c]{.32\linewidth}
\includegraphics[width=\linewidth]{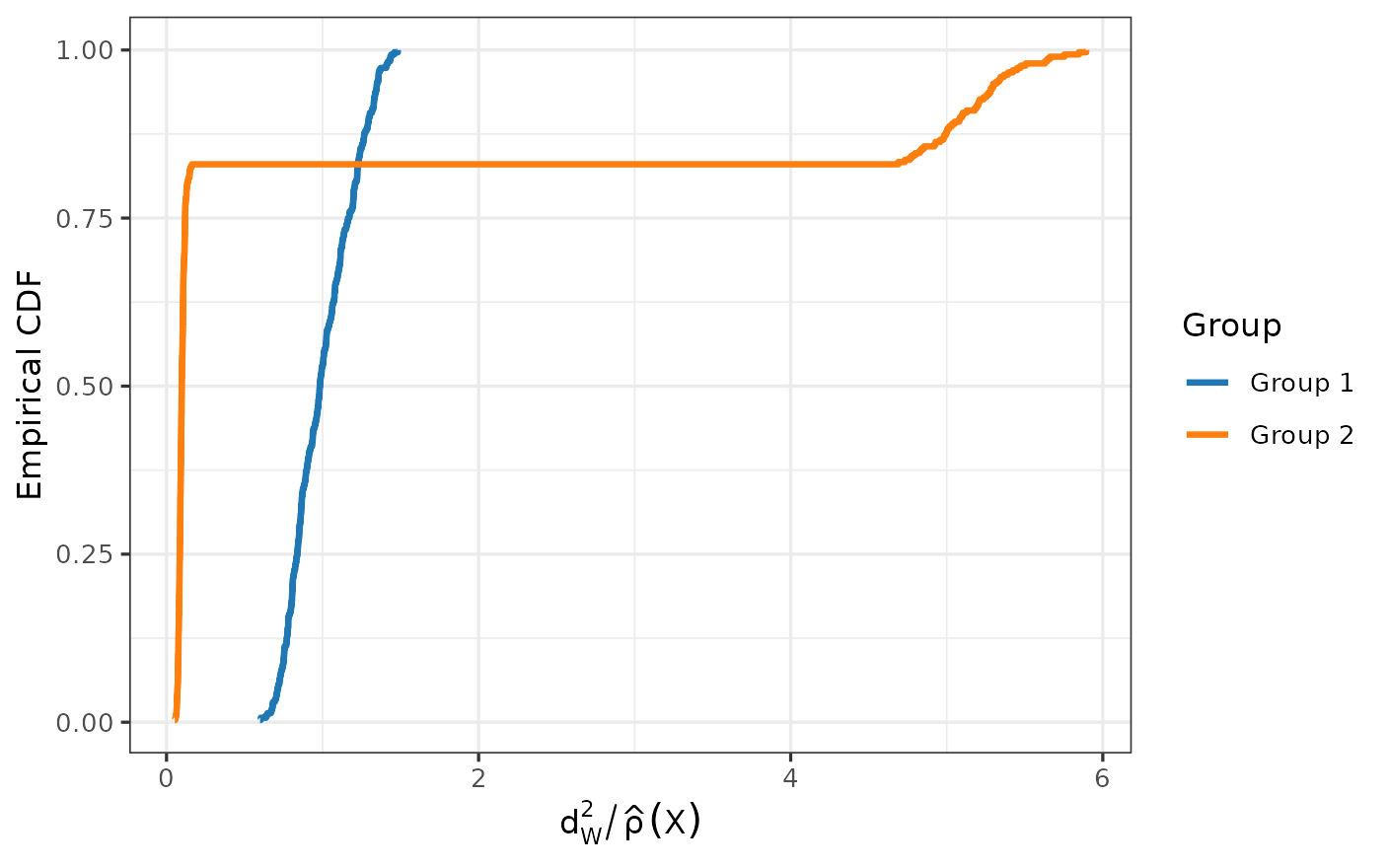}
\end{minipage}
\par\medskip
\includegraphics[width=.94\linewidth,height=.18\textheight,keepaspectratio]{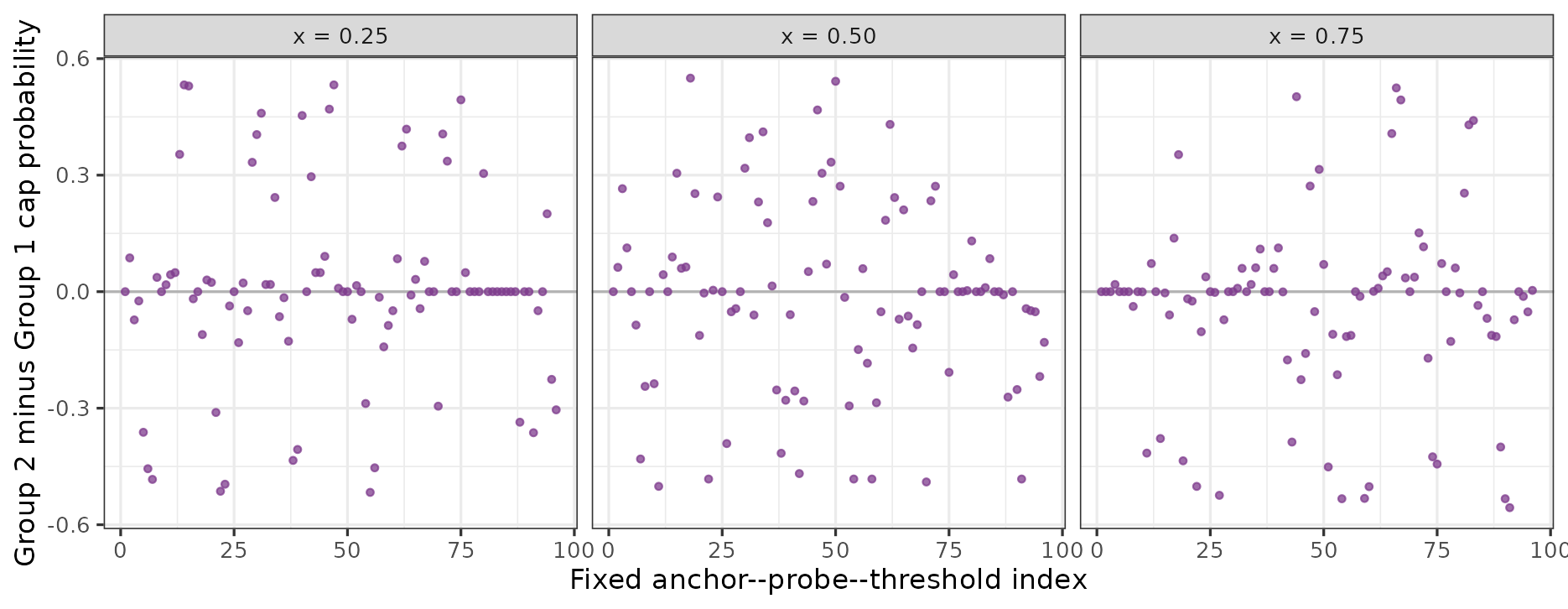}
\caption{Wasserstein scenarios. Top: target quantile functions of the two groups (blue and orange) at three predictor values under the mean--risk change, and distribution functions of standardised radial residuals under the radial change. Bottom: angular-probability contrasts, group 2 minus group 1 (purple), under the directional change at \(x=0.25,0.50,0.75\). Radial and angular panels use \(n_j=300\) evaluation observations per group, and the radial panel \(N_j=9192\) training observations per group.}

\label{fig:wass-feature-progression}
\end{figure}

Figure~\ref{fig:wass-feature-progression} confirms that the design separates the three components of the law. The target quantile functions differ under the mean--risk change, the laws of standardised radial residuals under the radial change, and only the angular probabilities under the directional change.

Table~\ref{tab:sim-operating} reports rejection proportions at \(n_j=400\) in all three geometries, and Figure~\ref{fig:supp-all-methods} traces power over all evaluation sizes. Each proposed test has rejection proportion 1.000 against its targeted alternative. The angular test on raw responses also detects mean--risk shifts in all geometries and radial shifts for distributions and compositions, because these changes alter the conditional laws it compares. dbRDA compares coordinate means; it matches the mean--variance test under the mean--risk change and stays near 0.05 under the radial and directional changes, which leave those means fixed. CvM, applied to the same residuals, matches the radial test against the strong radial change.

\begin{figure}[!htbp]
\centering
\includegraphics[width=.86\linewidth]{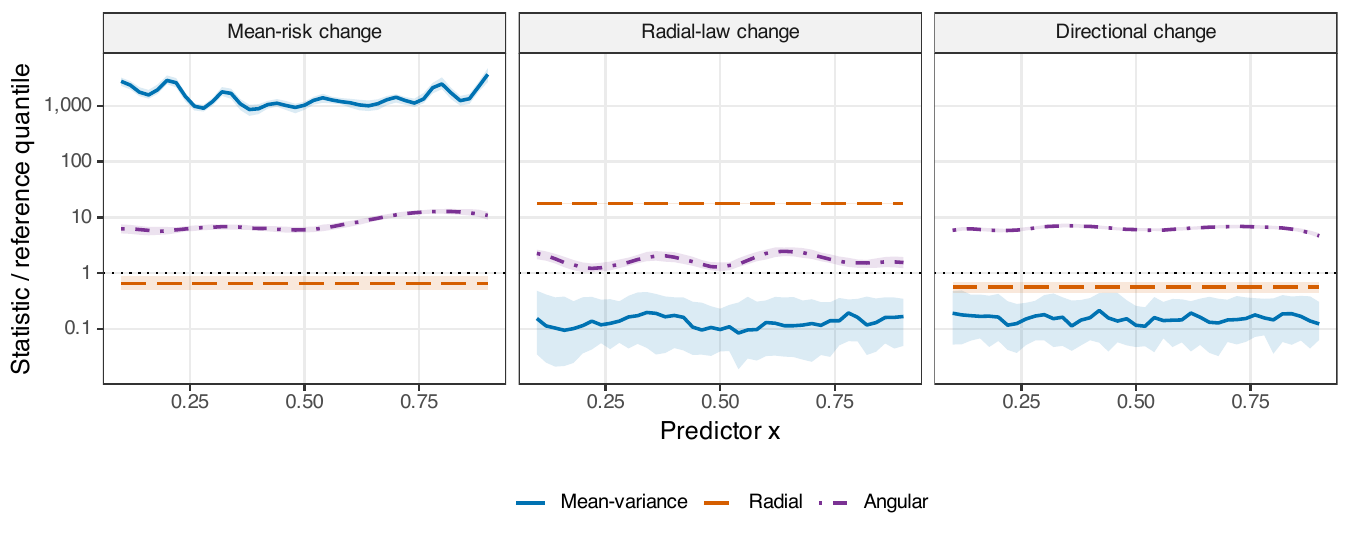}
\caption{Wasserstein statistics divided by their 95\% reference quantiles, on a logarithmic scale, at \(n_j=300\) per group: medians (lines) and interquartile ranges (bands) over 100 repetitions; the dotted line marks one. The scaled radial statistic, which compares marginal laws, uses \(N_j=9192\) training observations per group.}
\label{fig:supp-wass-feature-progression}
\end{figure}

In Figure~\ref{fig:supp-wass-feature-progression}, the scaled mean--variance and radial statistics exceed one only under their own alternatives, and the scaled angular statistic under all three. Table~\ref{tab:wass-feature-comparison} pairs each proposed test with its competitor under the weaker alternatives of Section~\ref{sec:sim-test12-sensitivity}.

\begin{table}[!htbp]
\centering
\caption{Rejection proportions and pointwise 95\% Wilson intervals at \(n_j=400\) per group, over 1000 repetitions. Bold entries mark the alternative targeted by each proposed--competitor pair; italic entries are settings in which the method's own null holds or, for compositions, the data-generating mechanism preserves the component the method compares. \(^{\mathrm D}\) marks a different estimand and \(^{\mathrm U}\) a null of the data-generating mechanism, under which the generating centres and risks, or radial laws, agree across groups.}
\label{tab:sim-operating}
\scriptsize
\setlength{\tabcolsep}{3pt}
\begin{tabular}{@{}lcccc@{}}
\toprule
Method & Conditional null & Mean--risk & Radial & Directional\\
\midrule
\multicolumn{5}{@{}l}{\textit{Distributions, Wasserstein metric}}\\
Mean--variance & \textit{0.035 [0.025, 0.048]} & \textbf{1.000 [0.996, 1.000]} & \textit{0.089 [0.073, 0.108]} & \textit{0.045 [0.034, 0.060]}\\
dbRDA & \textit{0.044 [0.033, 0.059]} & \textbf{1.000 [0.996, 1.000]} & \textit{0.038 [0.028, 0.052]} & \textit{0.051 [0.039, 0.066]}\\
Radial & \textit{0.052 [0.040, 0.068]} & \textit{0.190 [0.167, 0.215]} & \textbf{1.000 [0.996, 1.000]} & \textit{0.048 [0.036, 0.063]}\\
CvM & \textit{0.050 [0.038, 0.065]} & \textit{0.216 [0.192, 0.243]} & \textbf{1.000 [0.996, 1.000]} & \textit{0.054 [0.042, 0.070]}\\
Angular & \textit{0.039 [0.029, 0.053]} & 1.000 [0.996, 1.000] & 0.995 [0.988, 0.998] & \textbf{1.000 [0.996, 1.000]}\\
RCIT & \textit{0.041 [0.030, 0.055]} & 1.000 [0.996, 1.000] & 0.145 [0.125, 0.168] & \textbf{0.877 [0.855, 0.896]}\\
\midrule
\multicolumn{5}{@{}l}{\textit{Matrices, log-Cholesky metric}}\\
Mean--variance & \textit{0.062 [0.049, 0.079]} & \textbf{1.000 [0.996, 1.000]} & \textit{0.105 [0.087, 0.126]} & \textit{0.035 [0.025, 0.048]}\\
dbRDA & \textit{0.049 [0.037, 0.064]} & \textbf{1.000 [0.996, 1.000]} & \textit{0.043 [0.032, 0.057]} & \textit{0.052 [0.040, 0.068]}\\
Radial & \textit{0.035 [0.025, 0.048]} & \textit{0.055 [0.042, 0.071]} & \textbf{1.000 [0.996, 1.000]} & \textit{0.041 [0.030, 0.055]}\\
CvM & \textit{0.051 [0.039, 0.066]} & \textit{0.061 [0.048, 0.078]} & \textbf{1.000 [0.996, 1.000]} & \textit{0.052 [0.040, 0.068]}\\
Angular & \textit{0.029 [0.020, 0.041]} & 1.000 [0.996, 1.000] & 0.130 [0.111, 0.152] & \textbf{1.000 [0.996, 1.000]}\\
RCIT & \textit{0.052 [0.040, 0.068]} & 1.000 [0.996, 1.000] & 0.770 [0.743, 0.795] & \textbf{0.787 [0.761, 0.811]}\\
\midrule
\multicolumn{5}{@{}l}{\textit{Compositions, square-root sphere}}\\
Mean--variance & \textit{0.050 [0.038, 0.065]} & \textbf{1.000 [0.996, 1.000]} & \textit{0.076 [0.061, 0.094]}$^{\mathrm U}$ & \textit{0.036 [0.026, 0.049]}$^{\mathrm U}$\\
dbRDA & \textit{0.043 [0.032, 0.057]} & \textbf{1.000 [0.996, 1.000]} & 0.049 [0.037, 0.064]$^{\mathrm D}$ & \textit{0.053 [0.041, 0.069]}\\
Radial & \textit{0.062 [0.049, 0.079]} & \textit{0.103 [0.086, 0.123]}$^{\mathrm U}$ & \textbf{1.000 [0.996, 1.000]} & \textit{0.058 [0.045, 0.074]}$^{\mathrm U}$\\
CvM & \textit{0.069 [0.055, 0.086]} & \textit{0.073 [0.058, 0.091]}$^{\mathrm U}$ & \textbf{1.000 [0.996, 1.000]} & \textit{0.052 [0.040, 0.068]}$^{\mathrm U}$\\
Angular & \textit{0.051 [0.039, 0.066]} & 1.000 [0.996, 1.000] & 1.000 [0.996, 1.000] & \textbf{1.000 [0.996, 1.000]}\\
RCIT & \textit{0.043 [0.032, 0.057]} & 1.000 [0.996, 1.000] & 0.563 [0.532, 0.593] & \textbf{0.966 [0.953, 0.976]}\\
\bottomrule
\end{tabular}
\end{table}

\begin{table}[!htbp]
\centering
\small
\caption{Paired Wasserstein rejection proportions over 1000 repetitions, at \(n_j=400\) for the sensitivity rows and at the indicated sizes for the directional rows. Differences are proposed minus competitor, with paired Monte Carlo standard errors in parentheses; \(\delta\), \(\sigma_\star\), \(\eta\), and the width are defined in Section~\ref{sec:sim-test12-sensitivity}.}
\label{tab:wass-feature-comparison}
\setlength{\tabcolsep}{3pt}
\begin{tabular}{@{}lcrrr@{}}
\toprule
Scenario & Competitor & Proposed & Competitor & Difference\\
\midrule
Mean--variance null & dbRDA & 0.048 & 0.054 & -0.006 (0.010)\\
Risk only: $\delta=0.20$ & dbRDA & 0.441 & 0.048 & +0.393 (0.017)\\
Location only: $0.20\sigma_\star$ & dbRDA & 0.040 & 0.713 & -0.673 (0.015)\\
Radial null & CvM & 0.052 & 0.049 & +0.003 (0.005)\\
Broad radial: $\eta=0.50$ & CvM & 0.903 & 0.908 & -0.005 (0.006)\\
Local radial: width $0.40$, $\eta=0.50$ & CvM & 0.511 & 0.423 & +0.088 (0.011)\\
Directional: $n_j=50$ & RCIT & 0.999 & 0.403 & +0.596 (0.016)\\
Directional: $n_j=400$ & RCIT & 1.000 & 0.877 & +0.123 (0.010)\\
\bottomrule
\end{tabular}
\end{table}

\subsection{Positive-definite matrices under the log-Cholesky metric}
\label{sec:sim-spd-supp}

Positive-definite \(3\times3\) matrices have the flat, finite-dimensional geometry of the diffusion tensors of Section~\ref{sec:data-analysis}, and we repeat the Wasserstein construction in their six isometric log-Cholesky coordinates \citep{Lin2019}. For \(S=L(S)L(S)^\top\), let \(\iota(S)=\{L_{21},L_{31},L_{32},\log L_{11},\log L_{22},\log L_{33}\}^\top\), so \(d^2(S,T)=\|\iota(S)-\iota(T)\|^2\). The inverse is \(\iota^{-1}(z)=L(z)L(z)^\top\), where \(L(z)\) is lower triangular with diagonal \((e^{z_4},e^{z_5},e^{z_6})\) and strict lower triangle \((z_1,z_2,z_3)\), so every inverse image is positive definite. We generate \(Y=\iota^{-1}\{m_g(X)+\sigma_g(X)RU\}\), with \(\|U\|=1\), \(E(R^2)=1\), and \(E(RU)=0\), so that \(\iota^{-1}\{m_g(x)\}\) and \(\sigma_g^2(x)\) are the conditional Fr\'echet mean and variance.

With bumps \(b_c(x)=\exp[-\{(x-c)/0.18\}^2]\) at the grid points and \(B(x)=\{1,x,b_{0.25}(x),b_{0.50}(x),b_{0.75}(x)\}^\top\), the null coordinate target of both groups is \(m_0(x)=AB(x)\), where
\[
A=\begin{pmatrix}
 0.08& 0.22&-0.06& 0.05& 0.10\\
-0.05& 0.10& 0.05&-0.02& 0.04\\
 0.03&-0.06& 0.02& 0.08&-0.03\\
 0.18& 0.18& 0.08& 0.00&-0.03\\
 0.02& 0.10&-0.03& 0.10& 0.04\\
-0.16& 0.07& 0.02&-0.03& 0.09
\end{pmatrix}.
\]
Under the null, \(\sigma_g(x)=0.24+0.025b_{0.50}(x)+0.015x\), \(R^2\sim\operatorname{Unif}(1-\sqrt{3/55},1+\sqrt{3/55})\), and \(U\) is uniform on the unit sphere of \(\mathbb R^6\), so the null squared radius has the mean and the variance \(1/55\) of a \(\operatorname{Gamma}(55,55)\) law on a bounded support. For the mean--risk change, with \(e_1,\ldots,e_6\) the coordinate vectors of \(\mathbb R^6\), \(m_1=m_0\), \(m_2(x)=m_0(x)+(0.85+0.10x)e_4+\{0.58+0.10(1-x)\}e_1+\{0.32+0.05b_{0.50}(x)\}e_5\),
\(\sigma_1(x)=0.17+0.015x\), and \(\sigma_2(x)=0.50+0.020(1-x)\). The radial change keeps target, scale, and uniform directions common. Group 1 keeps the null radius, whereas \(R_2^2\) is a mixture, with weights 0.88 and 0.12, of uniform laws centred at \(0.25^2\) and \(\{1-0.88(0.25)^2\}/0.12\) with half-widths 0.02 and 0.05, whose mean remains one.

The directional change keeps target, scale, and radius common. With \(\vartheta(x)=\pi/8+\pi x/2\), let \(c_1(x)=\cos\{\vartheta(x)\}e_1+\sin\{\vartheta(x)\}e_4\) and \(c_2(x)=-\sin\{\vartheta(x)\}e_1+\cos\{\vartheta(x)\}e_4\), and draw
\[
U_{ig}=\zeta_{ig}\frac{c_g(X_{ig})+\epsilon_{ig}}{\|c_g(X_{ig})+\epsilon_{ig}\|},\qquad\epsilon_{ig}\sim N_6[0,0.045^2\{I-c_g(X_{ig})c_g(X_{ig})^\top\}],
\]
with \(\zeta_{ig}\) an independent equiprobable sign, which preserves the target while the axial rotation changes the direction but not the radius.

The global fits use eight orthonormal predictor functions. They come from a fixed grid orthonormalisation of the five entries of \(B(x)\), intercept included, and of the three distinct loss functions \(\|m_{g,s}(x)\|^2+\sigma_{g,s}^2(x)\) over groups \(g\) and scenarios \(s\). One loss function is shared by the null, radial, and directional scenarios, and two come from the mean--risk change. Every coordinate of \(m_{g,s}(x)\) is a linear combination of the entries of \(B(x)\), and \(E\{d^2(Y,\omega)\mid X=x\}=\|m_{g,s}(x)\|^2+\sigma_{g,s}^2(x)-2\langle\iota(\omega),m_{g,s}(x)\rangle+\|\iota(\omega)\|^2\). These functions therefore span the conditional loss under any predictor law, and \eqref{eq:global-frechet-correct} holds; dbRDA instead uses the mean basis \(B(x)\) and tests a coordinate mean-regression null. The admissible set is the image under \(\iota^{-1}\) of an open ball about the origin of \(\mathbb R^6\) containing every generating support and population target with a positive margin. The unrestricted fits lie in it with probability tending to one.

The assumptions of Theorems~\ref{thm:mv-pointwise}, \ref{thm:residual-null-limit}, and~\ref{thm:angle-global-final} hold in both flat geometries, which have bounded predictor densities, an exact loss representation, and radial residuals with bounded densities supported away from zero (Assumption~\ref{ass:residual-boundary}). In the generating coordinates the conditional laws have piecewise smooth densities, on finitely many annuli with positive inner radii for the radii and on the unit sphere for the directions. Their means, scales, and rotations are smooth in \(x\), with scales bounded away from zero. They are therefore Lipschitz in total variation, which the fixed map to the responses cannot increase. The supplementary materials then give the H\"older and second-moment clauses of Assumption~\ref{ass:angle-design-final}(ii) with \(\beta=1\). The variance clause holds because, at every grid point, each group's conditional law has a density on an open set that some region of the library cuts.

\begin{figure}[!htbp]
\centering
\includegraphics[width=.82\linewidth]{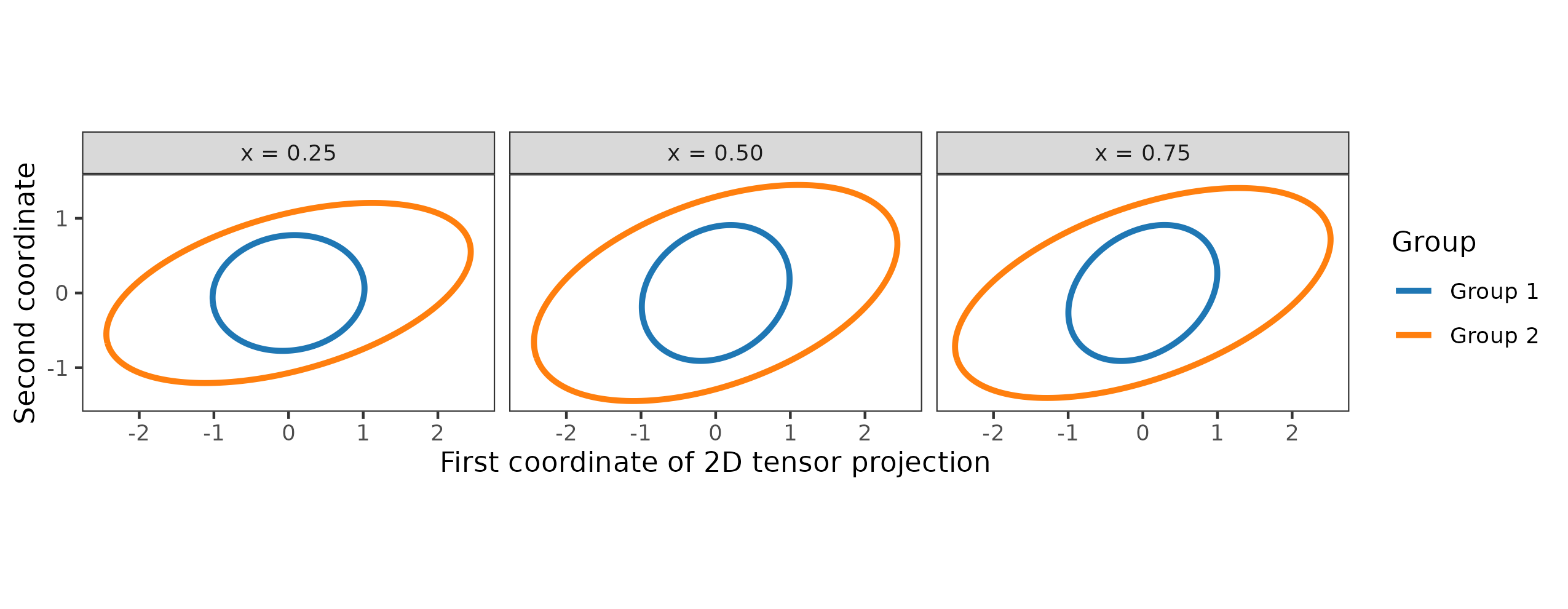}\\[2mm]
\includegraphics[width=.82\linewidth]{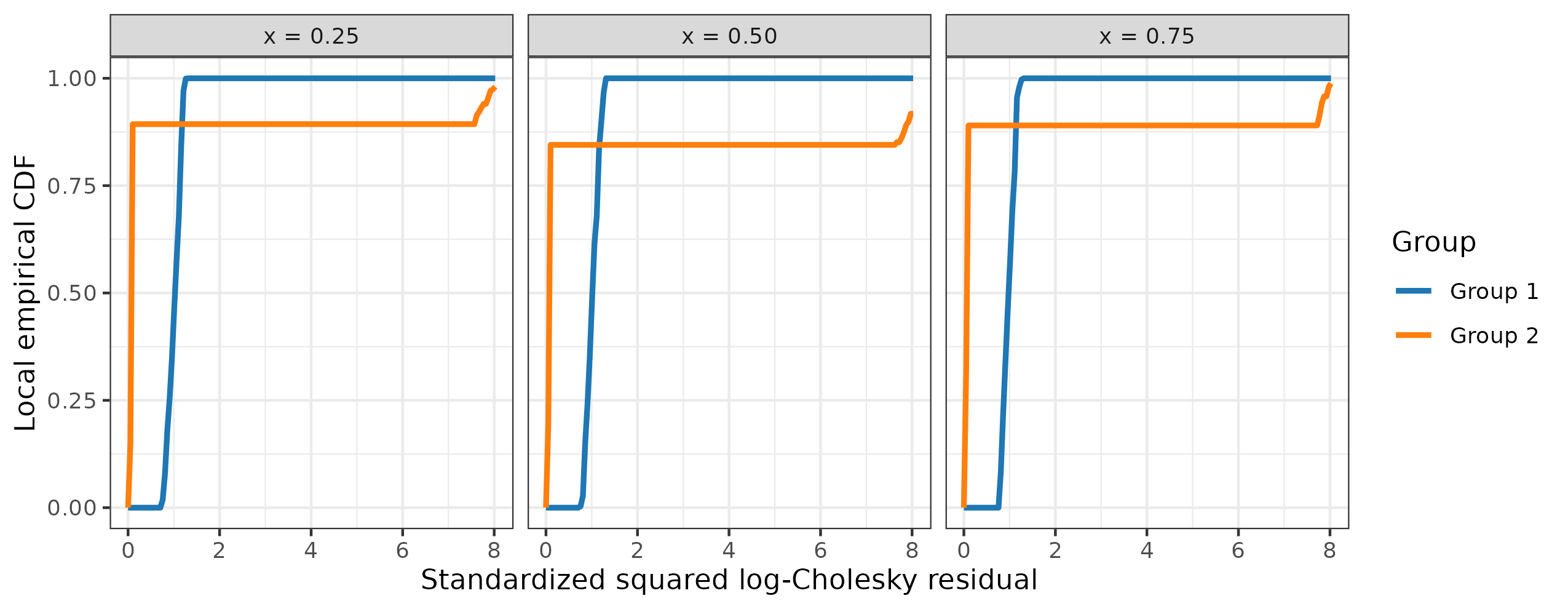}\\[2mm]
\includegraphics[width=.82\linewidth]{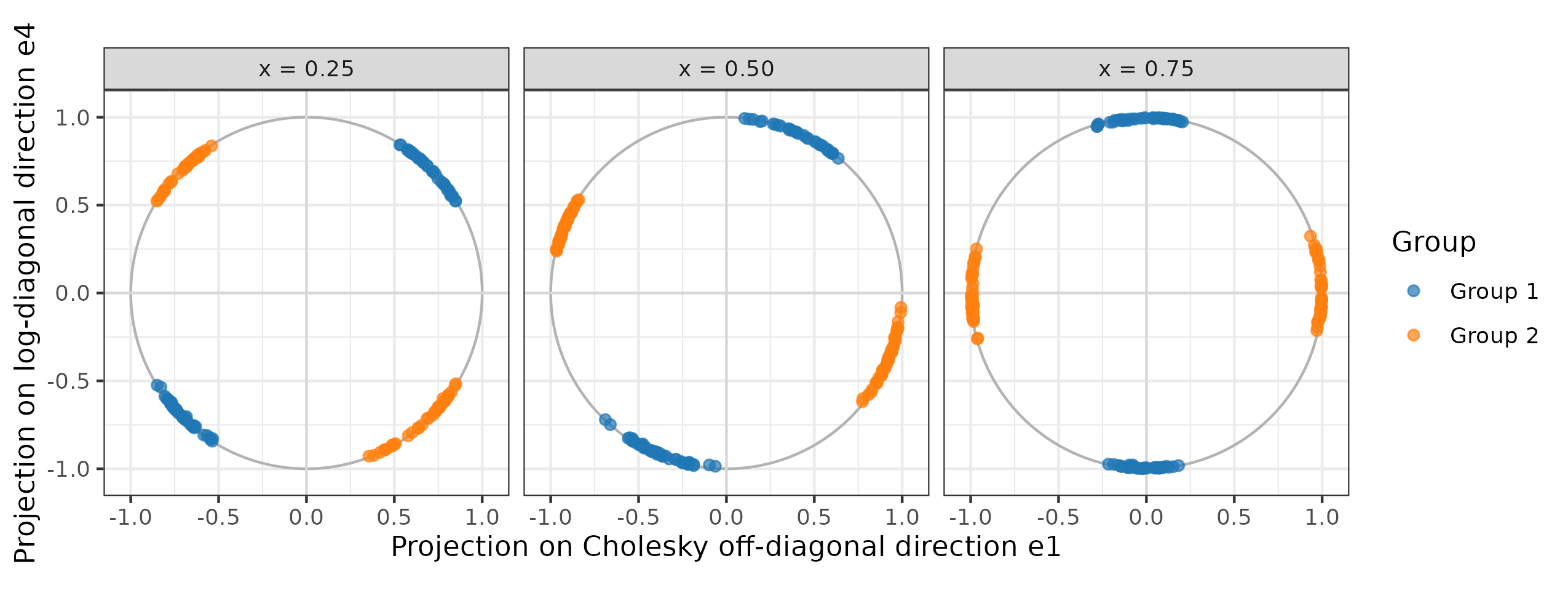}
\caption{Matrix scenarios at \(x=0.25,0.50,0.75\). Top: two-dimensional representations of the population targets under the mean--risk change, drawn as ellipses. Middle: fitted local standardised-residual distribution functions under the radial change, with common targets and risks and \(N_j=9192\) training observations per group. Bottom: projected residual-direction clouds under the directional change, which also matches the complete radial law, at \(n_j=300\). The tests use the full matrices.}
\label{fig:supp-spd-feature-diagnostics}
\end{figure}

\begin{figure}[!htbp]
\centering
\includegraphics[width=.86\linewidth]{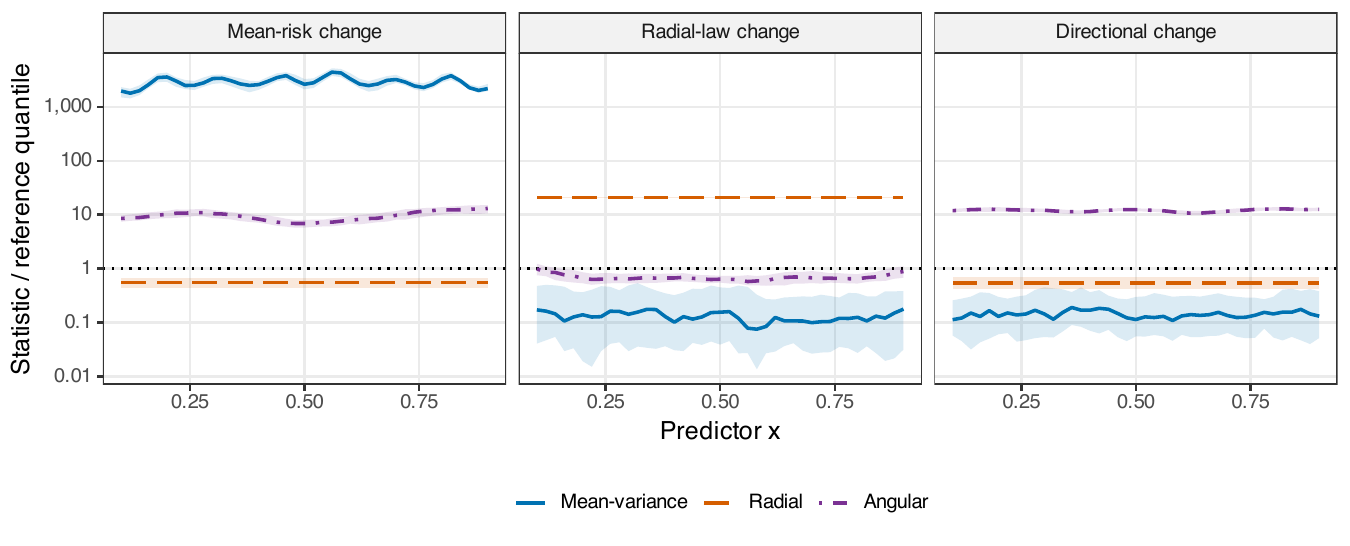}
\caption{Matrix statistics divided by their 95\% reference quantiles, as in Figure~\ref{fig:supp-wass-feature-progression}; the marginal radial result is repeated across \(x\).}
\label{fig:supp-spd-feature-progression}
\end{figure}

The matrix design uses anchors \(\iota^{-1}\{m_0(x_a)\}\), \(x_a\in\mathcal G\), with 12 equally spaced probe directions in the \((e_1,e_4)\)-plane and the directions \(\pm e_2,\pm e_3,\pm e_5,\pm e_6\). Probe distance 0.35 and thresholds \(\{\pi/12,\pi/8,\pi/6\}\) give 180 regions, and \(c_A=0.80\). Because the anchors are the baseline targets, the angle at an anchor of a response observed at the anchor's grid point depends only on its residual direction. A pure radial change therefore alters angular probabilities only through the variation of the target within the smoothing window, which explains the angular rejection proportion 0.130 under the radial change in Table~\ref{tab:sim-operating}. Figures~\ref{fig:supp-spd-feature-diagnostics} and~\ref{fig:supp-spd-feature-progression} show the three scenarios and the scaled statistics.

On matrices each proposed test is at least as powerful as its closest competitor (Figures~\ref{fig:supp-all-methods}, \ref{fig:supp-t12-mv}, and~\ref{fig:supp-t12-radial}). At \(n_j=400\) the power of the mean--variance test against risk-only changes grows from 0.081 at \(\delta=0.025\) to 0.924 at \(\delta=0.20\), whereas dbRDA, whose coordinate-mean null still holds, stays between 0.036 and 0.046. The radial test is at least as powerful as CvM at every width and strength, and strictly more powerful at width 0.20, where the change is most local. The angular test detects the directional change in every repetition from \(n_j=50\) on, whereas RCIT rises from 0.371 at \(n_j=50\) to 0.787 at \(n_j=400\).

\subsection{Compositions on the square-root sphere}
\label{sec:sim-comp-supp}

Compositions add positive curvature, so the construction moves from coordinates to the exponential map of the sphere. For a three-part composition \(P\), the entrywise square root \(Y=\sqrt P\) lies in the positive orthant \(\mathbb S^2_+\) of the unit sphere, with \(d(y,z)=\arccos(y^\top z)\). The baseline target is \(m_0(x)=\sqrt{p_0(x)}\), with \(p_{01}(x)=0.34+0.06\sin(2\pi x)\), \(p_{02}(x)=0.33+0.05\cos(2\pi x)\), and \(p_{03}(x)=1-p_{01}(x)-p_{02}(x)\). With a unit tangent direction \(U\), we generate \(Y_{ig}=\operatorname{Exp}_{m_g(X_{ig})}\{\sigma_g(X_{ig})R_{ig}U_{ig}\}\) and \(P_{ig}=Y_{ig}^{\circ2}\), the entrywise square.

The null has common target \(m_0\), \(\sigma_g(x)=0.100+0.010\sin^2(\pi x)\), uniform tangent directions, and radius \(R_C\), which is \(\widetilde R_C\sim\frac12\operatorname{Unif}(0.76,0.94)+\frac12\operatorname{Unif}(1.08,1.28)\) divided by the square root of its second moment. Projecting and orthonormalising \((1,-1,0)^\top\) and \((1,1,-2)^\top\) gives an orthonormal tangent frame \((e_1,e_2)\) at each base point. For the mean--risk change, \(m_1=m_0\), \(m_2(x)=\operatorname{Exp}_{m_0(x)}\{[0.29+0.025\cos(2\pi x)]e_1(x)\}\), \(\sigma_1(x)=0.045+0.005x\), \(\sigma_2(x)=0.120+0.010(1-x)\), and the radius is \(R_C\). The radial change keeps the common target and scale but uses \(R_C\) in group 1 and in group 2 the radius \(R_H\), obtained in the same way from \(\widetilde R_H\sim0.88\operatorname{Unif}(0.15,0.29)+0.12\operatorname{Unif}(2.70,2.90)\). Both radii have second moment one and bounded densities on bounded supports, and group 2 has a residual law with a concentrated core and a longer upper tail. The directional change keeps \(R_C\), target, and scale, while \(U_{i1}=S_{i1}\{\cos(\epsilon_{i1})e_1+\sin(\epsilon_{i1})e_2\}\) and \(U_{i2}=S_{i2}\{\cos(\epsilon_{i2})e_2-\sin(\epsilon_{i2})e_1\}\), with independent equiprobable signs \(S_{ig}\) and \(\epsilon_{ig}\sim N(0,0.055^2)\). The groups then concentrate along orthogonal tangent axes, which the distance to the centre does not register.

Each conditional law is reflection-symmetric about \(m_g(x)\) and supported in the geodesic ball of radius \(0.322<\pi/4\) about it. By the small-ball result of \citet{Afsari2011} its Fr\'echet mean over the whole sphere is unique, by reflection invariance it is \(m_g(x)\), and, as \(m_g(x)\) lies in the orthant, it is also the unique minimiser over the response space. A response lies at geodesic distance \(\sigma_g(x)R\) from \(m_g(x)\), so the conditional Fr\'echet variance is \(\sigma_g^2(x)\) and the standardised radial residual is \(R^2\). All response coordinates are positive, since a point at distance \(r\leq\pi/2\) from a unit vector with coordinates at least \(c\) has coordinates at least \(c\cos r-\sin r\). The baseline coordinates exceed 0.50 and \(0.50\cos(0.322)-\sin(0.322)>0\); under the mean--risk change, with target displacement at most 0.315 and response radius below 0.162, \(\{0.50\cos(0.315)-\sin(0.315)\}\cos(0.162)-\sin(0.162)>0\).

The global fits use \(\Phi(x)=\{\sin(2\pi x),\cos(2\pi x),\sin^2(2\pi x),\sin^4(2\pi x)\}^\top\) and are computed by intrinsic gradient descent on the sphere. It starts from the three best compositions whose first two components lie on a seven-point grid in \([0.04,0.92]\), with third component at least 0.04, and from the response with the largest regression weight. A groupwise fit also starts from the groupwise fit at the preceding predictor value or, at the first predictor value, from the unweighted sample Fr\'echet mean and the Fr\'echet mean with the regression weights truncated below at zero. The pooled fit also starts from the pooled fit at the preceding predictor value or, at the first, from the unweighted Fr\'echet mean of all responses. Descent uses at most 120 iterations, stationarity tolerance \(10^{-10}\), and a decreasing line search with minimum step \(2^{-18}\), and keeps the solution with the smallest objective value.

For the radial test, training targets are fitted at \(J_{N_j}=\max\{31,\lceil N_j^{0.40}\rceil\}\) predictor points and assigned to evaluation predictors by the nearest grid point. The Epanechnikov local-linear scale fit of the training squared distances from these targets is computed at the same points, floored at \(N_j^{-3/2}\), and linearly interpolated. As the target is Lipschitz in the predictor (see the supplementary materials), this adds an error of order \(J_{N_j}^{-1}\), and \(\sqrt{n_j}J_{N_j}^{-1}=O(n_j^{-0.14})\to0\). The angular anchors are the square roots of \((0.40,0.32,0.28)\), \((0.30,0.42,0.28)\), and \((0.30,0.30,0.40)\). Eight probe directions per anchor, probe distance 0.16, and thresholds \(\{\pi/4,\pi/2,3\pi/4\}\) give 72 regions, with \(c_A=0.80\), and angles are computed from the raw responses.

\begin{figure}[!htbp]
\centering
\includegraphics[width=.80\linewidth]{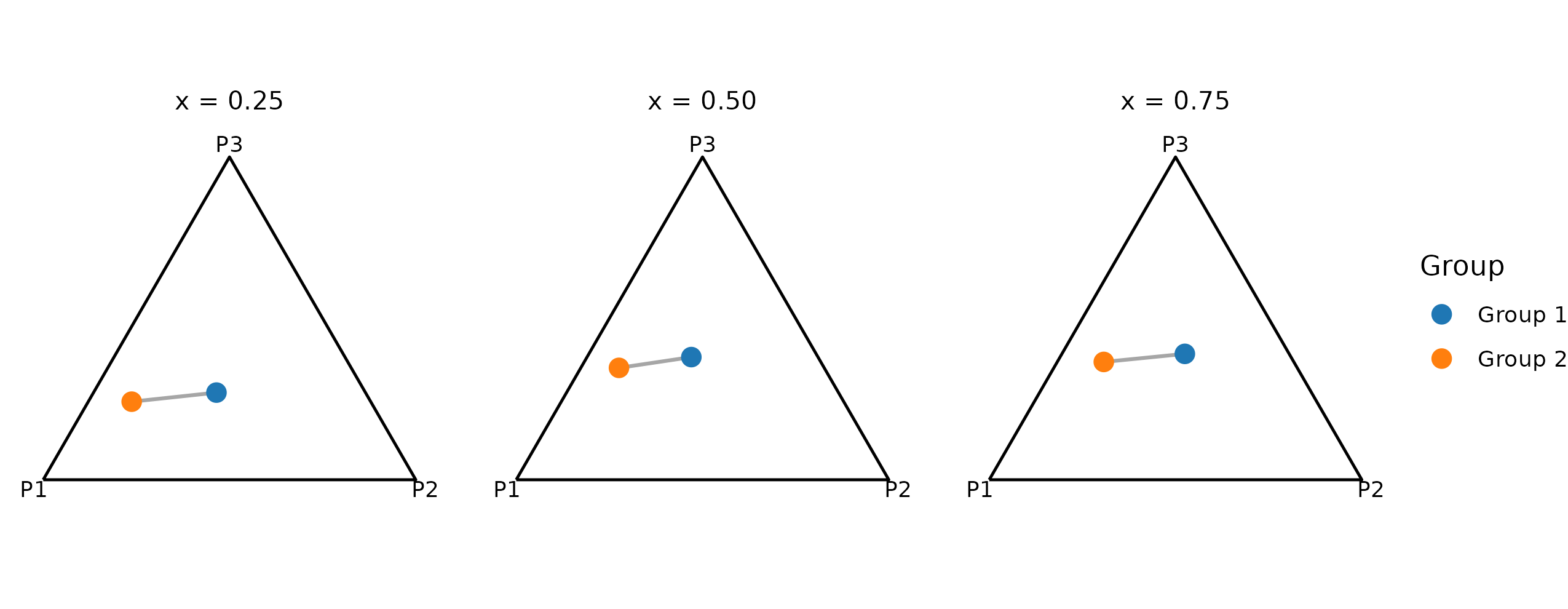}\par
\includegraphics[width=.80\linewidth]{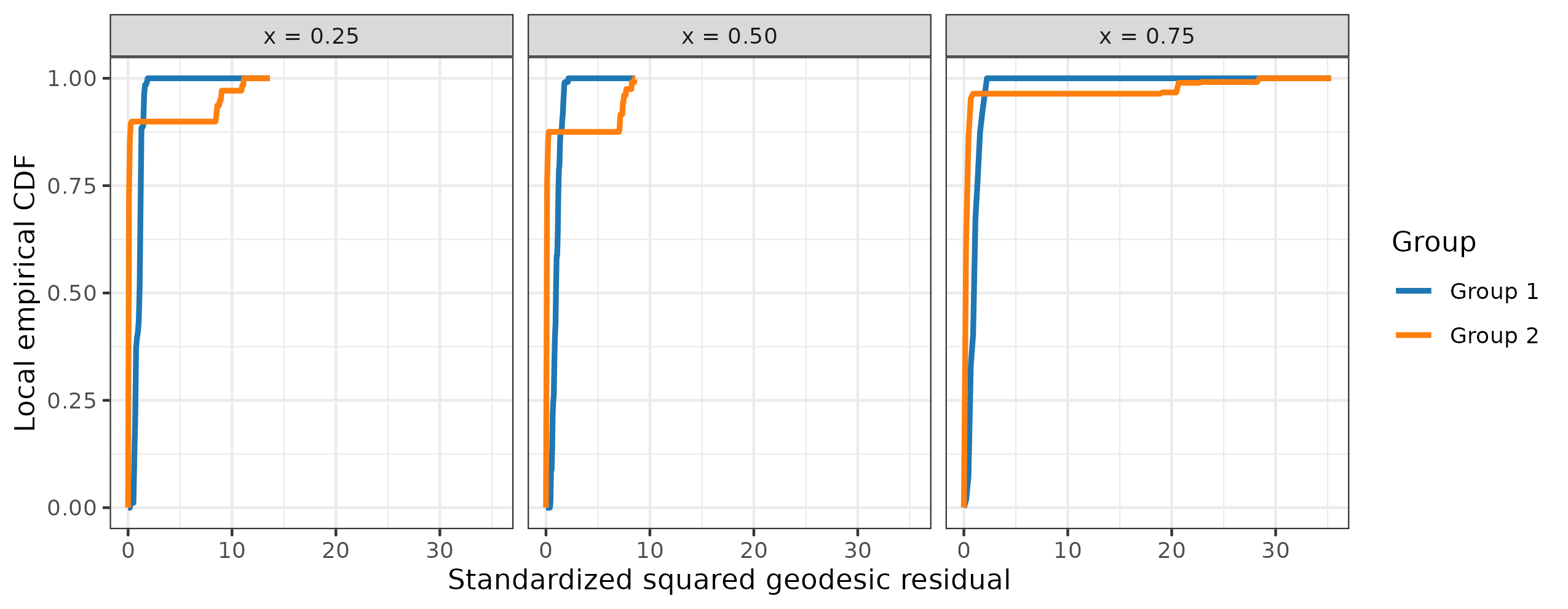}\par
\includegraphics[width=.80\linewidth]{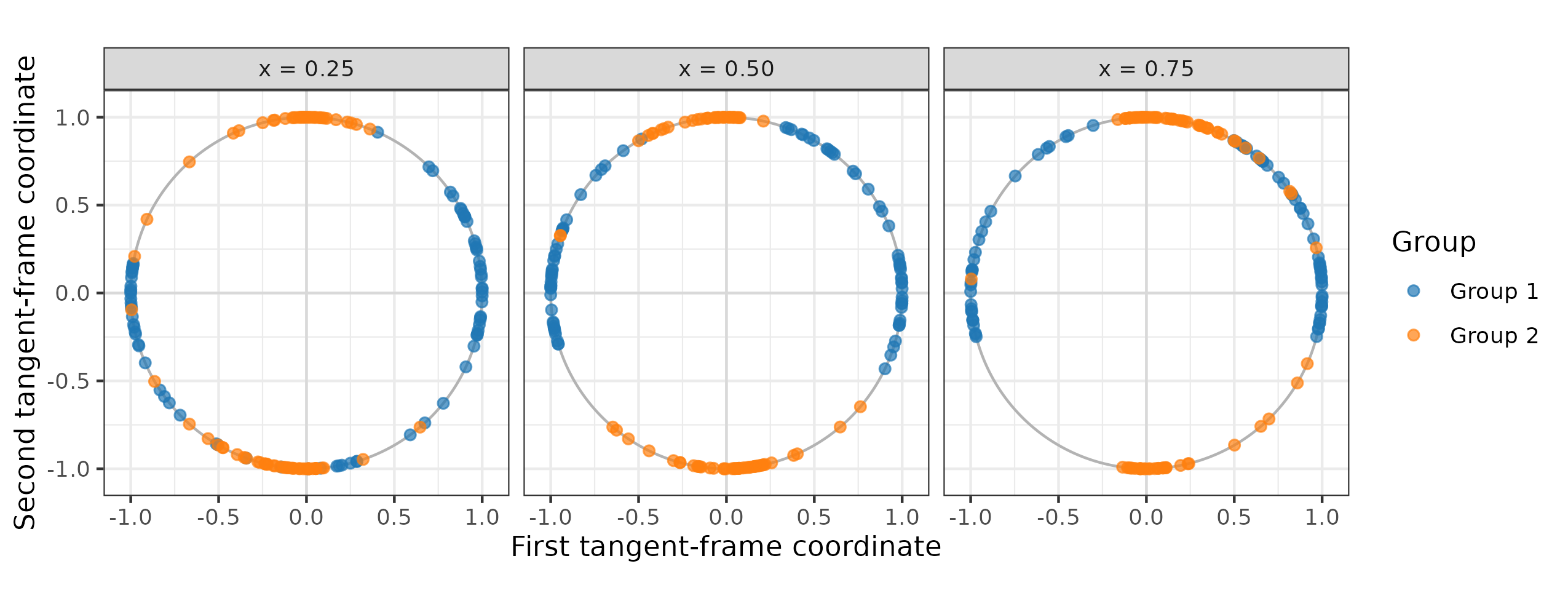}
\caption{Compositional scenarios at \(x=0.25,0.50,0.75\). Top: conditional targets on the simplex under the mean--risk change. Middle: fitted local standardised-residual distribution functions under the radial change, with common centres and risks. Bottom: tangent-direction clouds under the directional change, which also matches the complete radial law. Tangent coordinates serve the display; the angular statistic uses the raw responses.}
\label{fig:supp-comp-feature-diagnostics}
\end{figure}

\begin{figure}[!htbp]
\centering
\includegraphics[width=.86\linewidth]{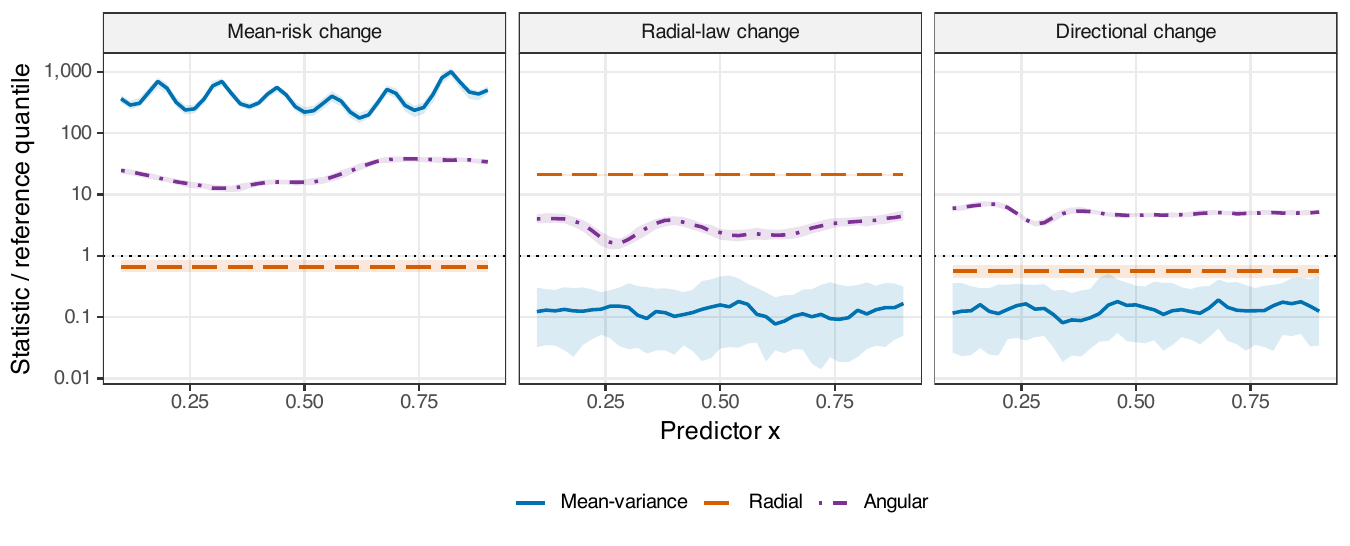}
\caption{Compositional statistics divided by their 95\% reference quantiles, as in Figure~\ref{fig:supp-wass-feature-progression}; the marginal radial result is repeated across \(x\).}
\label{fig:supp-comp-feature-progression}
\end{figure}

The angular test detects the directional change in 0.965 of repetitions at \(n_j=50\) and in every repetition from \(n_j=100\) on, whereas RCIT rejects in 0.718 of repetitions at \(n_j=50\) and 0.966 at \(n_j=400\). The marginal MMD test also rejects, but it tests equality of the marginal laws. The risk and radial comparisons of Figures~\ref{fig:supp-t12-mv} and~\ref{fig:supp-t12-radial} use the constant-centre design of Section~\ref{sec:sim-test12-sensitivity}. At \(n_j=400\), as \(\delta\) increases from 0.025 to 0.20, the mean--variance test rejects in 0.070, 0.220, 0.760, and 0.995 of repetitions, whereas dbRDA, which compares chordal means, rejects in at most 0.070. The radial test is at least as powerful as CvM at every width and strength, and its advantage is largest under the most local change. Figures~\ref{fig:supp-comp-feature-diagnostics} and~\ref{fig:supp-comp-feature-progression} show the three scenarios and the scaled statistics.

\subsection{All competitors and unequal predictor distributions}
\label{sec:sim-cross-geometry}

\begin{figure}[!t]
\centering
\includegraphics[width=\linewidth,height=.62\textheight,keepaspectratio]{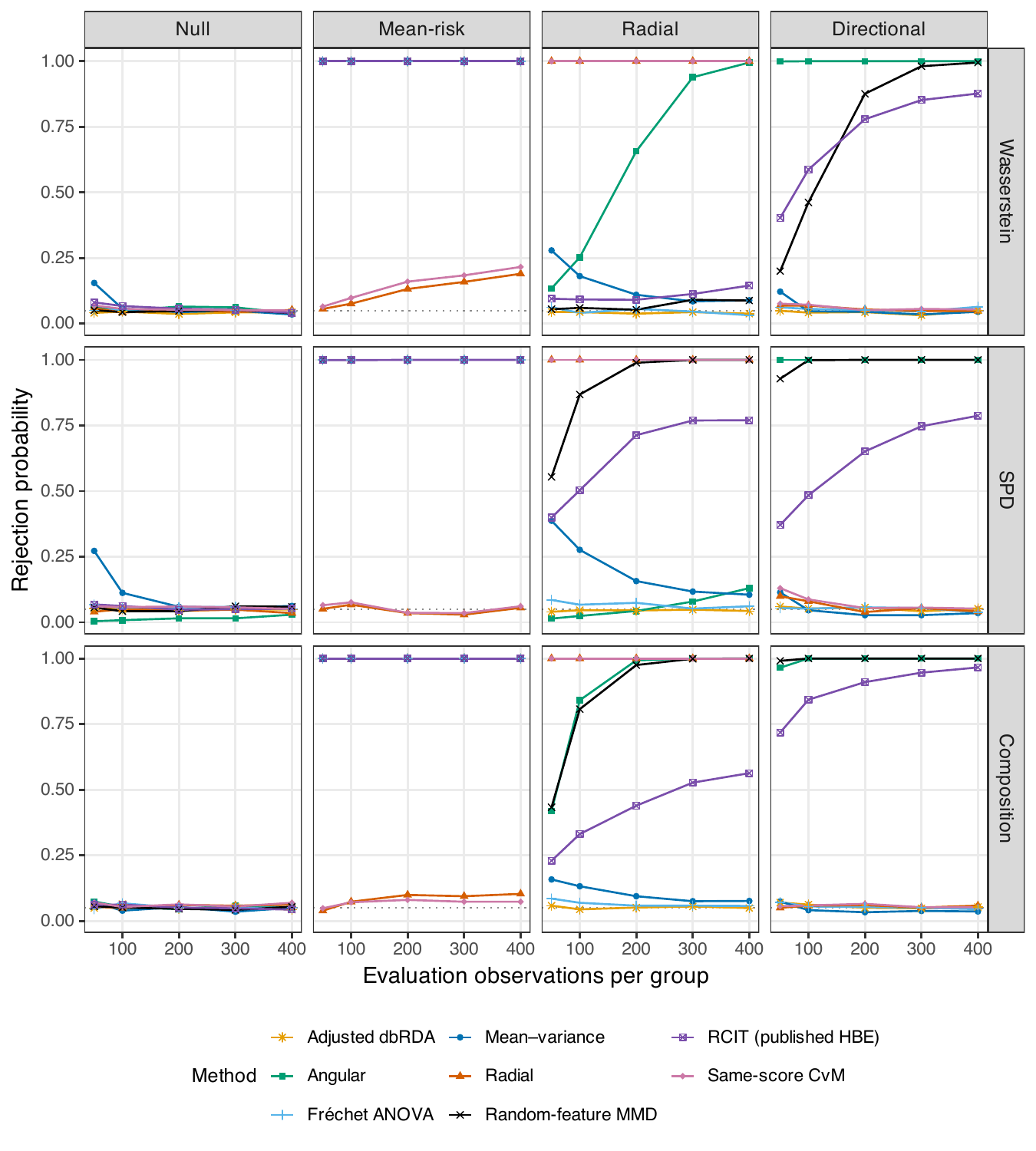}
\caption{Balanced-design rejection proportions for eight procedures, four scenarios, five evaluation sizes, and three response geometries, with 1000 repetitions per cell; the dotted line marks 0.05.}
\label{fig:supp-all-methods}
\end{figure}

When the predictor laws differ between groups, the marginal response laws differ even if the conditional laws agree, and covariate adjustment becomes necessary. For the balanced design, Figure~\ref{fig:supp-all-methods} gives the rejection proportions of all eight procedures. The unequal-predictor design draws the predictor of group \(g\) from \(0.10\operatorname{Unif}(0,1)+0.90\operatorname{Beta}(a_g,b_g)\), with \((a_1,b_1)=(2,5)\), \((a_2,b_2)=(5,2)\), \(n_j=300\), and \(N_j=9192\) per group, and keeps the four scenarios of each geometry.

The null hypotheses of the proposed tests remain true under this imbalance. Condition \eqref{eq:global-frechet-correct} concerns the conditional loss at each predictor value, so the predictor features of Sections~\ref{sec:sim-wass-supp} and~\ref{sec:sim-spd-supp} give it under any predictor law. The pooled criterion inherits it as a \(\gamma\)-weighted sum of the groupwise criteria, and a result in the supplementary materials gives the mean--variance null. In both flat geometries the null standardised radial residual, \(\|\Delta\|^2\) or \(R^2\), has a law free of the predictor, so the same result gives the marginal radial null. We add an energy test of marginal equality \citep{SzekelyRizzo2013,RizzoSzekely2016}, with statistic \(n_j^{-2}\sum_{i,l\leq n_j}\{2d(Y_{i1},Y_{l2})-d(Y_{i1},Y_{l1})-d(Y_{i2},Y_{l2})\}\) for the response metric \(d\). Its reference law uses 1200 label permutations for distributions and 499 for the other geometries, each reassigning the pooled responses to two groups of size \(n_j\).

In Table~\ref{tab:supp-confounding}, the marginal procedures, namely energy, MMD, and Fr\'echet ANOVA, reject in every repetition throughout the conditional null. These rejections are correct, since the marginal response laws differ, and they show that the conditional null requires adjustment for the predictor. Each proposed test makes this adjustment and still detects its own strong alternative. Under the conditional null the radial test rejects in 0.044, 0.052, and 0.058 of repetitions for distributions, matrices, and compositions. In every geometry the angular test detects the mean--risk change in at least 0.979 and the directional change in at least 0.855 of repetitions.

\begin{table}[!htbp]
\centering
\caption{Unequal-predictor experiment at \(n_j=300\) per group, over 1000 repetitions: rejection proportions with pointwise 95\% Wilson intervals. Superscripts give the status for each method: \(\mathrm N\), null; \(\mathrm A\), alternative; \(\mathrm D\) and \(\mathrm U\) as in Table~\ref{tab:sim-operating}.}
\label{tab:supp-confounding}
\scriptsize
\setlength{\tabcolsep}{3pt}
{%
\begin{tabular}{@{}lcccc@{}}
\toprule
Method & Conditional null & Mean--risk & Radial & Directional\\
\midrule
\multicolumn{5}{@{}l}{\textit{Distributions, Wasserstein metric}}\\
Mean--variance & 0.105 [0.087, 0.126]$^{\mathrm{N}}$ & 1.000 [0.996, 1.000]$^{\mathrm{A}}$ & 0.205 [0.181, 0.231]$^{\mathrm{N}}$ & 0.065 [0.051, 0.082]$^{\mathrm{N}}$\\
dbRDA & 0.035 [0.025, 0.048]$^{\mathrm{N}}$ & 1.000 [0.996, 1.000]$^{\mathrm{A}}$ & 0.037 [0.027, 0.051]$^{\mathrm{N}}$ & 0.055 [0.042, 0.071]$^{\mathrm{N}}$\\
Radial & 0.044 [0.033, 0.059]$^{\mathrm{N}}$ & 0.217 [0.193, 0.244]$^{\mathrm{N}}$ & 1.000 [0.996, 1.000]$^{\mathrm{A}}$ & 0.046 [0.035, 0.061]$^{\mathrm{N}}$\\
Angular & 0.065 [0.051, 0.082]$^{\mathrm{N}}$ & 0.998 [0.993, 0.999]$^{\mathrm{A}}$ & 0.291 [0.264, 0.320]$^{\mathrm{A}}$ & 0.992 [0.984, 0.996]$^{\mathrm{A}}$\\
RCIT & 0.055 [0.042, 0.071]$^{\mathrm{N}}$ & 1.000 [0.996, 1.000]$^{\mathrm{A}}$ & 0.098 [0.081, 0.118]$^{\mathrm{A}}$ & 0.747 [0.719, 0.773]$^{\mathrm{A}}$\\
MMD & 1.000 [0.996, 1.000]$^{\mathrm{D}}$ & 1.000 [0.996, 1.000]$^{\mathrm{D}}$ & 1.000 [0.996, 1.000]$^{\mathrm{D}}$ & 1.000 [0.996, 1.000]$^{\mathrm{D}}$\\
Fr\'echet ANOVA & 1.000 [0.996, 1.000]$^{\mathrm{D}}$ & 1.000 [0.996, 1.000]$^{\mathrm{D}}$ & 1.000 [0.996, 1.000]$^{\mathrm{D}}$ & 1.000 [0.996, 1.000]$^{\mathrm{D}}$\\
Energy & 1.000 [0.996, 1.000]$^{\mathrm{D}}$ & 1.000 [0.996, 1.000]$^{\mathrm{D}}$ & 1.000 [0.996, 1.000]$^{\mathrm{D}}$ & 1.000 [0.996, 1.000]$^{\mathrm{D}}$\\
\midrule
\multicolumn{5}{@{}l}{\textit{Matrices, log-Cholesky metric}}\\
Mean--variance & 0.164 [0.142, 0.188]$^{\mathrm{N}}$ & 1.000 [0.996, 1.000]$^{\mathrm{A}}$ & 0.216 [0.192, 0.243]$^{\mathrm{N}}$ & 0.057 [0.044, 0.073]$^{\mathrm{N}}$\\
dbRDA & 0.052 [0.040, 0.068]$^{\mathrm{N}}$ & 1.000 [0.996, 1.000]$^{\mathrm{A}}$ & 0.037 [0.027, 0.051]$^{\mathrm{N}}$ & 0.067 [0.053, 0.084]$^{\mathrm{N}}$\\
Radial & 0.052 [0.040, 0.068]$^{\mathrm{N}}$ & 0.038 [0.028, 0.052]$^{\mathrm{N}}$ & 1.000 [0.996, 1.000]$^{\mathrm{A}}$ & 0.042 [0.031, 0.056]$^{\mathrm{N}}$\\
Angular & 0.008 [0.004, 0.016]$^{\mathrm{N}}$ & 0.979 [0.968, 0.986]$^{\mathrm{A}}$ & 0.023 [0.015, 0.034]$^{\mathrm{A}}$ & 1.000 [0.996, 1.000]$^{\mathrm{A}}$\\
RCIT & 0.055 [0.042, 0.071]$^{\mathrm{N}}$ & 1.000 [0.996, 1.000]$^{\mathrm{A}}$ & 0.551 [0.520, 0.582]$^{\mathrm{A}}$ & 0.669 [0.639, 0.697]$^{\mathrm{A}}$\\
MMD & 1.000 [0.996, 1.000]$^{\mathrm{D}}$ & 1.000 [0.996, 1.000]$^{\mathrm{D}}$ & 1.000 [0.996, 1.000]$^{\mathrm{D}}$ & 1.000 [0.996, 1.000]$^{\mathrm{D}}$\\
Fr\'echet ANOVA & 1.000 [0.996, 1.000]$^{\mathrm{D}}$ & 1.000 [0.996, 1.000]$^{\mathrm{D}}$ & 0.999 [0.994, 1.000]$^{\mathrm{D}}$ & 1.000 [0.996, 1.000]$^{\mathrm{D}}$\\
Energy & 1.000 [0.996, 1.000]$^{\mathrm{D}}$ & 1.000 [0.996, 1.000]$^{\mathrm{D}}$ & 1.000 [0.996, 1.000]$^{\mathrm{D}}$ & 1.000 [0.996, 1.000]$^{\mathrm{D}}$\\
\midrule
\multicolumn{5}{@{}l}{\textit{Compositions, square-root sphere}}\\
Mean--variance & 0.103 [0.086, 0.123]$^{\mathrm{U}}$ & 1.000 [0.996, 1.000]$^{\mathrm{A}}$ & 0.120 [0.101, 0.142]$^{\mathrm{U}}$ & 0.135 [0.115, 0.158]$^{\mathrm{U}}$\\
dbRDA & 0.053 [0.041, 0.069]$^{\mathrm{U}}$ & 1.000 [0.996, 1.000]$^{\mathrm{A}}$ & 0.059 [0.046, 0.075]$^{\mathrm{U}}$ & 0.090 [0.074, 0.109]$^{\mathrm{U}}$\\
Radial & 0.058 [0.045, 0.074]$^{\mathrm{U}}$ & 0.091 [0.075, 0.110]$^{\mathrm{U}}$ & 1.000 [0.996, 1.000]$^{\mathrm{A}}$ & 0.051 [0.039, 0.066]$^{\mathrm{U}}$\\
Angular & 0.088 [0.072, 0.107]$^{\mathrm{N}}$ & 1.000 [0.996, 1.000]$^{\mathrm{A}}$ & 0.529 [0.498, 0.560]$^{\mathrm{A}}$ & 0.855 [0.832, 0.875]$^{\mathrm{A}}$\\
RCIT & 0.060 [0.047, 0.076]$^{\mathrm{N}}$ & 1.000 [0.996, 1.000]$^{\mathrm{A}}$ & 0.375 [0.346, 0.405]$^{\mathrm{A}}$ & 0.863 [0.840, 0.883]$^{\mathrm{A}}$\\
MMD & 1.000 [0.996, 1.000]$^{\mathrm{D}}$ & 1.000 [0.996, 1.000]$^{\mathrm{D}}$ & 1.000 [0.996, 1.000]$^{\mathrm{D}}$ & 1.000 [0.996, 1.000]$^{\mathrm{D}}$\\
Fr\'echet ANOVA & 1.000 [0.996, 1.000]$^{\mathrm{D}}$ & 1.000 [0.996, 1.000]$^{\mathrm{D}}$ & 0.947 [0.931, 0.959]$^{\mathrm{D}}$ & 1.000 [0.996, 1.000]$^{\mathrm{D}}$\\
Energy & 1.000 [0.996, 1.000]$^{\mathrm{D}}$ & 1.000 [0.996, 1.000]$^{\mathrm{D}}$ & 1.000 [0.996, 1.000]$^{\mathrm{D}}$ & 1.000 [0.996, 1.000]$^{\mathrm{D}}$\\
\bottomrule
\end{tabular}%
}
\end{table}

\subsection{Weaker mean--variance and radial alternatives}
\label{sec:sim-test12-sensitivity}

Several strong-signal curves coincide near one. We therefore ran a prespecified study of 22 scenarios that varies the strength and the spatial extent of the components targeted by the mean--variance and radial tests. It uses the balanced design, training samples, and repetition counts of Sections~\ref{sec:sim-common-implementation} and~\ref{sec:sim-numerical-protocol}.

\begin{figure}[!htbp]
\centering
\includegraphics[width=\linewidth,height=.36\textheight,keepaspectratio]{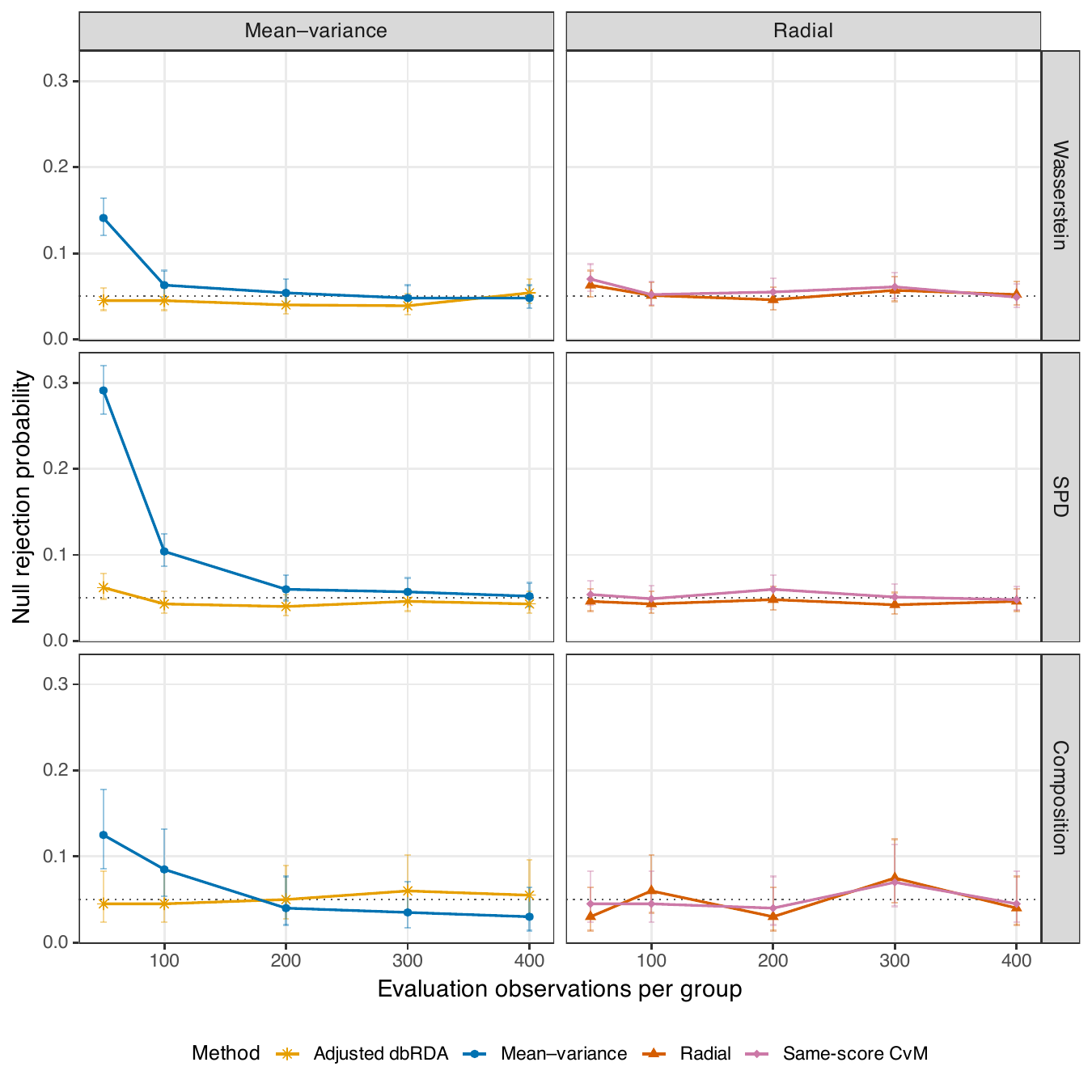}
\caption{Common-null rejection proportions for the mean--variance and radial tests and their paired competitors over three response geometries and five evaluation sizes, with 1000 repetitions per cell. Bars are 95\% Wilson intervals and the dotted line marks 0.05.}
\label{fig:supp-t12-null}
\end{figure}

\begin{figure}[!tbp]
\centering
\includegraphics[width=\linewidth,height=.40\textheight,keepaspectratio]{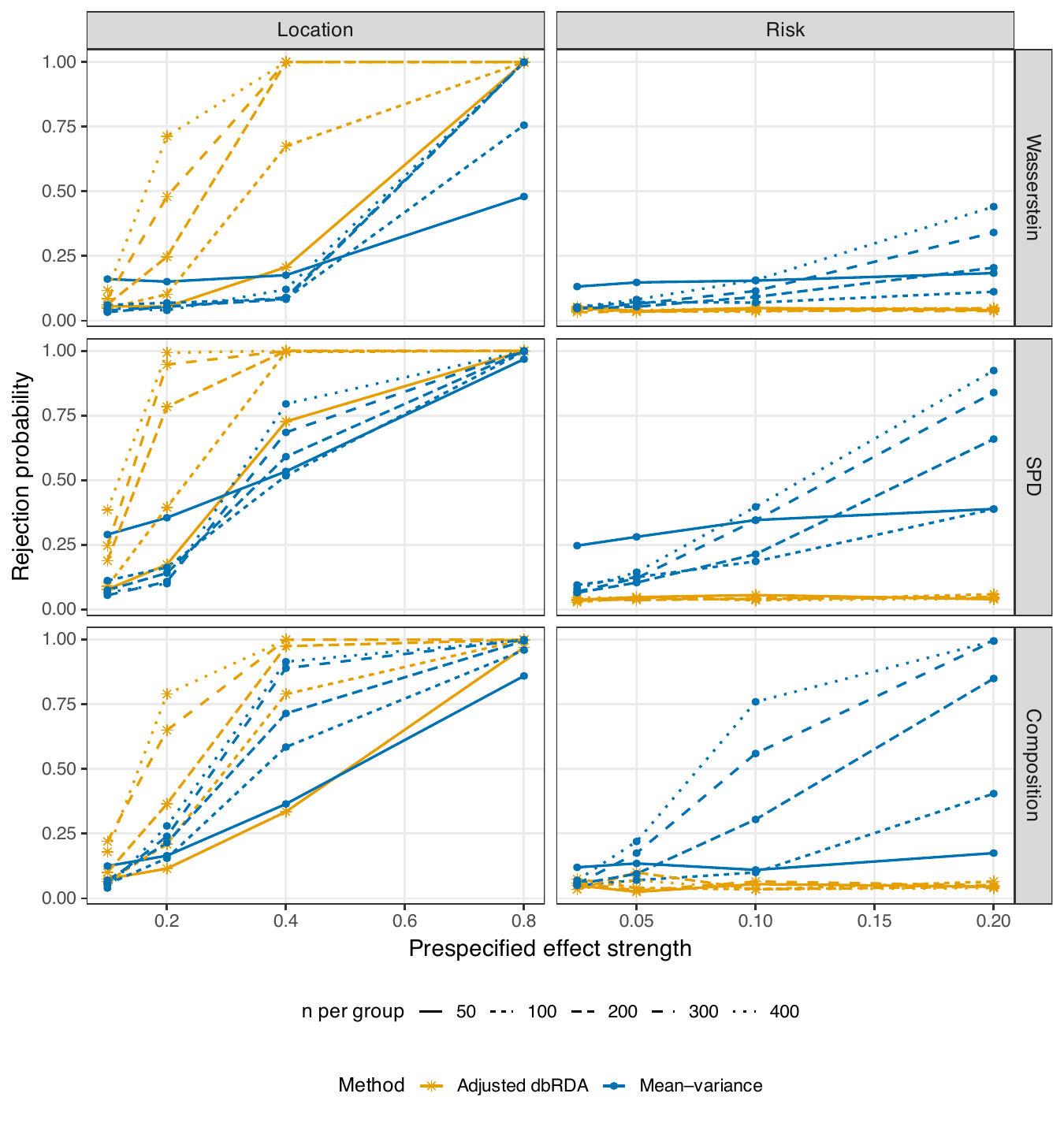}
\caption{Mean--variance sensitivity to four risk-only and four location-only strengths, paired with dbRDA, with the geometries, sizes, and repetition counts of Figure~\ref{fig:supp-t12-null}.}
\label{fig:supp-t12-mv}
\end{figure}

\begin{figure}[!tbp]
\centering
\includegraphics[width=\linewidth,height=.40\textheight,keepaspectratio]{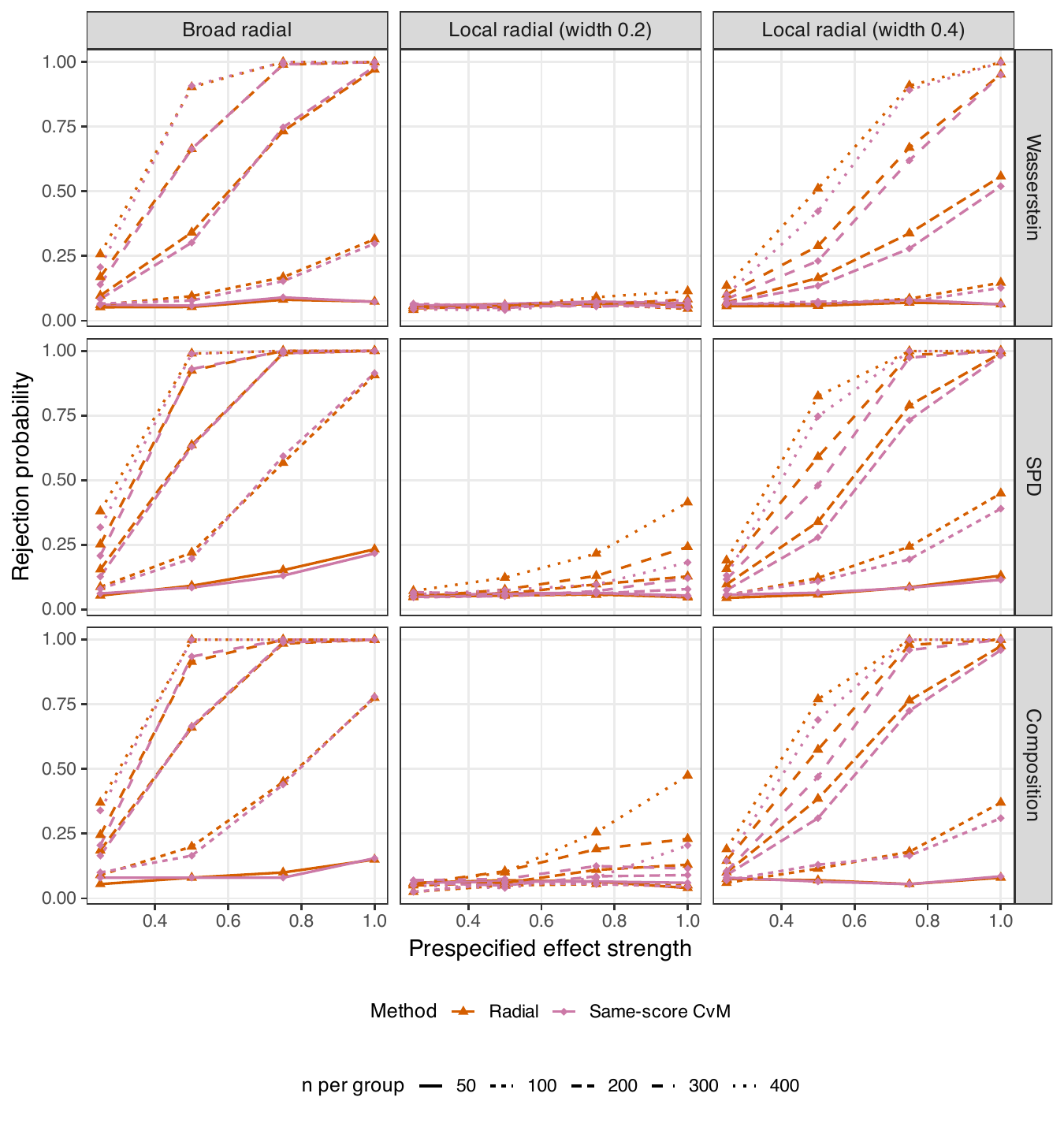}
\caption{Radial sensitivity to four strengths of broad change and four strengths at each local width \(w=0.20,0.40\), with the layout of Figure~\ref{fig:supp-t12-null}. The radial statistic \(T_n^{\mathrm R}\) and CvM use identical fitted residuals with different reference laws.}
\label{fig:supp-t12-radial}
\end{figure}

The mean--variance scenarios separate a change in risk from a change in location. Under each null \(R^2\sim\operatorname{Unif}(0.7,1.3)\), and \(\sigma_\star=0.215\), 0.26, and 0.105 for distributions, matrices, and compositions. The distributional and matrix designs keep their moving baseline targets and scales, whereas the compositional design uses the constant centre \((1,1,1)^\top/\sqrt3\) and scale 0.105, so its conditional squared loss is constant in \(x\) and the intercept represents it. A risk-only alternative keeps the targets equal and sets \(V_2(x)=V_1(x)+\delta\sigma_\star^2\), with \(\delta\in\{0.025,0.05,0.10,0.20\}\). A location-only alternative keeps the risks equal and displaces group 2 by \(0.10\sigma_\star\), \(0.20\sigma_\star\), \(0.40\sigma_\star\), or \(0.80\sigma_\star\). The displacement translates the quantile function along \(e_3\) for distributions, moves along the log-Cholesky direction \(e_4\) for matrices, and moves geodesically along the first tangent-frame direction for compositions. With one common null these give nine scenarios.

A risk-only change preserves the coordinate-mean null of dbRDA in the flat spaces; on the sphere it can move the chordal mean while the intrinsic Fr\'echet mean stays fixed, and dbRDA then targets a different estimand.

The radial scenarios vary how local the change in the residual law is. Group 1 has \(R^2\sim\operatorname{Unif}(0.70,1.30)\). In group 2 the density of \(R^2\) is that of group 1 multiplied by \(1+\eta\), \(1-\eta\), \(1-\eta\), and \(1+\eta\) on the intervals \([1-0.6w,1-0.3w)\), \([1-0.3w,1)\), \([1,1+0.3w)\), and \([1+0.3w,1+0.6w]\), and by one elsewhere. We take \(\eta\in\{0.25,0.50,0.75,1.00\}\) and normalised width \(w\in\{0.20,0.40,0.50\}\), the length of each interval divided by the half-width 0.30 of the support. The perturbation acts on a fraction \(2w\) of the support, so the first two widths move mass locally, while \(w=0.50\) changes the density over the whole support. Since the perturbation and its first moment integrate to zero, both groups keep \(E(R^2)=1\).

With \(F_1\) and \(F_2\) the distribution functions of \(R^2\) in the two groups, \(\sup_s|F_2(s)-F_1(s)|=\eta w/2\) and \(\int(F_2-F_1)^2\,d\{(F_1+F_2)/2\}=\eta^2w^3/6\). The supremum separation is thus linear in the width and the integrated separation cubic, which is why local changes favour the Kolmogorov--Smirnov component of \(T_n^{\mathrm R}\). One common null and these twelve alternatives complete the 22 scenarios. For matrices and compositions \(R^2\) is exactly the standardised radial residual; for distributions it is \(\|\Delta\|^2=(1-0.04^2)R^2+0.04^2(\xi_3^2+\xi_4^2)/2\), with a small term independent of \(R^2\).

Figure~\ref{fig:supp-t12-null} shows the common-null rejection proportions, and Figures~\ref{fig:supp-t12-mv} and~\ref{fig:supp-t12-radial} the full grids. A risk-only change of \(\delta=0.20\) at \(n_j=400\) is detected by the mean--variance test in 0.441, 0.924, and 0.995 of repetitions for distributions, matrices, and compositions, and by dbRDA in 0.048, 0.042, and 0.040. Under small location shifts dbRDA, which compares coordinate means, has power against shifts of order \(n^{-1/2}\), whereas \(Q_{M,n}\) squares the risk gap and has power against shifts of order \(n^{-1/4}\) (in the supplementary materials). For responses embedded in a Hilbert space, the supplementary materials give a location statistic with power against shifts of order \(n^{-1/2}\).

The radial test gains most where the change is local. At \(n_j=400\), width 0.20, and \(\eta=1\), it rejects in 0.414 and 0.475 of repetitions for matrices and compositions, against 0.182 and 0.205 for CvM, with paired differences 0.232 and 0.270 (standard errors 0.013 and 0.031). At width 0.40 and \(\eta=0.50\), the radial and CvM rates are 0.511 and 0.423, 0.825 and 0.747, and 0.770 and 0.690 across the three geometries, with paired differences 0.088, 0.078, and 0.080 (standard errors 0.0109, 0.0101, and 0.0217). Under broad radial changes the two tests are comparable (Table~\ref{tab:wass-feature-comparison}).

\FloatBarrier

% ===== s4_data =====
\section{Additional details on the ADNI data}
\label{sec:supp-data-analysis}

The responses of the analysis in Section~\ref{sec:data-analysis} are fields of \(3\times3\) positive-definite matrices under the summed log-Cholesky metric, the geometry of the matrix simulations of Section~\ref{sec:sim-spd-supp}.

\subsection{\texorpdfstring{Data, covariates, and implementation}{Data, covariates, and implementation}}
\label{subsec:da-implementation}

The baseline diffusion-tensor cohort of the second ADNI phase \citep{Jack2008,WeinerVeitch2015} has five diagnostic groups. Merging significant memory concern and early and late mild cognitive impairment into one cognitive-impairment group gives 101 subjects, against 29 cognitively normal subjects and 39 with Alzheimer's disease. The scans are skull-stripped and spatially normalised to the Montreal Neurological Institute template, and the tensors are estimated with the R package \texttt{dti} \citep{PolzehlTabelow2011,PolzehlTabelow2019}. A region-of-interest mask with 42,224 nonzero voxels identifies the left corticospinal tract, and \(V=40{,}998\) voxels remain after the eigenvalue screen of Section~\ref{sec:data-analysis}, which leaves every tensor positive definite. The tensors keep their original units.

The genetic candidates are 357 single-nucleotide polymorphisms in 33 AlzGene candidate genes, preprocessed as described in \citet{GreenlawEtAl2017} and \citet{SzeferEtAl2017}. We rank the candidates at each voxel by distance covariance with the tensor and retain the 17 polymorphisms that appear most often among the 20 highest ranked. With age and sex they form the 19 predictors \citep{LiZhongZhu2012,YanEtAl2025}. As the groups are small relative to the number of predictors, we evaluate the tests at the low, medium, and high covariate profiles of Section~\ref{sec:data-analysis}.

The mean--variance test uses global Fr\'echet regression with the 19 covariates entered directly as predictors \citep{PetersenMuller2019,BhattacharjeeLiXue2025}. We compare \(Q_{V,n}\), \(Q_{M,n}\), and \(T_n^{\mathrm{MV}}\) at the three profiles with the pointwise \(\chi^2_2\) reference of Theorem~\ref{thm:mv-pointwise}(i), since \(k=3\). For the radial test, the target is the global Fr\'echet regression fit to all subjects of the group, without a training split. The radial scale \(\widehat\rho_j(x)\) is a Nadaraya--Watson fit with a mixed product kernel. It uses the Aitchison--Aitken categorical kernel for the 18 discrete covariates (sex and the 17 polymorphisms) and a geometric decay kernel with decay constant 0.7 for age \citep{AitchisonAitken1976}. The radial test assesses \(H_0^{\mathrm R}:F_1=F_2=F_3\) of Section~\ref{sec:residual-test} for the whole-field residuals by its prespecified Kolmogorov--Smirnov statistic, with the Cram\'er--von Mises statistic reported alongside. Both are referred to simulated draws from a plug-in Gaussian reference process with pooled centring, fitted on the full sample.

For the angular test, the anchors are the isotropic whole-field tensors \(0.5I_3\), \(I_3\), and \(2I_3\), fixed independently of the responses. The probe directions are the six canonical log-Cholesky coordinate directions and 32 random directions, with their negatives, each normalised to unit norm in the whole-field metric, 76 directions in all. The thresholds are \(\pi/6\), \(\pi/3\), \(\pi/2\), \(2\pi/3\), and \(5\pi/6\), plus four cuts \(\arccos\{c/(6V)^{1/2}\}\), \(c\in\{-2,-1,1,2\}\), close to \(\pi/2\). The design \(\Omega\) thus has 2052 regions, fixed before any group contrast was examined. With a 19-dimensional predictor we localise by nearest neighbours: at each profile, the ten nearest subjects within each group, equally weighted, in Euclidean distance after standardising the covariates. The three groups are compared through the extension of the angular test to several groups given in the supplementary materials, with the weighted chi-square reference law evaluated by the algorithm of \citet{Davies1980}. Table~\ref{tab:adni-summary} collects the three comparisons.

\begin{table}[!htbp]
\centering
\caption{Covariate-adjusted comparisons of the left corticospinal tract at the profiles whose covariate norms are at the 10th, 50th, and 90th percentiles. Top: risk component and mean--variance statistic, with tail areas from the \(\chi^2_2\) limit (0 is zero to numerical precision). Middle: radial components and their tail areas. Bottom: angular statistic, the 0.95-quantile of its weighted chi-square reference, and the tail area.}
\label{tab:adni-summary}
\begin{tabular}{lrrrr}
\toprule
Profile & \(Q_{V,n}\) & \(T_n^{\mathrm{MV}}\) & Tail area of \(Q_{V,n}\) & Tail area of \(T_n^{\mathrm{MV}}\)\\
\midrule
\(10\%\) & 164.858 & 2191.118 & 0 & 0\\
\(50\%\) & 514.995 & 1788.575 & 0 & 0\\
\(90\%\) & 714.318 & 3816.331 & 0 & 0\\
\bottomrule
\end{tabular}

\medskip
\begin{tabular}{lrr}
\toprule
Radial component & Observed value & Reference tail area\\
\midrule
Kolmogorov--Smirnov & 2.640 & 0.003\\
Cram\'er--von Mises & 0.473 & 0.066\\
\bottomrule
\end{tabular}

\medskip
\begin{tabular}{lrrr}
\toprule
Profile & \(T_{A,n}\) & 0.95-quantile & Reference tail area\\
\midrule
\(10\%\) & 0.0183 & 0.0321 & 0.576\\
\(50\%\) & 0.0217 & 0.0292 & 0.266\\
\(90\%\) & 0.0219 & 0.0315 & 0.303\\
\bottomrule
\end{tabular}
\end{table}

\subsection{Fitted targets and adjusted risks}
\label{subsec:supp-da-targets}
\begin{figure}[!htbp]
\centering
\includegraphics[width=\textwidth,height=.41\textheight,keepaspectratio]{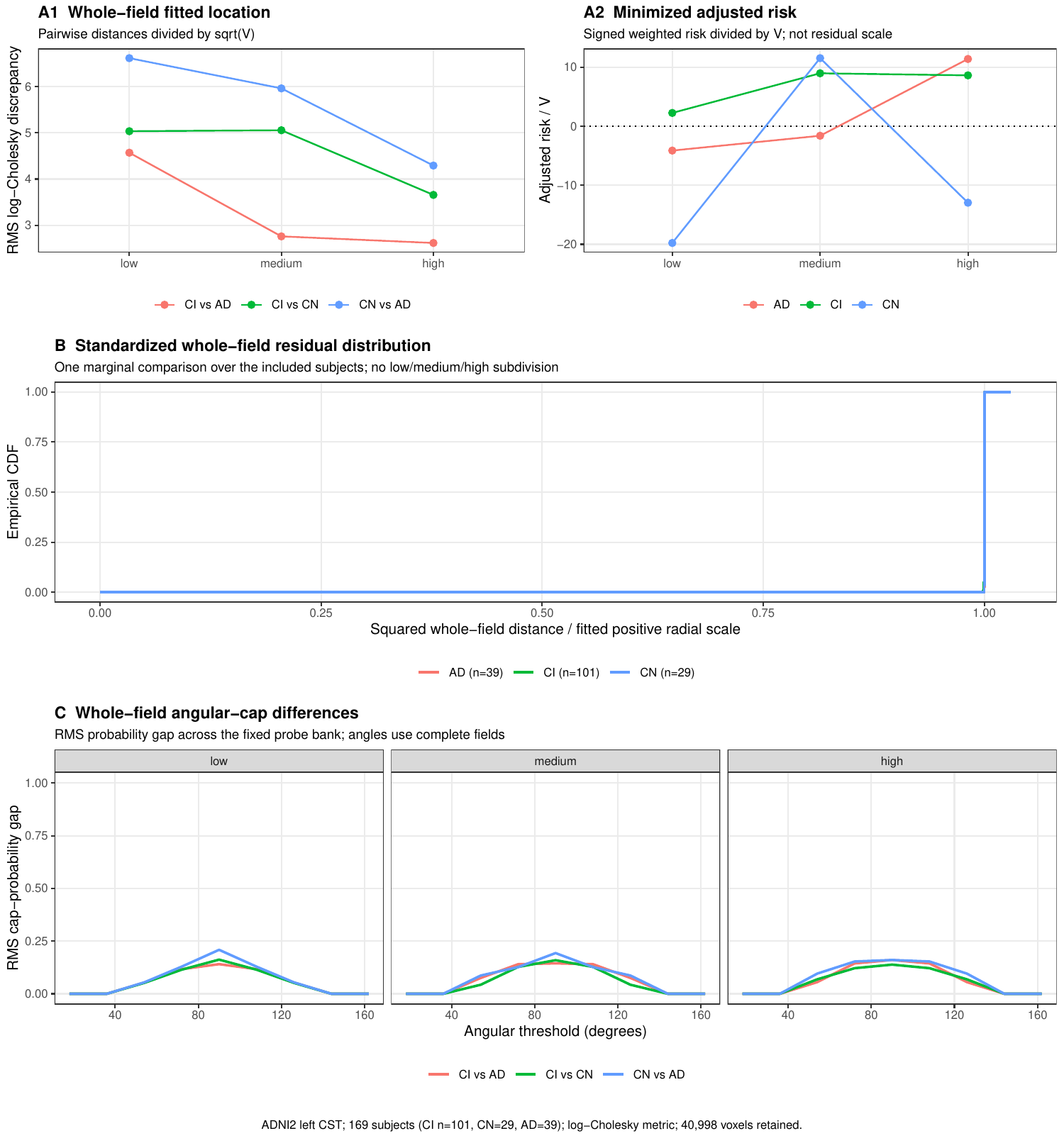}
\caption{Whole-field diagnostics for the left corticospinal tract at the low, medium, and high covariate profiles. A1: pairwise distances between fitted whole-field targets divided by \(V^{1/2}\). A2: minimised adjusted Fr\'echet risk divided by \(V\), a weighted objective that can be negative. B: empirical distribution functions of the standardised radial residuals, pooled over covariate values. C: root-mean-square difference in angular-region probabilities over the probe directions against the threshold in degrees, for each profile and pair of groups. CI, cognitive impairment; CN, cognitively normal; AD, Alzheimer's disease.}
\label{fig:wholefield_diag}
\end{figure}

Figure~\ref{fig:ellipsoid_glyph} shows fitted targets at five voxels, and Figure~\ref{fig:wholefield_diag} the whole-field fits. At every profile the fitted whole-field targets are well separated, with root-mean-square voxelwise log-Cholesky discrepancies between about 2.6 and 6.6, largest for the cognitively normal and Alzheimer's disease groups. The estimated adjusted risk \(\widehat V_j(x)\) is positive and stable across profiles for the cognitive-impairment group, and it varies and is negative at two profiles each for the other two groups. With 19 predictors in groups of 29 and 39 subjects the weights \(\widehat s_j(X_{ij},x)\) take both signs, so the minimised weighted objective can be negative, and Theorem~\ref{thm:mv-pointwise} compares such objectives directly.

\begin{figure}[!htbp]
\centering
\includegraphics[width=\textwidth]{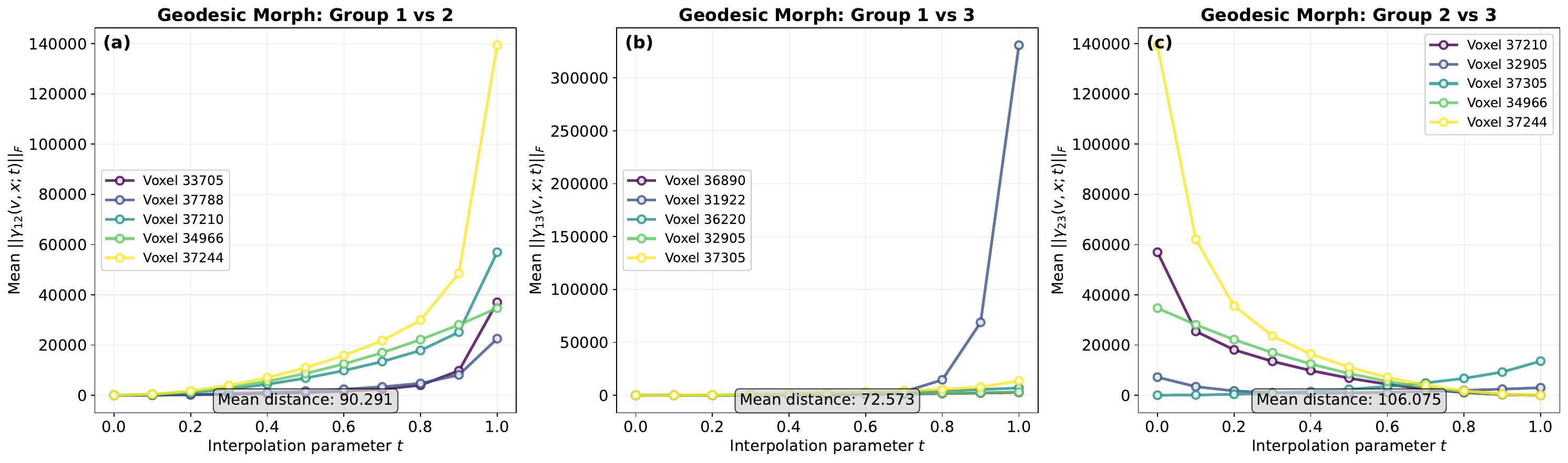}
\caption{Log-Cholesky geodesics between the fitted targets of two groups at the five voxels with the largest mean pairwise distance for that pair: (a) cognitive impairment and cognitively normal (groups 1 and 2), (b) cognitive impairment and Alzheimer's disease (groups 1 and 3), and (c) cognitively normal and Alzheimer's disease (groups 2 and 3). Each curve gives the Frobenius norm of the interpolated tensor, averaged over the three profiles, against the position \(t\) along the geodesic; each panel reports the mean pairwise distance over its five voxels.}
\label{fig:geo_morph}
\end{figure}

Figure~\ref{fig:geo_morph} traces the log-Cholesky geodesics between the fitted targets of each pair of groups at the five voxels where these targets are farthest apart. Over these voxels the mean pairwise distance is 106.075 for cognitively normal versus Alzheimer's disease, 90.291 for cognitive impairment versus cognitively normal, and 72.573 for cognitive impairment versus Alzheimer's disease. The voxelwise separation is largest for the same pair as the whole-field separation in panel A1 of Figure~\ref{fig:wholefield_diag}. Along several of these geodesics the Frobenius norm of the interpolated tensor changes markedly, so the fitted targets differ in size as well as in shape and orientation.

\subsection{Residual-law diagnostics}
\label{subsec:supp-da-residual}

\begin{figure}[!htbp]
\centering
\includegraphics[width=.70\textwidth]{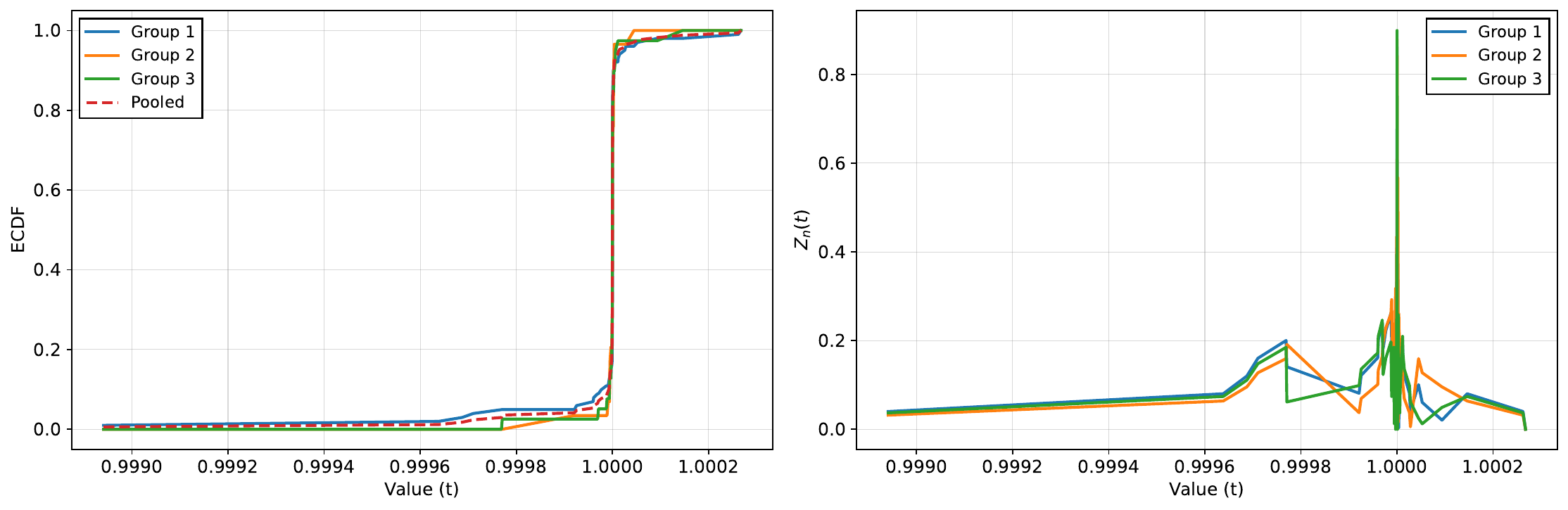}
\caption{Fitted residual distributions. Left: empirical distribution functions \(\widehat F_{j,n}\) of the standardised radial residuals (group 1 cognitive impairment, group 2 cognitively normal, group 3 Alzheimer's disease) and the pooled \(\widehat F_n\) (dashed). Right: the group-versus-pooled processes \(\widehat Z_{j,n}\).}
\label{fig:EDF_Zn}
\end{figure}

\begin{figure}[!htbp]
\centering
\includegraphics[width=\textwidth]{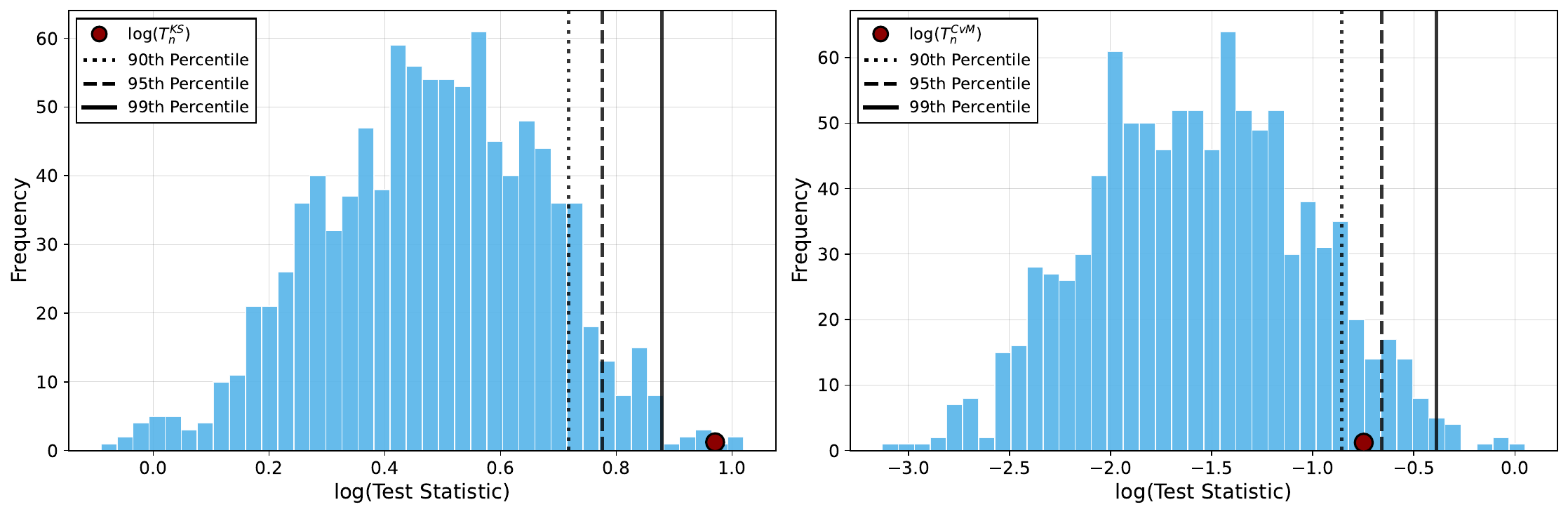}
\caption{Reference distributions of the radial statistics. Left: histogram of the logarithms of simulated reference values of the Kolmogorov--Smirnov statistic, with the 90th, 95th, and 99th percentiles (vertical lines) and the logarithm of the observed value (red dot). Right: the same for the Cram\'er--von Mises statistic.}
\label{fig:hist_T2}
\end{figure}

Figure~\ref{fig:EDF_Zn} shows the fitted residual distribution functions and the processes behind the radial test. All standardised radial residuals lie within about \(10^{-3}\) of one, because each squared whole-field distance averages \(V=40{,}998\) voxelwise contributions, so on the full scale of panel B of Figure~\ref{fig:wholefield_diag} the three distribution functions coincide. The tail areas in Table~\ref{tab:adni-summary} and the reference distributions in Figure~\ref{fig:hist_T2} place the Kolmogorov--Smirnov statistic beyond the 99th percentile of its reference distribution and the Cram\'er--von Mises statistic between the 90th and the 95th. A difference concentrated at a few thresholds raises the supremum more than the integral, so this pattern points to a concentrated rather than a diffuse difference between the residual laws.

\begin{figure}[!htbp]
\centering
\includegraphics[width=.68\textwidth]{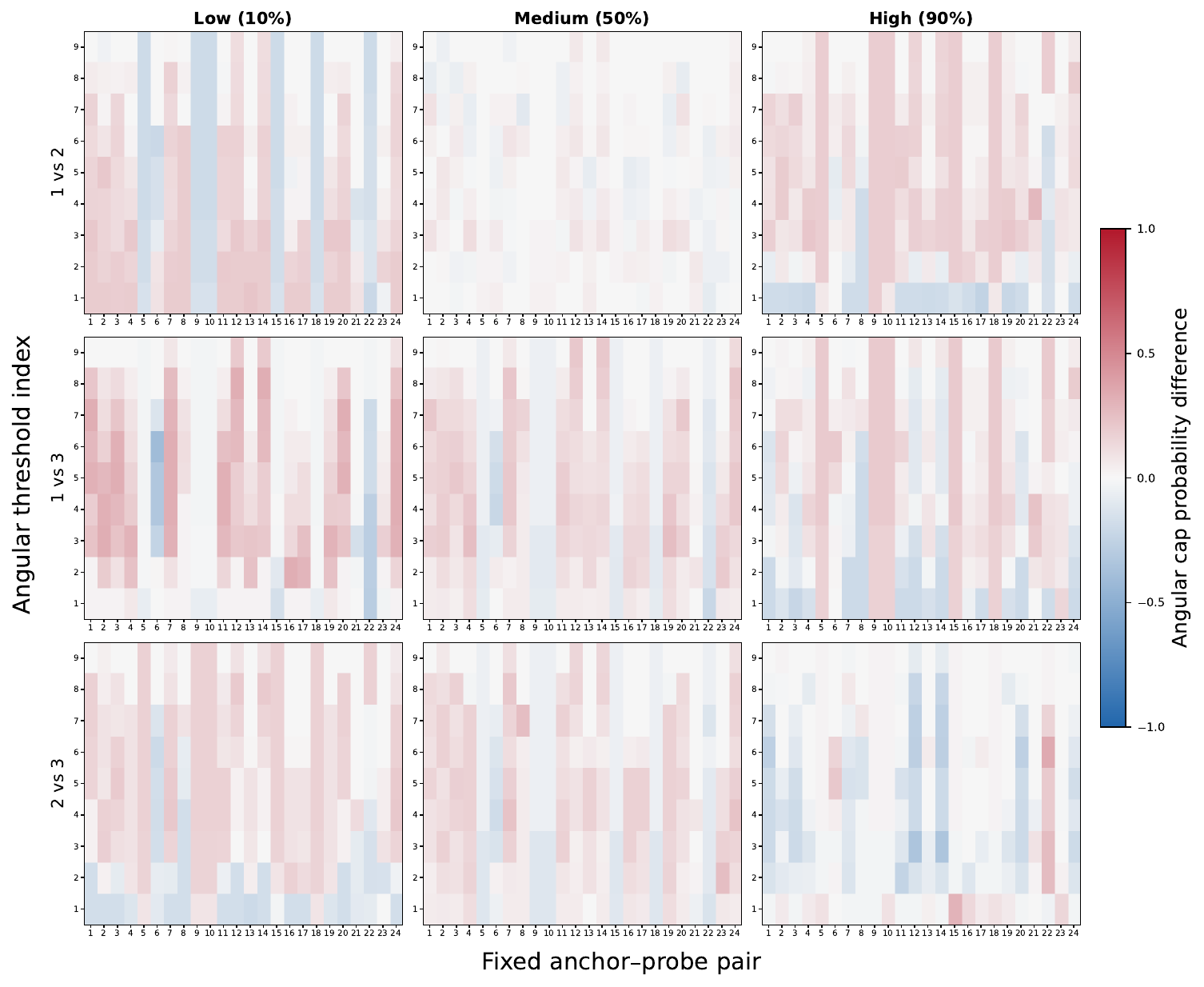}
\caption{Angular-probability differences (second group minus first) for 24 of the 228 anchor--probe pairs and all nine thresholds. Rows: cognitive impairment versus cognitively normal, cognitive impairment versus Alzheimer's disease, and cognitively normal versus Alzheimer's disease; columns: low, medium, and high profiles. Red and blue favour the second and the first group on the common scale \([-1,1]\).}
\label{fig:fingerprint}
\end{figure}

\subsection{Angular-region diagnostics}
\label{subsec:supp-da-angle}

In Figure~\ref{fig:fingerprint}, at the medium profile, cognitive impairment and cognitively normal contrasts lie near zero while contrasts involving Alzheimer's disease remain visible, and the low and high profiles show localised differences reaching about 0.4. These lie below twice the largest standard deviation of a difference of two proportions from ten fields, \(2(2\times0.25/10)^{1/2}\approx0.45\). In panel C of Figure~\ref{fig:wholefield_diag}, root-mean-square differences vanish below about 36 and above about 144 degrees, where regions are empty or contain every field, and peak near 0.2 in between. The angular test uses only the ten nearest fields per group, whereas the mean--variance test pools all subjects of a group through global Fr\'echet regression and detects whole-tract shifts at the root-\(n\) rate.

% \subsection{\texorpdfstring{The seven claims together}{The seven claims together}}
% \label{subsec:simrec-da-holm}

\begin{figure}[!htbp]
\centering
\includegraphics[width=\textwidth]{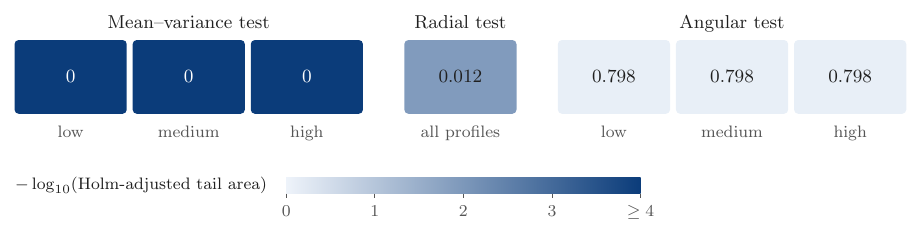}
\caption{Holm-adjusted reference tail areas for the seven claims: the mean--variance and angular tests at the three profiles, and the prespecified Kolmogorov--Smirnov radial test. Tiles are shaded by \(-\log_{10}\) of the adjusted tail area, capped at 4; the mean--variance values are zero to numerical precision.}
\label{fig:simrec-evidence-map}
\end{figure}

The analysis makes seven claims: the mean--variance and angular tests at each profile, and the radial test. We control their family-wise error rate at level 0.05 with Holm's step-down procedure \citep{Holm1979}. As shown in the supplementary materials, this control holds asymptotically whatever the dependence among the seven statistics, under the tail-area condition stated there. With \(p_{(1)}\leq\cdots\leq p_{(7)}\) the ordered reference tail areas, the \(i\)th adjusted value is \(\max_{l\leq i}\min\{1,(8-l)p_{(l)}\}\), and a claim is rejected when it is at most 0.05. With the tail areas of Table~\ref{tab:adni-summary}, the adjusted value is 0 for the mean--variance test at each profile, \(4\times0.003=0.012\) for the radial test, and \(3\times0.266=0.798\) for the angular test at each profile. At level 0.05 we therefore reject the three mean--variance claims and the radial claim but none of the angular claims (Figure~\ref{fig:simrec-evidence-map}). Each claim concerns one whole-tract field per subject, so no voxelwise multiplicity arises.

\end{document}